\documentclass[aps,preprint,nofootinbib,preprintnumbers,eqsecnum]{revtex4-1}

\usepackage[usenames, dvipsnames]{color}

\newcommand{\nb}[1]{\color{blue}}

\newcommand{\HL}[1]{{\textcolor{magenta}{#1}}}

\newcommand{\hl}[1]{\color{magenta}}

\usepackage[
	  pagebackref=false,
	  colorlinks=true,
      linkcolor=blue,
      urlcolor=blue,
      filecolor=black,
      citecolor=red,
      pdfstartview=FitV,
      pdftitle={},
        pdfauthor={},
        pdfsubject={},
        pdfkeywords={},
        pdfpagemode=None,
        bookmarksopen=true
      ]{hyperref}

\usepackage[normalem]{ulem}
\usepackage{amsmath}
\usepackage{enumerate}
\usepackage{amsfonts}
\usepackage{epsfig}
\usepackage{mathbbol}

\def\Tr{\mathop{\rm Tr}}

\def\Im{\mathop{\rm Im} }
\def\Re{\mathop{\rm Re} }

\newcommand\half{{\ensuremath{\tfrac{1}{2}}}}
\newcommand\ha{{\half}}

\newcommand\p{\ensuremath{\partial}}

\newcommand\field[1]{{\ensuremath{\mathbb{{#1}}}}}

\newcommand\vev[1]{{\ensuremath{\left\langle{#1}\right\rangle}}}

\newcommand\ket[1]{\ensuremath{\lvert{#1}\rangle}}

\newcommand{\CC}{\field{C}}

\newcommand{\RR}{\field{R}}

\newcommand{\ZZ}{\field{Z}}

\newcommand{\be}{\begin{equation}}
\newcommand{\ee}{\end{equation}}
\newcommand{\bea}{\begin{eqnarray}}
\newcommand{\eea}{\end{eqnarray}}
\newcommand{\bega}{\begin{gather}}
\newcommand{\eega}{\end{gather}}

\newcommand{\bi}{\begin{itemize}}
\newcommand{\ei}{\end{itemize}}
\newcommand{\ben}{\begin{enumerate}}
\newcommand{\een}{\end{enumerate}}
\newcommand{\bca}{\begin{cases}}
\newcommand{\eca}{\end{cases}}
\newcommand{\bln}{\begin{align}}
\newcommand{\eln}{\end{align}}
\newcommand{\bst}{\begin{split}}
\newcommand{\est}{\end{split}}
\def\ie{\begin{equation}\begin{aligned}}
\def\fe{\end{aligned}\end{equation}}
\newcommand{\bma}{\le(\begin{matrix}}
\newcommand{\ema}{\end{matrix}\ri)}

\newcommand\al{{\alpha}}
\def\b{{\beta}}
\newcommand\ep{\epsilon}
\newcommand\sig{\sigma}
\newcommand\Sig{\Sigma}
\newcommand\lam{\lambda}
\newcommand\Lam{\Lambda}
\newcommand\om{\omega}
\newcommand\Om{\Omega}

\newcommand\ga{{\ensuremath{{\gamma}}}}
\newcommand\Ga{{\ensuremath{{\Gamma}}}}
\newcommand\de{{\ensuremath{{\delta}}}}
\newcommand\De{{\ensuremath{{\Delta}}}}
\newcommand\vp{\varphi}
\newcommand\ka{\kappa}
\newcommand\ze{\zeta}

\newcommand\da{{\dagger}}

\newcommand\Th{{\Theta}}
\def\th{{\theta}}

\newcommand\ov{\over}

\def\le{\left}
\def\ri{\right}

\newcommand\sA{{\ensuremath{{\mathcal A}}}}
\newcommand\sB{{\ensuremath{{\mathcal B}}}}
\newcommand\sC{{\ensuremath{{\mathcal C}}}}

\newcommand\sF{{\ensuremath{{\mathcal F}}}}
\newcommand\sI{{\ensuremath{{\mathcal I}}}}
\newcommand\sG{{\ensuremath{{\mathcal G}}}}
\newcommand\sH{{\ensuremath{{\mathcal H}}}}
\newcommand\sK{{\ensuremath{{\mathcal K}}}}
\newcommand\sL{{\ensuremath{{\mathcal L}}}}

\newcommand\sN{{\ensuremath{{\mathcal N}}}}
\newcommand\sO{{\ensuremath{{\mathcal O}}}}

\newcommand\sQ{{\mathcal Q}}

\newcommand\sR{{\mathcal R}}

\newcommand\sT{{\mathcal T}}
\newcommand\sU{{\mathcal U}}

\newcommand\sY{{\mathcal Y}}

\newcommand{\fa}{{\mathfrak{a}}}
\newcommand{\fb}{{\mathfrak{b}}}
\newcommand{\fc}{{\mathfrak{c}}}
\newcommand{\ff}{{\mathfrak{f}}}
\newcommand{\fg}{{\mathfrak{g}}}

\newcommand{\fk}{{\mathfrak{k}}}

\newcommand{\ft}{{\mathfrak t}}

\newcommand{\fw}{{\mathfrak w}}

\newcommand{\rz}{{\rm{z}}}

\newcommand{\bid}{\mathbf{1}}

    \newcommand{\dbar}{\mathrm{d}\hspace*{-0.2em}\bar{}\hspace*{0.22em}}

\usepackage{amsmath}
\usepackage{amssymb}
\usepackage{amsthm}

\usepackage{mathtools}
\usepackage{dsfont}

\usepackage{booktabs}

\usepackage{tikz}
\usepackage{tikz-cd}
\usetikzlibrary{arrows.meta}
\usetikzlibrary{decorations.pathmorphing}
\usepackage{adjustbox}

 \usepackage{mathrsfs}
\usetikzlibrary{calc}

\newtheorem{prop}{Proposition}

\begin{document}

\title{Black Hole Singularity Spectroscopy from Half-sided Modular Translations}

\preprint{MIT-CTP/6205}

\author{Wentao Cui and Hong Liu}
\affiliation{MIT Center for Theoretical Physics---a Leinweber Institute,\\ 
Massachusetts Institute of Technology, \\
77 Massachusetts Ave.,~Cambridge, MA 02139\\
}

\begin{abstract}
 
 \vspace{0.5cm}

 Half-sided modular translations (HSMT) are emergent symmetries of the thermofield double state in the large-$N$ limit. Their generators are intrinsically two-sided: they cannot be written as a sum of one-sided operators, so by acting on standard single-trace operators, they can access structure beyond the reach of ordinary time evolution. We study correlation functions of operators evolved by HSMT and show that, in holographic systems, they offer a distinct probe of the black hole singularity. These correlators are controlled by a complex spectral amplitude, which extends the usual spectral function by a phase. In momentum space, they are related to standard thermal correlation functions by a translation form factor, whose branch point marks where a one-sided operator becomes two-sided under HSMT. For holographic systems, the spectral amplitude is equivalent to the Jost function of the bulk radial wave equation, and its poles are the quasinormal frequencies. The translation form factor has additional singularities on other sheets of its Riemann surface that provide a spectroscopy of the black hole singularity: their positions give its location, and their prefactors the ``scattering amplitudes'' of null rays off it in the real Kruskal spacetime. A complementary frequency-space description of this spectroscopy arises from the behavior of the spectral amplitude at large complex frequencies.

\end{abstract}

\today

\maketitle

\tableofcontents

\section{Introduction}

Spacelike singularities, such as the one inside a Schwarzschild black hole, are among the most striking predictions of general relativity. There, curvatures diverge, classical spacetime terminates, and the theory breaks down. What replaces the singularity is a central question for quantum gravity, bearing on the fate of infalling observers, the black hole information problem, and cosmological singularities. Holographic duality defines quantum gravity in asymptotically anti-de Sitter (AdS) spacetimes nonperturbatively in terms of a boundary quantum system, providing a setting in which this question can be posed and addressed sharply. A basic difficulty is that the singularity is hidden behind the horizon: it is not a priori clear which boundary quantities are sensitive to it, or in what way. 
Identifying such quantities is a first step toward understanding the singularity from the boundary. A single signature may not be enough, however. Any given signature may also depend on physics unrelated to the singularity, so its disappearance, say at finite $N$, does not by itself mean that the singularity is resolved, especially if another survives. This raises the question of whether there exists a most decisive signature, one whose fate is tied directly to that of the singularity.

An eternal AdS black hole is described by two copies of the boundary theory in the thermofield double (TFD) state~\cite{Wit98b,Mal01}. 
Correlation functions of operators on the two boundaries are sensitive to the region behind the horizon~\cite{KraOog03,LevRos03} and have been used to search for signatures of the singularity~\cite{FidHub03,FesLiu05}. 
In AdS$_{d+1}$  black holes with $d \geq 3$, spacelike geodesics connecting the two boundaries can pass arbitrarily close to the singularity; in the large energy limit, they become null geodesics that ``bounce'' off it. This leads to a ``bouncing singularity'' in the two-sided boundary correlator, lying on a secondary sheet reached by analytic continuation around a branch point that emerges in the limit of large operator dimension~\cite{FidHub03}. A more direct signature of these bouncing geodesics appears in momentum-space correlation functions at large imaginary frequencies~\cite{FesLiu05}; this persists at finite operator dimension and is closely connected to the behavior of quasinormal modes~\cite{FesLiu05,FesLiu07,FesLiu08} (see also~\cite{AmaHoy08,DodIos23}). 
In a closely related but independent development, derivations of the asymptotic quasinormal mode frequencies of a black hole, in either asymptotically flat~\cite{MotNei03} or AdS~\cite{CarNat04,NatSch04} spacetimes, used contours in the complex radial plane that ``scatter'' around the black hole singularity. This implies that the asymptotic quasinormal mode frequencies contain geometric information about the singularity.

More recently, it was shown that the bouncing singularities can be seen directly from the boundary operator product expansion (OPE), in the contributions of the stress tensor and its products~\cite{CepLiu24}. Since then, the subject has seen renewed interest: bouncing geodesics  have been found to give nonperturbative corrections to thermal correlation functions of light operators at large real frequencies~\cite{DodIos25,AfkCar25,JiaRan25,JiaRan26a,JiaRan26b}, and to lead to singularities of retarded correlation functions beyond the geodesic approximation~\cite{GroVal26}. Further recent investigations include~\cite{CepLiu25,Cha25,ArnWit26,ArnIos26,ValVrb26,AliAlm26,ChaZig26,GroMov26,GioLi26,JiaKul26,ArnWit26b,GraJia26,CheHik26}.
There has also been much recent activity on the fate of these signatures of the black hole singularity at finite string length~\cite{DodIos25,BurGus26,Gro26,ChaSha26}, incorporating gravitational backreaction~\cite{HorLeu23}, and at finite Newton constant $G_N$~\cite{Kom26,BatLev26,LiuRua26,AlmLiu26,DodLin26}.\footnote{It was previously pointed out in~\cite{FesLiu05,FesLiu06} that, since the signatures of the black hole singularity depend on the continuous spectrum resulting from the large $N$ limit, they should not exist at finite $N$, where the spectrum of the boundary theory on a compact space is discrete. The argument of~\cite{Kom26} uses the convergence of the OPE at finite $N$, and does not rely on a discrete spectrum.}

Another exciting recent development is that the connection between quasinormal modes and the black hole singularity has been extended to more general black hole spacetimes~\cite{HarZhi26a}: the Kasner exponents near the singularity, and furthermore the transitions between different Kasner epochs, can be deduced from subleading corrections to the asymptotic quasinormal mode frequencies.\footnote{It has been pointed out in~\cite{HarZhi26b} that this method has limitations in probing the Belinski-Khalatnikov-Lifshitz (BKL) structure near the singularity: in an M-theory example studied there, the asymptotic quasinormal mode frequencies are controlled by a complex singularity, rather than the physical one.} See also~\cite{XiaNia26,LiuXia26,CovGup26} for a related discussion, and~\cite{CepVal26,Oh26} for extracting Kasner exponents from the bouncing singularities.

Finally, going beyond two-point functions, the singularity can also be probed by thermal one-point functions, from which the proper time between the horizon and the singularity can be extracted~\cite{GriMal20} (see also~\cite{DavKum22,Sin24}).

The probes discussed above are based largely on standard thermal correlation functions. In particular, since two-sided correlation functions in the TFD are obtained from one-sided ones by analytic continuation in time by $i\beta/2$, they ultimately rely on the analytic properties of one-sided quantities.

\begin{figure}[t]
\centering
\includegraphics{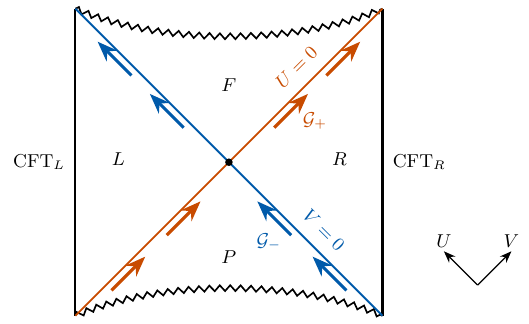}
\caption{Penrose diagram of the eternal AdS black hole dual to the TFD state. $L$ and $R$ are the two exterior regions, and $F$ and $P$ the regions behind the future and past horizons. On $V=0$, $\sG_-$ acts as the null translation $U \to U+s$, and on $U=0$, $\sG_+$ acts as $V \to V+s$. The line $V=0$ consists of the past horizon of $R$ ($U<0$) and the future horizon of $L$ ($U>0$), joined at the bifurcation surface $U=V=0$. The translation generated by $\sG_-$ thus carries operators on the past horizon of $R$ across the bifurcation surface.}
\label{fig:hsmt}
\end{figure}

The large-$N$ limit of the TFD, however, has richer structure. In this limit, the single-trace operators on each side generate an emergent von Neumann algebra of type III$_1$~\cite{LeuLiu21a,LeuLiu21b} above the Hawking\textcolor{blue}{--}Page temperature, and the TFD state acquires emergent symmetries with no counterpart at finite $N$, known as half-sided modular translations (HSMT)~\cite{Bor92,Wie93a,Wie93b,Bor00,AraZsi05}.\footnote{The name comes from the mathematical structure from which they arise, half-sided modular inclusions of von Neumann algebras. For our purposes, what matters is the presence of this symmetry and the properties described below, not how it arises.} These are unitary flows, generated by positive operators $\sG_\pm$, which leave (the large-$N$ representation of) the TFD state invariant. While the actions of $\sG_\pm$ on general boundary and bulk operators are complicated, on the horizons they reduce simply to null translations: $\sG_-$ acts on the past horizon $V=0$ (extended through the bifurcation surface) as a translation in the Kruskal $U$ coordinate, while $\sG_+$ acts on the future horizon $U=0$ as a translation in the Kruskal $V$ coordinate. See Fig.~\ref{fig:hsmt}.

Unlike time evolution, which maps the algebra of each side into itself, HSMT are intrinsically two-sided: the generators $\sG_\pm$ cannot be written as a sum of one-sided operators, and a boundary operator evolved under them generally does not remain confined to one side. In the bulk, this evolution can carry an operator across the horizon~\cite{LeuLiu21b}. HSMT thus give rise to a new class of observables, such as correlation functions of operators evolved by $\sG_\pm$, which are genuinely two-sided rather than analytic continuations of one-sided correlators. Moreover, HSMT emerge only in the large-$N$ limit. Since the black hole singularity is also expected to be a sharp notion only in this limit, it is tempting to wonder whether the two are connected.

In this paper, following~\cite{LeuLiu21a,LeuLiu21b}, we further develop the theory of HSMT for the TFD state, and study correlation functions of operators evolved by $\sG_\pm$, which we will refer to as HSMT correlators. We will argue, in particular, that these observables provide a distinct and sharp probe of the black hole singularity.

More explicitly, consider a single-trace operator $\sO^{(R)}(x)$, $x=(t,x^i)$, in the CFT$_R$, and its evolution under HSMT\footnote{For definiteness, we use $\sG_-$ as an illustration. In this section we take $\beta=2\pi$.}
\be\label{evco}
\sO^{(R)} (x;s) \equiv e^{i \sG_- s}\, \sO^{(R)} (x)\, e^{-i \sG_- s} \ .
\ee
We define HSMT correlators as the counterparts of the thermal Wightman functions,
\begin{gather}
G_+(x,x';s) \equiv \langle \text{TFD}|\, \sO^{(R)} (x;s)\, \sO^{(R)} (x')\, |\text{TFD} \rangle \ , \\
G_-(x,x';s) \equiv \langle \text{TFD}|\,  \sO^{(R)} (x')\, \sO^{(R)} (x;s)\, |\text{TFD} \rangle \ ,
\end{gather}
which reduce to the Wightman functions $G_\pm (x,x')$ at $s=0$. HSMT correlators differ from thermal correlators in two basic ways. Since evolutions in $s$ and in $t$ do not commute, they are not invariant under time translations. They also satisfy a modified KMS relation.

Our main results fall into two groups. The first concerns the general structure of HSMT, and applies to any TFD state possessing such a structure:
\ben

\item \textit{Spectral amplitude.} Thermal correlation functions, such as the Wightman and retarded functions, are determined in momentum space by a single real function, the spectral function $\rho(k)$. The evolution of a single-trace operator under HSMT, on the other hand, was found in~\cite{LeuLiu21b} to be fully determined up to a system- and operator-dependent phase $e^{i\ga_k}$, which does not appear in thermal correlation functions. HSMT correlators involve both $\rho(k)$ and $e^{i \ga_k}$, and we find it natural to combine them into a single complex quantity,
\be \label{introsa}
\fg_k = \sqrt{4 \pi G_{12} (k)}\, e^{i \ga_k} , \qquad G_{12} (k) = \frac{\rho(k)}{2 \sinh \pi \om} \ ,
\ee
which we refer to as the spectral amplitude. It plays the same role for HSMT correlators as the spectral function does for thermal correlators: $G_\pm (x,x';s)$ are fully determined by $\fg_k$.

\item \textit{Translation form factor.} In momentum space, HSMT correlators $G_\pm (k, k';s)$ are related to the thermal Wightman functions $G_\pm (k)$ by a multiplicative function,
\be\label{intG}
G_{\pm}(k,k';s) = \sF(k,k';s \mp i\epsilon) \, G_{\pm}(-k') \ ,
\ee
where $\sF (k,k';s)$ is analytic in the complex $s$-plane with a branch cut along $(0, \infty)$. The branch point at $s=0$ reflects the fact that in momentum space the evolved operator $\sO^{(R)} (k;s)$, defined by~\eqref{evco}, involves $\sO^{(L)}$ for any $s>0$, but remains in the $R$-system for $s < 0$.

Fourier transforming~\eqref{intG} in $k$ to coordinate space, we find that the dependence on $x$ and $s$ simplifies,
\be \label{introff}
G_{\pm}(x,k';s) = e^{-i k' \cdot x}\, \sF(k'; z \mp i\epsilon) \, G_{\pm}(-k') \ , \qquad z \equiv s\, e^t \ .
\ee
We refer to $\sF (k'; z)$ as the translation form factor, which, as we will see, has a rich analytic structure. It can be obtained from the spectral amplitude $\fg_k$ by an integral transform.

\begin{figure}[t]
\centering
\includegraphics{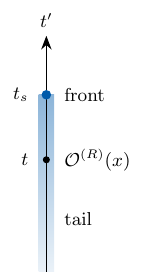}
\caption{Support of $\sO^{(R)}(x;s)$ (shaded part) on the time axis of the CFT$_R$, for $0<s<e^{-t}$. The operator $\sO^{(R)}(x)$, initially at time $t$, evolves into a front at $t_s = t-\log(1-s e^t)$ and a tail at $t'<t_s$. As $s \to e^{-t}$, $t_s \to \infty$.
The front and tail structure is discussed in item~\ref{item:frT}.
}
\label{fig:frontTail}
\end{figure}

\item \textit{From one side to two sides.} Even though $\sG_-$ is two-sided, in coordinate space $\sO^{(R)} (x;s)$ does not involve $\sO^{(L)}$ until $s$ reaches a finite positive value, $s = e^{-t}$.\footnote{For holographic systems, this is the boundary counterpart of the fact that it takes a finite amount of evolution for a bulk operator to cross the horizon~\cite{LeuLiu21b}.} For $s < e^{-t}$, $\sO^{(R)}(x;s)$ can be expressed in terms of $\sO^{(R)} (t', q_i)$, with $q_i$ the spatial momentum and $t' < t_s \equiv t - \log (1 - s e^t)$~(see Fig.~\ref{fig:frontTail}); as $s \to e^{-t}$, $t_s \to \infty$ and its support extends to the full time range of the $R$ system. For $s > e^{-t}$, $\sO^{(L)}$ appears, and this transition is signaled by a branch point of the translation form factor $\sF (k'; z)$ at $z =1$.

\een

The second group of results concerns holographic systems, where the analytic structure of these quantities encodes the geometry behind the horizon, including the black hole singularity\footnote{In~Sec.~XI of~\cite{LeuLiu21b}, it was found that for the BTZ geometry in the large operator dimension limit HSMT take a bulk operator to the black hole singularity at a finite value of $s$:  the evolution is local, with a scaling factor that vanishes at the singularity. 
This was a tantalizing hint of the singularity, but no sharp signature was found. Here we work with intrinsically boundary quantities.}
(Below, unless stated otherwise, we work in momentum space for the boundary spatial directions.)

\ben
\setcounter{enumi}{3}

\item \textit{Spectral amplitude from the bulk.} Up to a universal factor, $\fg_k$ is the inverse of the Jost function $\ff_k$ of the radial wave equation of the bulk field dual to $\sO$,
\be \label{introjost}
\fg_k =  {2\Ga (1-i \om) \ov \ff_k} \ .
\ee
This identification leads to a much more detailed understanding of $\fg_k$ and $\sF (k';z)$:

\ben
\item $\fg_k$ is analytic in the upper half complex $\om$-plane. In the lower half-plane its only singularities are poles, located at the quasinormal mode frequencies.\footnote{A close connection between HSMT and quasinormal modes was already anticipated in~\cite{CheIvo23}, where it was argued from gravity that the spectrum of $\hat H - i \ep (\sG_+ + \sG_-)$ is given by the quasinormal mode frequencies where $\hat H = H_R - H_L$ is the modular Hamiltonian.}

\begin{figure}[t]
\centering
\includegraphics{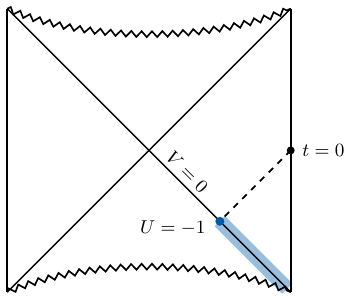}
\caption{The past light ray (dashed) from $t=0$ on the $R$ boundary reaches the past horizon $V=0$ at $U=-1$. $\tilde \chi (U)$ is supported on the shaded part, $U\leq-1$.}
\label{fig:chi}
\end{figure}

\item Let $\chi (\ft)$ be the Fourier transform of $1/\ff_k = \fg_k/ (2\Ga (1-i \om))$. The function $\tilde \chi (U) \equiv \chi (\log (-U))$ has two closely related bulk interpretations, with $U$ the Kruskal coordinate along the past horizon: (i) it is the restriction to the past horizon of the advanced boundary-to-bulk propagator with source at $t=0$; (ii) it determines how $\sO^{(R)}$ at $t=0$ is expressed in terms of bulk fields on the past horizon.\footnote{This is convenient as $\sG_-$ acts on the past horizon simply as a translation $U \to U +s$.} 
Since $1/\ff_k$ (or equivalently $\fg_k$) is analytic in the upper half complex $\om$-plane, $\tilde \chi (U)$ is supported only for $U\leq -1$, and is singular at $U=-1$. This is precisely what causality requires of the advanced boundary-to-bulk propagator, see Fig.~\ref{fig:chi}.

\item For $s < e^{-t}$, $\sO^{(R)}(x;s)$, when expressed in terms of $\sO^{(R)} (t', q_i)$, consists of a front and a tail, with the front given by the local operator $\sO^{(R)} (t_s, q_i)$ up to a scaling prefactor, as illustrated in Fig.~\ref{fig:frontTail}.\footnote{For AdS$_2$, only the front exists, which can be anticipated from the local bulk action of HSMT there~\cite{LinMal19,LeuLiu21b}.}
This generalizes the result of~\cite{LeuLiu21b} for the BTZ black hole to general dimensions.
\label{item:frT}

\item  We obtain a product formula that expresses the Jost function $\ff_k$ (and therefore the spectral amplitude $\fg_k$) in terms of the quasinormal mode frequencies. It extends the thermal product formula of~\cite{DodIos23}, which determines $G_{12}(k)$, i.e., the magnitude of $\fg_k$, by determining also its phase.

\een

\item \textit{Black hole singularity spectroscopy.} The black hole singularity is probed in two complementary ways:

\ben

\begin{figure}[t]
\centering
\includegraphics{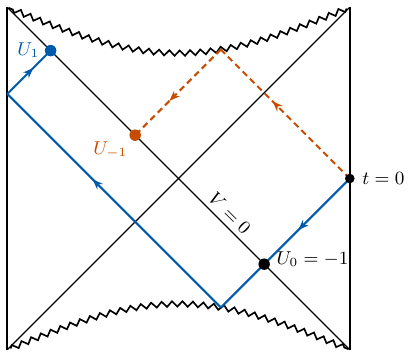}
\caption{Singularities of $\tilde \chi (U)$ from null rays. The past light ray from $t=0$ on the $R$ boundary gives the singularity at $U_0=-1$. Null rays reflected at the black hole singularity give two further singularities, at $U_{1} = - e^{2 \rz_s}$ (solid, reflected at the past singularity and then at the $L$ boundary) and $U_{-1} = - e^{-2 \rz_s^*}$ (dashed, reflected at the future singularity), with $\rz_s$ the tortoise coordinate of the singularity (with $\Im \rz_s = \pi/2$). In terms of $z_i = -U_i$, only $z_0=1$ is a singularity of $\sF (k';z)$ on the physical ($0$-th) sheet, while $z_0$ and $z_{\pm 1}$ all appear on the $\pm 1$ sheets, reached by going around $z_0$ in opposite directions. Rays with more reflections give singularities on higher sheets.}
\label{fig:sing}
\end{figure}

\item \textit{From the singularities of the translation form factor $\sF (k';z)$.} On its physical~($0$-th) sheet, the only singularity of $\sF (k';z)$ is the branch point at $z=1$. Further singularities appear on other sheets of its Riemann surface, and it is these that encode the black hole singularity. They have a simple origin. The function $\tilde \chi (U)$ is singular where the light cone of the boundary point at $t=0$ intersects the past horizon. Under analytic continuation, it also becomes singular at the points $U_i$ reached by null rays that are reflected at the black hole singularity and the boundary. A singularity of $\sF(k';z)$ arises when the translation $U \to U+s$ brings such a point to the bifurcation surface $U=0$, i.e., at $z_i = - U_i$. The locations $z_i$ thus encode the location of the black hole singularity. See Fig.~\ref{fig:sing}.

Near $z_i$, $\sF (k';z)$ has the form
\be \label{introsing}
 \sF (k';z)  \simeq C_i (\om')\, {\fg_{- \om'}^{(\text{AdS}_2)} \ov \fg_{-k'}}\, \Big(1-\frac{z}{z_i}\Big)^{-\frac{1}{2}-\nu-i\om'} \ ,
\ee
where $\fg_{\om}^{(\text{AdS}_2)}$ is the spectral amplitude for AdS$_2$, and $\nu = \De -{d \ov 2}$ with $\De$ the dimension of $\sO$. 
The prefactor $C_i$ encodes the ``scattering data''  for null rays reflected from the black hole singularity.\footnote{This is not a process of real-time propagation and scattering: the reflection amplitudes involved are properties of the wave equation continued around the black hole singularity, and in real time nothing is emitted by the black hole singularity.} Together, the locations $z_i$ and the prefactors $C_i (\om')$ provide a spectroscopy of the black hole singularity.

\item  \textit{From the behavior of $\fg_k$ at large $|\om|$.} The asymptotic form of the Jost function $\ff_k$ can be obtained by following the radial wave from the horizon to the boundary along a path in the complexified radial direction that goes around the black hole singularity, closely related to that used in the derivation of asymptotic quasinormal mode frequencies~\cite{CarNat04,NatSch04}. Going around the singularity generates a reflected wave, which contributes to $\ff_k$ a term that encodes, in frequency space, the location of the black hole singularity and the reflection amplitude there.\footnote{The same reflection amplitude (up to a convention-dependent factor of $i$) also appears in nonperturbative corrections to thermal correlation functions at large real frequencies~\cite{AfkCar25}.}

\een

The two are related by the integral transform between $\fg_k$ and $\sF (k';z)$: one probes the black hole singularity in position space along the horizon, the other in frequency space.

It is instructive to compare the singularities~\eqref{introsing} with the bouncing singularities discussed earlier. Both involve null propagation between the boundary and the black hole singularity, but they are singularities of different observables, in different variables, and have different physical interpretations. The bouncing singularities are singularities of thermal correlation functions in complex boundary time, and the corresponding null geodesics are understood as limits of spacelike geodesics. The singularities here are in the translation parameter $s$, at real boundary times. From the boundary perspective, the singularity of $\sF(k';z)$ at $z=1$ signals the appearance of $\sO^{(L)}$ in $\sO^{(R)} (x;s)$, and those at other $z_i$ are its counterparts on the other sheets.

\een

We also discuss some further aspects of $\sO^{(R)} (x;s)$ and HSMT correlators:
\ben
\setcounter{enumi}{5}

\item \textit{HSMT correlators in coordinate space.} The mixed correlator $G_+(x,k';s)$ is singular at $s=e^{-t}$, from the singularity of $\sF (k';z)$ at $z=1$, which signals the appearance of $\sO^{(L)}$. Surprisingly, the coordinate space correlator $G_+(x,x';s)$ is smooth there.

\item  \textit{Local structure of $\sO^{(R)} (x;s)$.} The front and tail structure of item~\ref{item:frT} is found by expressing $\sO^{(R)} (x;s)$ in terms of $\sO^{(R)} (t', q_i)$, i.e., in momentum space for the boundary spatial directions. When $\sO^{(R)} (x;s)$ is expressed in terms of the coordinate space operators $\sO^{(R)} (t', x_i')$, this front and tail structure persists for $s < 0$, but the expression becomes ill-defined for $s > 0$. In the latter case, we can still probe ``local features'' of $\sO^{(R)} (x;s)$ by examining the singular loci of $G_+(x,x';s)$ in $x'$ with $x$ and $s$ fixed: such singularities can be interpreted as arising when $x'$ coincides with, or is light-like separated from, the local features of $\sO^{(R)} (x;s)$. We illustrate this using the BTZ black hole.

\item \textit{Hidden $\mathfrak{sl}(2,\RR)$ algebra.} In AdS$_2$, the HSMT generators $\sG_\pm$ and the modular Hamiltonian $\hat H$ of the TFD state form an $\mathfrak{sl}(2, \RR)$ algebra~\cite{LinMal19} (see also~\cite{MalQi18}). We show that such an algebra is hidden in general dimensions, and emerges in the high frequency limit, i.e., when these operators act on states, or on smeared operators, supported at high frequencies.\footnote{See~\cite{OusFur23} for a discussion of the commutator of $\sG_\pm$ in a different regime, that of large modular times, where a two-dimensional Poincar\'e algebra emerges, and also~\cite{LasLeu24}.}
Away from this limit, the commutator $[\sG_+,\sG_-]$ can still be worked out exactly: acting on single-trace operators, it is diagonal in frequency and boundary spatial momentum, with eigenvalue a meromorphic function of the frequency specified by the spectral amplitude.

\een

\smallskip

\noindent {\bf Plan of the paper}

\smallskip

In Sec.~\ref{sec:TFD} we first describe the field theory setup and review basic properties of half-sided modular translations. We then introduce HSMT correlators and establish their properties, in particular by introducing the spectral amplitude and the translation form factor. In Sec.~\ref{sec:gravity} we discuss the gravity setup. In Sec.~\ref{sec:HSMTG} we relate the spectral amplitude of a holographic system to the Jost function of the bulk radial wave equation, and use this relation to study its analytic structure, its connection to quasinormal modes, and its behavior at large complex frequencies. In Sec.~\ref{sec:keyan} we study the analytic structure of the translation form factor and its bulk interpretation. We show how its singularities on other sheets encode the black hole singularity. In Sec.~\ref{sec:GenB} we discuss the evolution of boundary operators under half-sided modular translations, including the front and tail structure and the hidden $\mathfrak{sl}(2,\mathbb{R})$ algebra. In Sec.~\ref{sec:Corrs} we study HSMT correlators in coordinate space, and use their singularities to probe local features of evolved operators. We conclude in Sec.~\ref{sec:conc} with a discussion of immediate future directions.

In Appendix~\ref{app:Uplus} we give the relevant formulas for evolution under $\sG_+$. In Appendix~\ref{app:Jost} we derive the asymptotic behavior of the Jost function. In Appendix~\ref{app:prop} we discuss the propagation of singularities in the bulk, which is used in Appendix~\ref{app:details} to give the details of the ray-tracing calculation of Sec.~\ref{sec:keyan}.

\bigskip

\noindent {\bf Conventions and notations}

\smallskip

\noindent $\bullet$ The large-$N$ limit (equivalently, the $G_N \to 0$ limit) generally refers to the perturbative expansion in $1/N$, and does not necessarily mean only the leading-order term. By contrast, finite $N$ (or finite $G_N$) refers to treating $N$ (or $G_N$) exactly.

\noindent $\bullet$ The AdS radius is taken to be unity throughout.

\noindent $\bullet$ Unless explicitly indicated, we choose units such that the inverse temperature of the TFD state is $\b = 2 \pi$.

\noindent $\bullet$ $X$ denotes a bulk spacetime point and $x$ a boundary spacetime point, i.e., $X = (r, x) = (r, t, x^i)$. $\sum_x$ denotes integration over all boundary directions, including time. Boundary spatial coordinate for BTZ ($d=2$) is denoted as $\chi$. 

\noindent $\bullet$ Boundary momenta are denoted by $k = (\om, q_i)$, with $k \cdot x = - \om t + q_i x^i$. $\sum_k$ denotes integration over continuous components and summation over discrete ones, with $\sum_\om \equiv \int {d \om \ov 2 \pi}$ and $\sum_q \equiv \int 
{{\mathrm{d}}^{d-1} q_i \ov (2 \pi)^{d-1}}$ for continuous spatial momenta. 

\noindent $\bullet$ $\delta$-function convention: $\delta_{k,k'} = 2\pi \delta(\omega-\omega') \delta_{q,q'}$, where $\delta_{q,q'} = (2\pi)^{d-1}\delta^{d-1}(q_i-q_i')$ for continuous $q_i$.

\noindent $\bullet$ $\simeq$ means that only the leading behavior is kept, e.g., the most singular term of a function near a singularity.

\section{Thermofield double state and half-sided modular translations}\label{sec:TFD}

In this section we discuss some basic properties of half-sided modular flow and correlation functions involving such flowed operators. While our results are general, for our later applications we use the thermofield double (TFD) state as a specific illustration. 

\subsection{The CFT setup} \label{sec:bdset}
Consider a CFT on a $d$-dimensional spacetime $M = \RR \times \Sig$, where the spatial manifold $\Sig$ is either the sphere $S^{d-1}$
or flat space $\RR^{d-1}$. For notational convenience, we use Cartesian coordinates $x^i$ for the spatial directions and denote full spacetime coordinates as 
\be
x = (t, x^i) \ .
\ee
All subsequent equations can be readily adapted to the compact case. We assume throughout that the theory is rotationally invariant on $\Sig$. We also assume time reversal and parity symmetries. 

Now consider two copies of the CFT  in the thermofield double state $ \ket{\Psi_\b}$. 
We take the spacetime coordinates in CFT$_L$ to be reflections of those in CFT$_R$, i.e., 
\be \label{corM}
(t_L, x^i_L) \sim - (t_R, x^i_R) \ .
\ee
We will subsequently suppress subscripts $L$ and $R$ on coordinates as the coordinates will only appear as arguments of  $L$ and $R$ operators, which makes their meaning unambiguous.  We define the energy basis of $\sH_L$ to be related to that in $\sH_R$ by a $\sC \sR \sT$ transform $\Th$, i.e., 
\be \label{staM}
\ket{E, p_i}_L \sim \Th \ket{E, p_i}_R \ .
\ee
In both~\eqref{corM} and~\eqref{staM}, $\sim$ denotes an isomorphism between the two theories. With this isomorphism, we can then define an anti-unitary operator $J$ in $\sH_L \otimes \sH_R$ which acts on the energy basis as a swap,
\be 
J \ket{E, p_i}_L \otimes \ket{E', p_i'}_R =  \ket{E', p_i'}_L \otimes   \ket{E, p_i}_R  \ .
\ee
It satisfies $J^2 = \bid$. 
Acting on Hermitian local operators we have 
\be 
J \sO^{(R)} (x) J = \sO^{(L)} (x) \ .
\ee
We accordingly define the momentum space operator by 
\bega \label{oFou}
\sO^{(R)} (x) = \sum_k e^{i k \cdot x} \sO^{(R)} (k) \,, \quad \sO^{(L)} (x) = \sum_k e^{-i k \cdot x} \sO^{(L)} (k) \,, \\
J \sO^{(R)} (k) J = \sO^{(L)} (k)  \ .
\end{gather} 

The TFD state $\ket{\Psi_\b}$ can be written as  
\be 
\ket{\Psi_\b} = {1 \ov \sqrt{Z_\b}} \sum_{E, p_i} e^{- {\b \ov 2} E} \ket{E, p_i}_L \otimes \ket{E, p_i}_R \,,
\ee
where $Z_\b$ is the thermal partition function. $\ket{\Psi_\b}$  is invariant under the action of $J$,  and is annihilated by 
\be
    \hat H  \equiv H_R - H_L \,, \qquad \hat P_i \equiv P_{R,i} - P_{L,i} \ .
\ee

In the large $N$ limit, we can build a GNS Hilbert space $\sH_{\Psi_\b}^{(\rm GNS)}$ using $\ket{\Psi_\b}$ and the algebras generated by single-trace operators of CFT$_R$ and CFT$_L$.  It has been argued in~\cite{LeuLiu21a,LeuLiu21b} that the representations $\sY_R$ and $\sY_L$ of  the algebras generated by single-trace operators associated with CFT$_R$ and CFT$_L$ on $\sH_{\Psi_\b}^{(\rm GNS)}$ are type III$_1$ above the Hawking-Page temperature, explaining the non-factorization of the dual Schwarzschild black hole geometry. Below we will use $\ket{\Om}$ to denote the GNS vacuum vector, i.e. the vector in $\sH_{\Psi_\b}^{(\rm GNS)}$ corresponding to $\ket{\Psi_\b}$. 
On $\sH_{\Psi_\b}^{(\rm GNS)}$, only $\hat H$ and $\hat P_i$ are defined ($H_{R,L}$ and $P_{R,i}, P_{L,i}$ are no longer separately defined). We have 
\be 
\hat H \ket{\Om} = \hat P_i \ket{\Om} =0\,, \qquad J \ket{\Om} = \ket{\Om} \,,
\ee
and local operators in $\sY_R, \sY_L$ are translated by the action of $\hat H$ and $\hat P_i$ as 
\be
e^{- i \hat P \cdot x} \sO^{(R,L)} (0) e^{i \hat P \cdot x}  = \sO^{(R,L)} (x)\,, \qquad \hat P \cdot x = - \hat H t + \hat P_i x^i \ .
\ee
From the definition of the TFD state, we also have\footnote{For notational simplicity we use the same notation $\sO^{(R)}$ for a single-trace operator in CFT$_R$ and its representation in $\sH_{\Psi_\b}^{(\rm GNS)}$.}
\be \label{Refl1}
  \mathcal{O}^{(R,L)}(t,x^i)|\Omega\rangle = \mathcal{O}^{(L,R)}(t\mp i\beta/2,x^i)|\Omega\rangle \ .
\ee

Thermal correlation functions such as the Wightman function
\be \label{enb0}
    G_+ (x-x') = {1 \ov Z_\b} \Tr \le(e^{-\b H} \sO (x) \sO(x') \ri) = \vev{\Psi_\b|\sO^{(R)} (x) \sO^{(R)} (x')|\Psi_\b}
\ee
are represented in $\sH_{\Psi_\b}^{(\rm GNS)}$ as correlation functions in $\ket{\Om}$, i.e. 
\be \label{enb}
    G_+ (x-x') = \vev{\Om|\sO^{(R)} (x) \sO^{(R)} (x')|\Om} \ .
\ee
Similarly, we have 
\begin{align}
    G_- (x-x') &= \vev{\Om|\sO^{(R)} (x') \sO^{(R)} (x)|\Om} = G_+ (x'-x) \,,   \\
    G_R (x-x') &= i \th (t-t') \vev{\Om|[\sO^{(R)} (x) ,\sO^{(R)} (x')]|\Om}  \ .
\end{align}
In momentum space we have 
\be \label{hsn0}
    \vev{\sO^{(R)} (k) \sO^{(R)} (k')}  =\de_{k + k',0} G_+ (k) \,, \quad 
    G_- (k) = G_+ (-k) \,, \quad 2\,{\rm Im} \, G_R (k) =  \rho(k), 
\ee
where $\rho (k) \equiv G_+ (k) - G_- (k)$ is the spectral density and  
\be
k =  (\om, q_i) 
\ee
denotes the quantum numbers associated with translations generated by $\hat H$ and $\hat P_i$.
We can also consider mixed $L$ and $R$ correlators 
\bega
    G_{12} (x-x') = \vev{\Om|\sO^{(R)} (x) \sO^{(L)} (x')|\Om} = G_+ (t- t'- \tfrac{i\beta}{2}, x^i-x'^i) \,, 
    \\
    G_{21} (x-x') = \vev{\Om|\sO^{(L)} (x) \sO^{(R)} (x')|\Om} = G_+ (t- t'- \tfrac{i\beta}{2}, x^i-x'^i) \,, 
    \\
    \label{hsn1}
    \vev{\sO^{(R)} (k) \sO^{(L)} (k')} = G_{12} (k)  \de_{k, k'} \,, \qquad G_{12} (k) = e^{-{\b \om \ov 2}} G_+ (k) \,, \\
    \vev{\sO^{(L)} (k) \sO^{(R)} (k')} = G_{21} (k) \de_{k, k'} \,, \qquad G_{21} (k) = e^{{\b \om \ov 2}} G_+ (-k)  \ .
\end{gather} 
By definition, $G_+(t,x^i)$ is analytic in the strip $\mathrm{Im}\,t \in (-\beta,0)$, while $G_-(t,x^i)$ is analytic in the strip $\mathrm{Im}\,t \in (0,\beta)$. They are related by the KMS relations 
\be \label{kmsr}
G_+ (t, x^i) = G_- (t + i \b, x^i) \,, \qquad G_+ (t-i \b, x^i) = G_- (t, x^i) \,,
\ee
which in momentum space become 
\be \label{kmsk}
    G_+ (-k) = G_- (k) =e^{-\beta\om} G_+ (k) \,, \qquad
    G_{12} (k) = G_{12} (-k) = G_{21} (k) \ .
\ee

At the leading order in $1/N$ expansion, the theory of $\sO^{(R,L)}$ is given by a generalized free theory. We can thus expand them in modes, 
\be \label{bdo0}
	\sO^{(\al)} (x) = \sum_k u^{(\al)}_k(x) a^{(\al)}_k \,, \quad \al \in \{R, L\}\,, 
\ee
where 
the oscillators $a^{(\al)}_k$ satisfy 
\bega  
    (a_k^{(\al)})^\da = a_{-k}^{(\al)} \,, \qquad [a_k^{(\al)} , a_{k'}^{(\b)}] = \ep(\om) \de_{k+k',0}  \de_{\al \b} \,, 
    \qquad a_{k}^{(\al)}  \ket{\Om}  = e^{-\frac{\beta\omega}{2}} a_{-k}^{(\bar \al)} \ket{\Om} \,, 
    \label{cosc1}
\end{gather} 
where $\epsilon(\omega)$ is the sign function, and $(\bar{R},\bar{L}) = (L,R)$.
Note that
\begin{alignat}{2}
    e^{i \hat H t} a_k^{(R)} e^{- i  \hat H t} &= e^{- i \om t} a_k^{(R)}\,, \qquad &&e^{- i \hat P_i  x^i} a_k^{(R)} e^{ i \hat P_i  x^i} = e^{i q_i x^i} a_k^{(R)} \,, \\
    e^{i \hat H t} a_k^{(L)} e^{- i  \hat H  t} &= e^{ i \om t} a_k^{(L)}\,, \qquad &&e^{- i \hat P_i  x^i} a_k^{(L)} e^{ i \hat P_i  x^i} = e^{-i q_i x^i} a_k^{(L)}  \ .
\end{alignat}
The mode functions $u_k^{(\al)} (x)$ can be expanded as  
\be \label{bdo1}
    \quad u^{(R)}_k(x) = {1 \ov \sqrt{2 |\om|}} N_k  e^{i k \cdot x}\,, \qquad k \cdot x = - \om t +  q_i x^i \,, \qquad
    \sO^{(R)} (k) ={N_k  \ov \sqrt{2 |\om|}}  a_k^{(R)} \,,
\ee
where $N_k$ can be chosen to be positive (by absorbing its phase into the definition of $a_k^{(R)}$), so it satisfies
\be
    N_k =N_{-k} \ .
\ee
Also note  
\be \label{bdo2}
    u_{k}^{(L)} (x)  = u_{k}^{(R) *} (x) =  u_{-k}^{(R)} (x) \,, \qquad J a_{k}^{(R)} J = a_{k}^{(L)}  \ .
\ee
The normalization $N_k$ can be deduced from the two-point thermal Wightman function~\eqref{enb} as follows. Plugging~\eqref{bdo0} and~\eqref{bdo1} into~\eqref{enb} and using
\be\label{Acor}
    \langle\Omega| a^{(R)}_k  a^{(R)}_{k'}|\Omega\rangle = {e^{{\b \om \ov 2}} \ov 2 \sinh {\b|\om| \ov 2}} \de_{k +k',0} \,, 
\ee
we find 
\be\label{heb}
    G_+ (k) = N_k^2 {e^{\frac{\beta\omega}{2}} \ov (2 \om) (2 \sinh {\b \om \ov 2})} \,,
\ee
which can be used to find $N_k$ from $G_+ (k)$. Note that
\be \label{heb12}
    G_{12} (k) =  {N_k^2 \ov (2 \om) (2 \sinh {\b \om \ov 2})} = {\b \ov 8 \pi^2} N_k^2 \, \Gamma(\tfrac{i\beta}{2\pi}\omega) \Gamma(-\tfrac{i\beta}{2\pi}\omega)\ .
\ee

\subsection{Half-sided modular flows}

For notational simplicity we will choose unit of time $t$ such that $\b =2 \pi$ for the rest of this section. 

An important implication of the emergent type $\mathrm{III}_1$ structure is the emergence of ``symmetry'' operators 
$\sG_\pm$~\cite{LeuLiu21a,LeuLiu21b} which have the following properties~\cite{Bor92,Wie93a,Wie93b,AraZsi05,Bor00}: 
\ben 
    \item {\bf Positivity}. 
    \be
        \sG_\pm \geq 0 \ .
    \ee
    Furthermore, they are densely defined on  $\sH_{\Psi_\b}^{(\rm GNS)}$. 
    \item {\bf $\ket{\Om}$ is invariant under their evolutions.}
    \be\label{invF}
        \sG_\pm \ket{\Om} = 0\,, \qquad U_\pm (s) \ket{\Om} = \ket{\Om} \,, \qquad U_\pm (s) \equiv e^{- i \sG_\pm s} \ .
    \ee
    \item {\bf Commutators with $J$, $\hat H$ and $\hat P_i$}:
    \be\label{eun1}
    J \sG_\pm J = \sG_\pm \,, \qquad [\sG_\pm, \hat H] = \pm i  \sG_\pm \,, \qquad [\sG_\pm , \hat P_i ] =0  \ .
    \ee
    Note that 
    \be\label{eun2}
    e^{i \hat H t} U_\pm (s)  e^{- i \hat H t} =  U_\pm (e^{\pm t} s) \ .   
    \ee 

\item  {\bf Translation of time band algebras}. Let $\sN_t$ be the algebra generated by single-trace operators $\sO (x')$ in CFT$_R$ with $t' < t$. Then
\be \label{Nts}
e^{i \sG_- s} \sN_t e^{- i \sG_- s} = \sN_{t_s} \ , \quad t_s \equiv t - \log (1 - s e^t) \ , \qquad s < e^{-t} \ .
\ee
As $s \to e^{-t}$, $t_s \to \infty$, and $\sN_{t_s}$ becomes the full single-trace algebra $\sY_R$ of CFT$_R$. There is a similar statement for $\sG_+$, with time bands $t' > t$.

\een

From the Jacobi identity of $\hat H, \sG_+,$ and $\sG_-$,
\be
[\hat H, [\sG_+, \sG_-]] = [[\hat H, \sG_+], \sG_-] + [\sG_+, [\hat H, \sG_-]] =0 \,,
\ee
we conclude that $[\sG_+, \sG_-]$ commutes with $\hat H$. We can then write 
\be\label{jenO}
 [\sG_+, \sG_-] =  h (\hat H, \hat P_i) \,,
\ee
for some function $h$. We will see below that for holographic systems, $h (\hat H, \hat P_i)$ depends on the operator $\sO$ on which these generators act, and thus this is not a Lie algebra in the standard sense.

From~\eqref{eun1}, we also have 
\be\label{comHg}
\sG_\pm \hat H = (\hat H \pm i) \sG_\pm \quad \implies \quad \sG_\pm f (\hat H) = f(\hat H \pm i) \sG_\pm  \,,
\ee
for any function $f (z)$ which can be analytically continued to the strip $\Im z \in [-1,1]$. 

We are interested in the evolution in the emergent ``time'' $s$ generated by $U (s)$ (here $U(s)$ can be either of $U_\pm (s)$) ,
\be \label{iso}
\sO^{(\al)} (x; s) \equiv U^\da (s) \sO^{(\al)} (x) U (s) \ .
\ee
Introducing the transformation matrix $\tilde{\Lambda}$
\be
U^\da (s) {1 \ov \sqrt{|\om|}} a_{k}^{(\al)} U(s) = \sum_{k',\beta} \tilde \Lam_{k k'}^{\al \b}  (s)   {1 \ov \sqrt{|\om'|}} a_{k'}^{(\b)} \,,
\ee
we can express the evolution~\eqref{iso} momentum space as 
\begin{align} 
    \mathcal{O}^{(\alpha)}(k;s) &= \sum_{k',\beta} K^{\alpha\beta}(k,k';s)\, \mathcal{O}^{(\beta)}(k') \,, \label{eq:bdry-kernels}
\end{align}
where the evolution kernel $K^{\alpha\beta}(k,k';s)$ is given by
\be\label{defK}
K^{\al\beta} (k, k';s) = {N_k  \ov N_{k'} }\, \tilde  \Lam_{k k'}^{\al \b}  (s)  \ .
\ee
We can also consider evolution in coordinate space or mixed coordinate-momentum space by Fourier transforming~\eqref{eq:bdry-kernels}
and~\eqref{defK}. More explicitly, 
\bega
  \mathcal{O}^{(\alpha)}(x;s) = \sum_{k',\beta} K^{\alpha\beta}(x,k';s)\, \mathcal{O}^{(\beta)}(k') \,, \\
   \mathcal{O}^{(\alpha)}(x;s) = \sum_{x',\beta} K^{\alpha\beta}(x,x';s)\, \mathcal{O}^{(\beta)}(x') \,, 
  \end{gather} 
with 
  \begin{align}
    K^{\al\beta} (x, k';s) & = \sum_{k} e^{i \eta_\al k \cdot x} K^{\al\beta} (k, k';s)  \,, \label{eq:bdry-momentum-kernel} \\
    K^{\al \b} (x,x';s)  &    = \sum_{k, k'}  e^{i \eta_\al k \cdot x - i \eta_\b k' \cdot x'}K^{\al\beta} (k, k';s) \,,
    \label{eq:bdry-position-kernel}
\end{align}
where $\eta_R = 1$ and $\eta_L =-1$.

In~\cite{LeuLiu21b},  $\tilde \Lam^{\al \b}_{kk'}(s)$ was determined up to a phase factor. Below we give the expressions for $U_- (s)$ and suppress the subscript $``-"$ for notational simplicity. Those for $U_+ (s)$ can be obtained with the change of a few signs and are given explicitly in Appendix~\ref{app:Uplus}.
\begin{alignat}{2}
    \tilde \Lam^{RR}_{kk'}(s) &= \bca  \tilde C_{kk'} (-s)& s < 0 \cr
    {\sinh \pi \om \ov \sinh \pi \om'}   \tilde  C_{k k'} (s)  & s > 0 \quad
    \eca \quad
    &&\tilde \Lam^{RL}_{kk'}(s) = \bca  0 & s < 0 \cr
    {\sinh \pi (\om + \om') \ov \sinh \pi \om'}  \tilde C_{k\, -k'} (s)  & s > 0
    \eca \,, \label{lam1} \\
    \tilde \Lam^{LL}_{kk'}(s) &= \bca  {\sinh \pi \om \ov \sinh \pi \om'}    \tilde C_{-k \,- k'} (-s) & s < 0 \cr
    \tilde C_{-k \, -k'} (s)  & s > 0 \quad
    \eca \; 
    &&\tilde \Lam^{LR}_{kk'}(s) = \bca   {\sinh \pi (\om + \om') \ov \sinh \pi \om'}  \tilde C_{- k k'} (-s)  & s < 0 \cr
    0  & s > 0 \eca \,, \label{lam2}
\end{alignat}
where the matrix $\tilde C_{kk'}(s)$ has the form\footnote{We use $\tilde{\Lambda}_{kk'}$ and $\tilde{C}_{kk'}$ to distinguish these matrix elements from $\Lambda_{kk'}$ and $C_{kk'}$ in \cite{LeuLiu21b}, from which both differ by a factor of $\sqrt{|\omega'|/|\omega|}$.} 
\bega
    \label{genSt} 
    \tilde C_{kk'} (s)  = {\tilde \fg_k \ov \tilde \fg_{k'}} I_{\om \om'} (s) \de_{qq'} \,, \\
   \tilde \fg_k \equiv e^{i \ga_k} \sqrt{\Ga (i \om) \Ga (-i \om)} \,, \quad \ga_{-k} = -\ga_k \,, \quad I_{\om \om'} (s) \equiv s^{- i (\om -\om')} \Ga (i (\om-\om') +\ep)  \ .
    \label{genSt1} 
\end{gather} 
Here, $e^{i \ga_k}$ is a system-dependent phase factor, and it represents the only part of the action of $U (s)$ that varies between systems.
Note that $I_{\om \om'} (s) $ is defined only for $s > 0$ and 
\be 
\lim_{s \to 0} I_{\om \om'} (s) = 2 \pi \de (\om-\om') = \de_{\om \om'}   \quad \implies \quad
 \lim_{s \to 0}  \tilde C_{kk'} (s)  = \de_{kk'} \ .
\ee
Using~\eqref{lam1}--\eqref{genSt1} we can write the evolution kernel~\eqref{defK} as 
\bln\label{krr}
    K^{RR} (k, k';s) & = { \fg_{k}   \ov \fg_{k'}}  \de_{q q'}   \bca   I_{\om \om'} (-s) &  s < 0 \cr
    {\sinh \pi \om \ov \sinh \pi \om' } I_{\om \om'} (s) &  s > 0 
    \eca, \\ 
    \label{krl}
    K^{RL} (k, k';s) & = { \fg_{k}   \ov  \fg_{-k'}}  \de_{q,-q'}   \bca  0 &  s < 0 \cr
    {\sinh \pi (\om + \om') \ov \sinh \pi \om' } I_{\om, - \om'} (s) &  s > 0 
    \eca,\\
    \label{tgk}
  \fg_k & \equiv    \tilde \fg_k  N_k = N_k  e^{i \ga_k} \sqrt{\Ga (i \om) \Ga (-i \om)}  = e^{i \ga_k} \sqrt{4 \pi G_{12} (k)} \,,
\end{align}
and similarly for the others. From the last expression, we can also write 
\be 
G_{12} (k) = {1 \ov 4 \pi}  \fg_k  \fg_{-k} \ .
\ee
We thus see that the Wightman function $G_{12} (k)$ and the phase factor $e^{i \ga_k}$ in the transformation matrix $\tilde \Lam$ naturally 
combine into a single complex quantity $ \fg_k$ with $\sqrt{4 \pi G_{12} (k)}$ being its modulus (for real $k$). We will refer to $\fg_k$ as the spectral amplitude.

\subsection{Correlation functions of half-sided modular flowed operators} \label{sec:corr}

We now consider two-point functions of boundary operators evolved under half-sided modular translations~\eqref{iso}, such as
\be
  G_+ (x,s; x',s') \equiv \langle \Om| \mathcal{O}^{(R)}(x,s)\mathcal{O}^{(R)}(x',s')|\Om \rangle \ .
\ee
For definiteness, we restrict to $U_- (s) = e^{-i \sG_- s}$, which we denote simply by $U(s)$; the analogous analysis for $U_+ (s)$ follows straightforwardly up to a few sign changes.

\subsubsection{General properties} \label{sec:corr1}

  Using the invariance~\eqref{invF} of $\ket{\Om}$ under the flow, we see the above expression depends only  on $s-s'$, 
  \be
  G_+ (x,s; x',s')  =  \vev{\Om|\sO^{(R)} (x) U(s-s') \sO^{(R)} (x')|\Om} \ .
\ee
We can thus focus on 
\begin{align}
    G_+(x,x';s) & \equiv \langle \Om| \mathcal{O}^{(R)} (x,s) \mathcal{O}^{(R)} (x') |\Om \rangle
    = \vev{\Om|\sO^{(R)} (x) U(s) \sO^{(R)} (x')|\Om} \,,
  \\
    G_-(x,x';s) & \equiv  \langle  \Om| \mathcal{O}^{(R)} (x') \mathcal{O}^{(R)} (x,s) |\Om \rangle 
    = \vev{\Om|\sO^{(R)} (x') U(-s) \sO^{(R)} (x)|\Om}   ,
\end{align}
to which we refer as HSMT correlators. 
Note that 
\be\label{gpm00}
   G_-(x,x';s) = G_+ (x', x; -s)  \ .
\ee

In the presence of $s$-evolution, we no longer have translation symmetry in boundary time $t$, i.e. $G_+ (x,x';s)$ depends on both $t$ and $t'$ rather than $t-t'$. From~\eqref{eun2}, we can nevertheless derive a ``generalized'' time-translation relation 
\begin{alignat}{2}
    \label{g11}
    G_+ (x,x';s) 
    &= G_+ (x-x',0; e^{t'} s) 
    &&= G_+ (0,x'-x; e^{t} s) , \quad t,t' \in \RR \\
    G_- (x,x';s) 
    &= G_- (x-x',0; e^{t'} s) &&= G_- (0, x'-x; e^{t} s), \quad t,t' \in \RR  \ .
    \label{g11-}
\end{alignat}
We can also consider their momentum space and mixed coordinate-momentum counterparts,
\begin{align}
    G_\pm (x,k';s) &\equiv \sum_{x'} e^{-i k' \cdot x'} G_\pm (x,x';s) \,, \\
    G_\pm (k,k';s) &\equiv \sum_{x,x'} e^{- i k \cdot x- i k' \cdot x'}  G_\pm (x,x';s)  \ .
\end{align}
Equations~\eqref{g11}--\eqref{g11-} imply that 
    \be \label{modT}
        G_\pm (x, k';s) = e^{-i k' \cdot x} G_\pm (k'; s e^t)\,, \quad
        G_\pm (k'; se^t) \equiv \sum_{x'} e^{-i k' \cdot x'}   G_{\pm} (0,x'; e^{t} s), \quad t \in \RR  \ .
    \ee 

Since $\mathcal{G}_{\pm}$ are positive operators, it follows that $G_+(x,x'; s)$ is analytic for $\mathrm{Im}\,s<0$, while $G_-(x,x'; s)$ is analytic for $\mathrm{Im}\,s>0$. The same holds if we Fourier transform either/both coordinates to momentum space. 

Under $s$-evolution, the KMS relation~\eqref{kmsr} is also modified. We find instead (suppressing the spatial coordinates)
 \begin{align}
        G_+(t,t';s) =
     \begin{cases}
            G_-(t+2\pi i,t'; s) \,, & s>0 \\
            G_-(t,t'-2\pi i; s) \,, & s<0
        \end{cases} \,. \label{eq:generalized-KMS-position}
    \end{align}
To see this, recall that the Tomita operator 
\be 
    S = J \De^\ha\,, \qquad \De 
    = e^{-\beta\hat{H}} \,,
\ee
has the property 
\be 
    S A \ket{\Om} = A^\da \ket{\Om} \,, \quad A \in \sY_R \ . \label{eq:Tomita}
\ee
It then follows that for $A, B \in \sY_R$ and $s \in \RR$,
\bln\label{Uid}
   \vev{\Om|A U(s) B|\Om} &= \vev{A^\da \Om|U(s)  J \De^\ha B^\da| \Om} 
    = \vev{J \De^\ha A \Om |J  U(-s) \De^\ha B^\da|\Om} \\
    & = \vev{\Om|B \De^\ha U(s) \De^\ha A|\Om}  \ .
     \label{Uid1}
     \end{align}
 Note from~\eqref{eun2}, 
    \begin{align}\label{sgaX}
        \Delta^{-i\alpha} U(s) \Delta^{i\alpha} = U(e^{-2\pi \alpha} s) = e^{-i \mathcal{G}_- e^{-2\pi\alpha} s} , \quad \alpha \in \mathbb{R} ,
    \end{align}
    and to simplify~\eqref{Uid1}, we would like to analytically continue $\alpha$ in the above equation to ${i \ov 2}$ or $-{i \ov 2}$. Since $e^{- i \sG_- s}$ is analytic for $\Im s < 0$, for $s > 0$ ($s<0$), we need to choose $\al = {i \ov 2}$~($\al = -{i \ov 2})$, i.e., 
    \be
    \De^\ha U(s) \De^\ha = \bca  U(e^{- i \pi} s) \De  & s > 0 \cr
  \De \, U(e^{i \pi} s)    & s < 0 
    \eca 
    \ee
 Taking $A = \sO^{(R)} (x)$ and $B = \sO^{(R)} (x')$, we thus find~\eqref{eq:generalized-KMS-position}. 
 It can be checked that,  for $s>0$, $G_-(t,t';s)$ is analytic for $\mathrm{Im}\,t \in (0,2\pi)$ and, for $s<0$, it is analytic for $\mathrm{Im}\,t' \in (-2\pi,0)$.

 Now Fourier transforming~\eqref{eq:generalized-KMS-position} in both $x$ and $x'$ to momentum space, we find 
 the corresponding modified KMS relations in momentum space,
   \begin{align}
        G_+(k,k';s) =
        \begin{cases}
            e^{-2\pi\omega'} G_-(k,k';s) \,, & s<0 \\
            e^{2\pi \omega} G_-(k, k';  s) \,, & s>0
        \end{cases} \,. \label{eq:generalized-KMS-momentum}
    \end{align} 
If we only Fourier transform~\eqref{eq:generalized-KMS-position} in $x'$ to $k'$, we have instead 
 \begin{align}
        G_+(x,k';s) =
        \begin{cases}
            e^{-2\pi\omega'} G_-(x,k';s) \,, & s<0 \\
           G_-(t + 2 \pi i, x^i, k'; s) \,, & s>0
        \end{cases} \,.    \end{align}    
  
 \subsubsection{Finer structure} 
 
 Using~\eqref{eq:bdry-kernels}--\eqref{defK} and the explicit expressions~\eqref{lam1}--\eqref{genSt1} for $\tilde \Lam^{\al \b}$, we can obtain more detailed information about the structure of HSMT correlators.
  
More explicitly, from~\eqref{oFou} and~\eqref{eq:bdry-kernels}, 
\bln 
    G_+ (k,k';s) & = \vev{\Om|U^\da (s)\sO^{(R)} (k) U(s) \sO^{(R)} (k')|\Om} \\
    & = \sum_{k'', \al} K^{R\al} (k, k'';s) \vev{\Om|\sO^{(\al)} (k'')  \sO^{(R)} (k')|\Om} \,,
\end{align}
and similarly with $G_- (k,k';s)$.
Using~\eqref{hsn0} and~\eqref{hsn1}, we then find that (no sum over $k'$ below)
\begin{align}
    G_{\pm}(k,k';s) &= \mathcal{F}_{\pm}(k,k';s) \, G_{\pm}(-k') \,, \\
    \mathcal{F}_{\pm}(k,k';s) & \equiv  K^{RR}(k,-k';s) + e^{\pm \pi\omega'} K^{RL}(k,k';s) \,, \qquad s\in \mathbb{R} \, . \label{eq:bdry-momentum-kernels-mathcalFpm-identity}
\end{align}
Since $\sG_-$ is a positive operator,  $G_+ (k,k';s)$  (and $\sF_+$) is analytic in the lower-half complex $s$-plane, while $G_- (k,k';s)$ (and $\sF_-$) is analytic in the upper-half complex $s$-plane.
From~\eqref{defK} and~\eqref{lam1}, $K^{RL} \propto \tilde \Lam^{RL} =0$ for $s < 0$. We then find that 
\be
\mathcal{F}_{+}(k,k';s)  = \mathcal{F}_{-}(k,k';s) \,, \qquad s < 0 \ .
\ee
Since $\sF_+ (k,k';s)$ and $\sF_- (k,k';s)$ agree on the negative real axis, they are not independent functions, but rather two halves of a single function $\sF (k,k';s)$ that is analytic on the complex $s$-plane away from a branch cut along the positive real axis.
In particular, along the real axis, 
\be
\mathcal{F}_{\pm}(k,k';s)  = \mathcal{F}(k,k';s \mp i\epsilon) \,, \qquad s \in \RR \ .
\ee

We have thus shown:
\begin{prop} \label{prop:mathcalF}
      There exists a function $\mathcal{F}(k,k';s)$, analytic in $s\in\mathbb{C}\backslash (0,\infty)$, such that
    \begin{alignat}{2}
        G_{\pm}(k,k';s) &= \mathcal{F}(k,k';s \mp i\epsilon) \, G_{\pm}(-k') \,, 
        \qquad && s \in \RR \,, \label{eq:mathcalF-identities} \\
        \mathcal{F}(k,k';s\mp i\epsilon) &= K^{RR}(k,-k';s) + e^{\pm \pi\omega'} K^{RL}(k,k';s ) \,, \qquad && s\in \mathbb{R} \,.
        \label{exsF}
    \end{alignat}
The branch point at $s=0$ signals the presence of $\sO^{(L)} (k')$ in $\sO^{(R)} (k;s)$ for $s > 0$. 
 \end{prop}

Substituting ~\eqref{krr}--\eqref{tgk} into~\eqref{eq:mathcalF-identities}--\eqref{exsF}, we find
\begin{align}
    \mathcal{F}(k,k';s) 
    &= { \fg_{k}   \ov \fg_{-k'}}  (-s)^{- i (\om +\om')} \Ga (i (\om+\om') +\ep)\de_{q, -q'} \,, \qquad s \in \CC\backslash (0,\infty) \,, \label{scf00} \\
    G_{\pm}(k,k';s) &=
    {1 \ov 4 \pi}  \fg_{k}  \fg_{k'}  \, \de_{q , -q'} \times \bca
        e^{\mp \pi \om'}  I_{\om,- \om'} (-s)  \,, &  s < 0 \cr 
        e^{\pm \pi \om}   I_{\om, - \om'} (s) \,, & s > 0 
    \eca \ .
    \label{gpm01}
\end{align}
We thus find that up to kinematic factors, HSMT correlators are fully controlled by the spectral amplitude $\fg_k$ introduced earlier in~\eqref{tgk}.  Note that~\eqref{gpm01} satisfies~\eqref{eq:generalized-KMS-momentum}.

From~\eqref{exsF}, knowledge of $\sF$ can be used to extract the kernels $K^{RR}$ and $K^{RL}$. More explicitly, introduce the discontinuity and average of $\mathcal{F}(k,k';s)$ across the branch cut
\bln
    \sF_{\rm dis} (k,k';s)  & \equiv \sF (k,k';s + i \ep)  -  \sF (k,k';s - i \ep) \nonumber \\
    &=  -2 \sinh(\pi \om')  K^{RL}(k,k';s ) \,, \\
    \sF_S (k,k';s)  & \equiv \ha \le( \sF (k,k';s + i \ep)  +  \sF (k,k';s - i \ep) \ri) \nonumber \\
    & =  K^{RR}(k,-k';s) + \cosh(\pi \om') K^{RL}(k,k';s ) \ .
\end{align}
We can thus write
\begin{align}
    K^{RR}(k,k';s) &= \mathcal{F}_S (k,-k';s) - \frac{\coth(\pi\omega')}{2}  \mathcal{F}_{\rm dis} (k,-k';s) \,, \label{eq:bdry-momentum-kernels-mathcalF-1} \\
    K^{RL}(k,k';s ) &= - {1 \ov 2 \sinh \pi \om'} \, \sF_{\rm dis} (k,k';s) \,. \label{gsa}
\end{align}

Note that since the right hand sides of~\eqref{eq:mathcalF-identities}--\eqref{exsF} depend only on $k'$ non-trivially, we can Fourier transform equations~\eqref{eq:mathcalF-identities}--\eqref{gsa} in $k$, so all equations apply with $k$ replaced with $x$. For example,~\eqref{eq:mathcalF-identities}--\eqref{exsF} become  
\begin{align}
    G_{\pm}(x,k';s) & = \mathcal{F}(x,k';s \mp i\epsilon) \, G_{\pm}(-k') \,, \label{nab0} \\
    \mathcal{F}(x,k';s\mp i\epsilon) &= K^{RR}(x,-k';s) + e^{\pm \pi\omega'} K^{RL}(x,k';s ) \,.\label{nabs} 
\end{align}
Fourier transforming~\eqref{scf00} in $k$ leads to
\begin{align}
    \mathcal{F}(x,k';s) &= e^{-ik'\cdot x}\mathcal{F}(k';se^t) \,, \label{kjs} \\
    \mathcal{F}(k';se^t) &= {1 \ov  \fg_{-k'}}  \int {\mathrm{d} \om \ov 2 \pi} \, (-s e^t)^{-i \om} \,  \fg (\om - \om', -q'_i) \Ga (i \om + \ep)  \ . \label{kjs10}
\end{align}
Along with~\eqref{nab0}, equation~\eqref{kjs} recovers~\eqref{modT}. Similarly to~\eqref{eq:bdry-momentum-kernels-mathcalF-1}--\eqref{gsa}, we have 
\begin{align}
    K^{RL}(x,k';s ) &= - {1 \ov 2 \sinh \pi \om'} \sF_{\rm dis} (x,k';s) \,, \label{gsa1} \\
    K^{RR}(x,k';s) &=\mathcal{F}_S (x,-k';s) - \frac{\coth(\pi\omega')}{2}  \mathcal{F}_{\rm dis} (x,-k';s) \ . \label{gsa2} 
\end{align}

We will refer to $\sF(k,k';s)$ and $\sF (k'; se^t)$ as half-sided translation form factors or simply translation form factors. In particular, $\sF (k'; se^t)$ will play an important role in our subsequent discussions.

Consider an operator $\sO^{(R)} (t, x_i)$, which belongs to $\sN_{t+\ep}$ for any $\ep > 0$. From~\eqref{Nts}, for $s< e^{-t}$ we have $\sO^{(R)} (x;s) \in \sN_{t_s + \ep}$, i.e., it can be expressed in terms of operators in CFT$_R$ with $t' \leq t_s$. We then have $K^{RL} (x, k';s) \propto \sF_{\rm dis} (x,k';s) =0$ for $s < e^{-t}$. As $s \to e^{-t}$, $t_s \to \infty$, and the support of $\sO^{(R)} (x;s)$ covers the full right boundary. For $s > e^{-t}$, $\sO^{(L)}$ must appear: if $\sO^{(R)} (x;s)$ were still in $\sY_R$, then $\sO^{(R)} (x) \in U(s) \sY_R U^\da (s) = \sN_{t_*}$ with $t_* = - \log s < t$, which is not possible. Thus $\sF_{\rm dis} (x,k';s) \neq 0$ for $s > e^{-t}$.

\begin{figure}[t]
\centering
\includegraphics{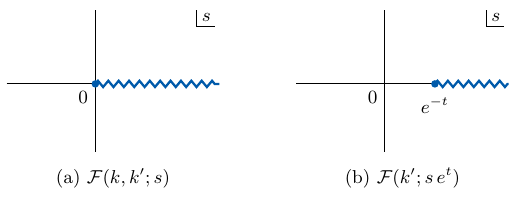}
\caption{Analytic structure in the complex $s$-plane. (a) $\sF (k,k';s)$ has a branch cut starting at $s=0$. (b) $\sF (k'; s e^t)$, at fixed $t$, has a branch cut starting at $s=e^{-t}$.}
\label{fig:cuts}
\end{figure}

Consequently, $\mathcal{F}(k';se^t)$ is analytic for real $s < e^{-t}$ and has a branch point at $s=e^{-t}$. In contrast, the momentum-space function $\mathcal{F}(k,k';s)$ has a branch point at $s=0$, see Fig.~\ref{fig:cuts}. This ``earlier'' branch point can be readily understood: going from $\mathcal{F}(k';se^t)$ to $\mathcal{F}(k,k';s)$ requires integrating over all $t$. Because this includes $t \to \infty$, for which $e^{-t} \to 0$, the branch point is pushed to $s=0$.

To close this discussion, we note that $\sF^{(1)} (k';s e^t)$ on the first sheet can be used to define a first-sheet HSMT correlator. Since on the physical sheet $G_+ (x,k';s)$ is given by $\sF^{(0)} (k';s e^t)$ just below the branch cut, which is where the continuation to the first sheet starts, $\sF^{(1)}$ gives the analytic continuation of $G_+$,
\be \label{defg1}
G^{(1)}_+ (x,k';s) \equiv e^{- i k' \cdot x} \sF^{(1)} (k'; s e^t) \, G_+ (-k') \ .
\ee
We then define $G^{(1)}_+ (x,x';s)$ from it by a further Fourier transform in $k'$. We emphasize that $G^{(1)}_+ (x,x';s)$ is not the analytic continuation of $G_+ (x,x';s)$ in $s$: the continuation is performed at fixed $k'$, before the Fourier transform. In fact, as we will discuss later (in Sec.~\ref{sec:Corrs}) $G_+ (x,x';s)$ is smooth at $s=e^{-t}$, and going around that point in coordinate space would have no effect.




\section{The gravity setup}\label{sec:gravity}

In this section we review the gravity setup for the holographic description of boundary correlation functions. 
Throughout our discussion, we set the AdS radius to be $1$.



\subsection{Black hole geometry}

Above the Hawking-Page temperature, two copies of a holographic CFT on a spatial sphere/plane in the TFD state are described by an eternal asymptotically $\mathrm{AdS}_{d+1}$ black hole/brane. We can write the metric as
\begin{align} \label{bhMe}
    \mathrm{d}s^2 = -f(r)\,\mathrm{d}t^2 + f(r)^{-1}\,\mathrm{d}r^2 + r^2\,\mathrm{d}x_i^2 \ .
\end{align}
As in the discussion of the CFT in the previous section, we write boundary spatial directions in Cartesian coordinates for notational simplicity (for 
a spherical horizon, $\mathrm{d}x_i^2$ should be understood as $\mathrm{d}\Omega_{d-1}^2$). Near the boundary, $f(r)\sim r^2$ as $r\to\infty$. At the horizon, $r=r_0$, it has a simple zero, with inverse Hawking temperature
\be
\beta=\frac{4\pi}{f'(r_0)} \,.
\ee
We will consider the following cases:
\begin{itemize}
    \item For $d=1$, with no spatial coordinates $x_i$, the metric with $f(r)=r^2-1$ describes an AdS$_2$ Rindler patch.  The maximally extended spacetime is global AdS$_2$, which has no singularity.
    \item  For $d=2$, with a compact boundary spatial coordinate $\chi$, the metric with $f(r)=r^2-\mu$ describes the nonrotating BTZ black hole~\cite{BTZ}. There is a Lorentzian orbifold singularity at $r=0$. When $x$ is noncompact, the same metric describes an AdS$_3$ Rindler patch, and $r=0$ is a coordinate singularity rather than a spacetime singularity.
    \item For $d\geq3$, the planar black brane has
    \be \label{bbM}
        f(r)=r^2-\frac{\mu}{r^{d-2}} \,,
    \ee
    while the spherical black hole has
    \be
        f(r)=r^2+1-\frac{\mu}{r^{d-2}} \,.
    \ee
    Both have a curvature singularity at $r=0$.
\end{itemize}

We introduce the tortoise coordinate 
\be\label{defTo}
    \rz (r) =  \int_{r}^\infty {dr \ov f(r)} \,.
\ee
The region outside the horizon corresponds to $\rz \in (0, +\infty)$, with the boundary at $\rz=0$. Near the horizon, $\rz \simeq -
{\beta \ov 4 \pi} \log (r-r_0) \to +\infty$. We can extend the definition~\eqref{defTo} of $\rz$ beyond the horizon by defining the integral to go around the pole at $r=r_0$ by taking $r \to r- i \ep$. We then have $\Im \rz (r) =  \b/4$ for $r < r_0$. 

The singularity $r=0$ corresponds to~\cite{FesLiu05} 
\be\label{eyb}
    \rz_s = \int_0^\infty {dr \ov f(r)} \equiv  {1 \ov 4} (\tilde \b + i \beta) = |\rz_s| e^{i \th_s} ,  
\ee
which defines $\tilde \b > 0$ and $\th_s \in (0, \pi/2]$.  For BTZ, we have $\tilde \b =0$, i.e. $\th_s = \pi/2$.  A nonzero $\tilde \b$ implies that the Penrose diagram for the black hole is not a square~\cite{FidHub03}. For example, for the black brane metric~\eqref{bbM},
 \be
\tilde \b =\b \cot{\pi \ov d}\,, \qquad  \rz_s = {\b \ov 4 \sin {\pi \ov d}} e^{i {\pi \ov
d}} 
 \ .
\ee
Near the singularity we have 
\be 
\rz - \rz_s \simeq {r^{d-1} \ov (d-1) \mu} , \quad r \to 0  \ .
\ee

The Kruskal coordinates can be written in terms of $\rz$ and $t$ as
\be \label{Kiej}
    U = - e^{- {2 \pi \ov \beta} (t+\rz)} \,, \quad V =  e^{ {2 \pi \ov \beta}
    (t-\rz)} , \quad \ze \equiv UV =-  e^{- {4 \pi \ov \b} \rz} \ .
\ee
With $\rz$ inside the horizon defined as below~\eqref{defTo}, equations~\eqref{Kiej} can be applied to the fully extended Lorentzian black hole geometry with the following assignment of  the imaginary part to $t$ in various regions (see Fig.~\ref{fig:hsmt}) 
\be
R: \; \Im t =0, \quad  P:\; \Im t = - {\b \ov 4}, \quad L: \; \Im t = - {\b \ov 2}, \quad  F: \; \Im t = - {3 \b \ov 4} \ .
\ee
The horizon lies at $\ze_h=0$, the boundaries at $\ze_b =-1$, and the singularities at 
\be\label{zes}
    \ze_s  \equiv e^{-\pi {\tilde \b \ov \beta}}  = e^{-\pi \cot \th_s} \ .
\ee

\subsection{A scalar probe} 

Now consider a bulk scalar field $\phi$, with action
\be
S = -\frac{1}{2} \int \mathrm{d}r \,\mathrm{d}^{d} x \, \sqrt{- g} \, \left[ (\p \phi)^2 +
m^2 \phi^2 \right] \,,
\ee 
dual to a boundary single trace operator $\sO$ of dimension $\De \equiv {d \ov 2} + \nu$, with
$ \nu = \sqrt{m^2 + {d^2 \ov 4}}$.  
We will denote a bulk point as $X = (r, x) = (r, t, x^i)$. 

The field $\phi (X)$ restricted to the $R$ or $L$ patches of the black hole geometry can be expanded in terms of modes as:
\begin{align} \label{mBue}
    \phi^{(\alpha)}(X) &= \sum_k v_k^{(\alpha)}(X) a_k^{(\alpha)} \,, \quad \alpha \in \{R,L\} \,, \quad k=(\omega,q_i) \,, \quad q = \sqrt{q_i^2} \,, \\
    v_k^{(L)}(X) &= v_{-k}^{(R)}(X) = (v_k^{(R)}(X))^{\ast} \,,
\end{align}
with mode functions
\be
    v_k^{(R)}(X) ={1 \ov \sqrt{2 |\om|}}   e^{ ik \cdot x} r^{-{d-1 \ov 2}} \psi_{k}(r) \,,
\ee
where $\psi_{k} (r)$ is the unique normalizable solution to a Schr\"{o}dinger equation\footnote{This is the effective potential covering $\mathrm{AdS}_2$, BTZ, and the black brane. For the spherical black hole, we should replace $q^2 \to (l+\frac{d}{2}-1)^2 - \frac{1}{4}$, where $l$ is the angular momentum quantum number. The properties \eqref{Nbpo}--\eqref{Vsig} still hold.} 
\bega\label{schE}
    \left(-  \p_\rz^2  - \om^2 + V_q (\rz) \right) \psi =0 \,, \\
    V_q (\rz) = f(r) \left[ { q^2 \ov r^2} +\nu^2 -{1 \ov 4} + {\mu (d-1)^2 \ov 4 r^d} \right] \ .
    \label{ScPo}
\end{gather} 
In~\eqref{schE}, $r$ should be understood as a function of $\rz$. 
The function $\psi_k$ can thus be taken to be real, and is even in $k$. The mode functions $v_k^{(\al)}$ are normalized under the Klein-Gordon inner product for any Cauchy slice $\Sigma$ for the right/left patch.

We note that the potential $V_q (\rz)$ has  the following general properties:
\ben 
    \item Near the boundary,
    \be\label{Nbpo}
        V_q(\mathrm{z}) \simeq {\nu^2 - {1 \ov 4} \ov \rz^2} \,, \qquad \rz \to 0 \  .
    \ee
    \item Near the horizon,
    \be
        V_q(\mathrm{z}) \propto e^{-{4 \pi \ov \beta} \rz } \to 0 , \qquad \rz \to +\infty \ .
    \ee
    \item Note that for ${\rm Re} \, \rz \gg 1$, $r$ is a periodic function of $\rz$ with a period $i\beta/2$. This implies that $V_q(\rz)$ can be expanded for large real $\rz$ as
    \be \label{djsnV}
        V_ q (\rz) = \sum_{n=1}^\infty a_n e^{-{ 4 \pi n \ov \beta} \rz} \ .
    \ee
    
\item Near the black hole singularity $r \to  0$, we have 
\be \label{Vsig}
V_q (\rz) \simeq {\sig - {1 \ov 4} \ov (\rz - \rz_s)^2} + \cdots , \quad \sig = \bca 0 & d \geq 3 \cr -{q^2 \ov \mu} & d=2 \eca \ .
\ee      

\een

At the horizon, the potential goes to zero,  and the wave function $\psi_k (\rz)$ has the form of a sum of plane waves 
\be\label{phde}
    \psi_{k} (\rz) = e^{- i \om \rz - i \delta_{k}} + e^{i \om \rz + i \delta_{k}} , \qquad \rz \to + \infty \,,
\ee
where $\delta_{k} = - \de_{-k}$ is a phase shift. The mode expansion~\eqref{mBue} then takes the form   
\begin{equation}\label{Nearhor}
\phi^{(R)} (X)= r_0^{-{d-1 \ov 2}} \sum_k {e^{iq_i x^i} \ov \sqrt{2|\omega|}} \Big[(-U)^{i\b \omega \ov 2\pi}\,e^{-i\delta_k} +V^{-i{\b \omega \ov 2 \pi}} e^{i\delta_k} \Big] a_k^{(R)},
\end{equation}
where we have use the Kruskal coordinates~\eqref{Kiej}.  On the past horizon $V=0$, the term proportional to $V^{-i{\b \omega \ov 2 \pi}}=e^{-i{\b \omega \ov 2 \pi} \log V}$ oscillates infinitely fast and drops out of anything smeared over $V=0$. 
Denoting the field on the right past horizon in spatial momentum space as $\Phi^{(R)}_q$, we then have 
\begin{equation}\label{dePhi}
\Phi^{(R)}_q (U)=\sum_\om {1 \ov \sqrt{2|\omega|}} (-U)^{i\b \omega \ov 2\pi}\,e^{-i\delta_k}  a_k^{(R)} \ .
\end{equation}
The inverse relation is 
\bega \label{IMellin}
{e^{-i\delta_k}  \ov \sqrt{2|\omega|}}  a_k^{(R)} = \int du \, e^{i \om u} \Phi_q^{(R)}  (U) 
= - \frac{\beta}{2\pi} \int_{-\infty}^0 {dU \ov U} (-U)^{- i {\b \omega \ov 2 \pi}}  \Phi^{(R)}_q (U), \quad
U \equiv - e^{- {2 \pi \ov \b} u} 
 \ .
\end{gather} 
Half-sided modular translation generated by $\sG_-$ acts on $\Phi^{(R)}_q (U)$ as a simple translation~\cite{LeuLiu21b}, 
\be\label{horT}
U(s)^\dagger \Phi^{(R)}_q (U) U(s)=\Phi_q (U+s) , 
\ee
where 
\be
 \Phi_q (U) = \begin{cases}
        \Phi^{(R)}_q (U) \,, & U<0 \\
        \Phi^{(L)}_q (U) \,, & U>0
    \end{cases} , \quad
     \Phi^{(L)}_q (U) = \sum_\om {1 \ov \sqrt{2|\omega|}}\, U^{i\b \omega \ov 2\pi}\,e^{-i\delta_k}\,  a_{-k}^{(L)}  \ .
      \label{dePhiL} 
    \ee

As $\rz \to 0$, $\psi_{k}$ has the form
\be\label{uhe}
    \psi_{k} = N_k \, \rz^{\frac{1}{2} +\nu} + \cdots\,, \qquad \rz \to 0\,,
\ee
where $N_k=N_{-k}$ is some constant. From the standard extrapolate dictionary~\cite{BanDou98} for the bulk and boundary operators\footnote{We choose the normalization of the boundary operator $\sO$ such that the prefactor in the expression below is unity, rather than the commonly used  $2 \nu$.}
\bega \label{extr}
    \sO^{(\alpha)} (x) = \lim_{\mathrm{z}\to 0} \mathrm{z}^{-\De} \phi^{(\alpha)} (z, x) \,, \qquad \alpha\in\{R,L\} \,,
\end{gather} 
we obtain~\eqref{bdo0} and~\eqref{bdo1}--\eqref{bdo2}, with the identifications of quantities of the same notations. 
In particular, this implies that the Wightman function $G_+ (k)$~\eqref{heb} can be obtained from the asymptotic falloff~\eqref{uhe} of the bulk wave function.

It was found in~\cite{LeuLiu21b} that the phase factor $e^{i \ga_k}$ in~\eqref{genSt1} can be obtained from the phase shift~\eqref{phde} as
\be\label{gadef}
    e^{2 i \ga_k} =e^{2 i \de_k} {\Ga (- {i\b \ov 2 \pi}\om) \ov \Ga ({i \b \ov 2 \pi}\om )}  \ .
\ee
Thus the half-sided modular translations~\eqref{iso} can be read off from the behavior of the bulk modes at the horizon~\eqref{phde}. 

For our later discussion, we will also use the version of equation~\eqref{schE} in coordinate time, which has the form 
\begin{equation}\label{wave2}
\p_\rz^2 \psi- \p_t^2 \psi =V_q (\rz)\,\psi,
\end{equation}
which can in turn be written in terms of Kruskal coordinates~\eqref{Kiej} as 
\begin{equation}\label{eq:wave}
\partial_U\partial_V\psi=\tilde V_q (\zeta)\,\psi,\quad \tilde V_q (\zeta)\equiv \Big(\frac{\beta}{2\pi}\Big)^2 \frac{V_q (\rz)}{4\zeta} \ .
\end{equation}
$\tilde V_q$ depends only on $\zeta$ and is singular only at the boundaries and at the singularities. More explicitly, from~\eqref{Nbpo} and~\eqref{Vsig}, we have 
\ben 

\item Near a boundary, $\zeta \approx \ze_b = -1$, 
\be\label{hen1}
\tilde V_q \simeq -(\nu^2-\tfrac14)/(\zeta-\ze_b)^2 \ .
\ee

\item Near a singularity, $\ze \approx \ze_s$, 
\be\label{hen2} 
\tilde V_q \simeq   (\sig-\tfrac14)\zeta_s/(\zeta-\zeta_s)^2 \ .
\ee

\een
For BTZ, the full expression of $\tilde V_q$ is (for $\mu=1$, i.e., $\b = 2 \pi$) 
\begin{equation}\label{VtBTZ}
\tilde V_{q}(\zeta)=-\frac{\nu^2-\frac14}{(1+\zeta)^2}-\frac{q^2+\frac14}{(1-\zeta)^2} \ .
\end{equation}


\section{Half-sided modular translations in holographic systems and quasinormal modes} \label{sec:HSMTG}

Our preceding discussion of the mode expansion~\eqref{bdo0}, the  Wightman function~\eqref{heb}, and the half-sided modular translation~\eqref{iso} hinges on two system-dependent functions: $N_k$ in~\eqref{bdo1} and the phase factor $e^{i \ga_k}$ in~\eqref{genSt1}. Together, they form the spectral amplitude $\fg_k$ introduced in~\eqref{tgk}. While direct boundary computations of these functions are inaccessible in strongly coupled systems, holography allows us to relate them to bulk quantities and analyze their properties. In this section, we provide a direct bulk description of $\fg_k$, and show that it is entirely governed by the system's quasinormal modes. 

From now on, we will again use units such that $\b = 2 \pi$.

\subsection{Description in terms of Jost function} 

To understand the analytic structure of $N_k$ (and thus $G_+$) and $e^{i \ga_k}$, it is convenient to rewrite these quantities in terms of a different bulk quantity, which also reveals that they are in fact controlled by the same object~\cite{FesLiu05,FesLiu07}.  
For this purpose, we introduce the following solutions to equation~\eqref{schE} specified by different boundary conditions:
\begin{alignat}{2}
    g_k(\mathrm{z}) &= \mathrm{z}^{\frac{1}{2} + \nu}  + \cdots \,, \qquad && \mathrm{z} \to 0_+ \,, \nonumber \\
    \tilde g_{k}(\mathrm{z}) &= \mathrm{z}^{\frac{1}{2} - \nu}  + \cdots \,, \qquad && \mathrm{z}\to 0_+ \,, \label{inba0} \\
    h^R_k (\mathrm{z}) &= e^{i \om \mathrm{z}}  + \cdots \,, \qquad && \mathrm{z} \to \infty \,, \nonumber \\
    h^A_k(\mathrm{z}) &= e^{-i \om \mathrm{z}}  + \cdots \,, \qquad && \mathrm{z} \to \infty  \ . \label{inba3}
\end{alignat}
By construction,
\be
    h^A_k (\mathrm{z}) = h^R_{-k} (\mathrm{z}) \,, \qquad g_k(\mathrm{z}) = g_{-k} (\mathrm{z}) \,, \qquad \tilde g_k (\mathrm{z}) = \tilde g_{-k} (\mathrm{z}) \ .
\ee
The solution $g_k$ can be written as a linear superposition of solutions $h^R_k, h^A_k$,
\be \label{defff}
    g_k (\mathrm{z})  = {1 \ov 2 i \om} \big( - \ff_k  \, h^A_k (\mathrm{z}) + \ff_{-k} \, h^R_k (\mathrm{z}) \big) \,,
\ee
which defines the Jost function $\ff_k \equiv \ff (\om, q_i)$. Note that in the case of a spatially homogeneous metric, $\mathfrak{f}_k$ depends only on $q_i$ as $q^2$.

Similarly $h^R_k$  and $h^A_k$ can be written as a linear superposition of $g_k$ and $\tilde g_k$,
\bega \label{defff1}
    h^R_k (z) = {1 \ov 2 \nu} \big(\ff_k  \, \tilde g_k (z) - \mathfrak{k}_k \, g_k (z) \big) \,, \\
     h^A_k (z) = {1 \ov 2 \nu} \big(\ff_{-k}  \, \tilde g_k (z) - \mathfrak{k}_{-k} \, g_k (z) \big) \,,
     \label{defff2}
\end{gather} 
which defines another function $\mathfrak{k}_k$. That $\ff_k$ also appears in the coefficient of the first term on the right hand side of~\eqref{defff1} can be seen from the Wronskian 
\be\label{ronS}
W [h^R_k,g_k] \equiv h^R_k \p_{\mathrm{z}} g_k - g_k \p_{\mathrm{z}} h^R_k= \ff_k \ .
\ee

Comparing~\eqref{defff} with~\eqref{phde} and~\eqref{uhe}, we can identify
\be\label{djeN}
e^{-i\delta_k}=-\frac{N_k\ff_k}{2i\omega},\quad e^{i\delta_k}=\frac{N_k\ff_{-k}}{2i\omega} \ .
\ee
Thus the phase shift~\eqref{phde} and $N_k$ can be expressed  in terms of the Jost
function $\ff_k$ as
\bega \label{phsh}
    e^{2 i \delta_k} = - {\ff_{-k}  \ov \ff_k} , \\
     \label{Nphsh}
    N^2_k  = {4 \om^2 \ov  \ff_k \ff_{-k}}  \ .
\end{gather} 
That is, for real $\om$, $N_k$ and $e^{i \de_k}$ can be respectively determined from 
the norm and the phase of $\ff_k$. 
The retarded function can be obtained as 
\be
    G_R (k)   =- {1 \ov 2 \nu}  {\mathfrak{k}_k \ov \ff_k}  \ . \label{eq:GRk}
\ee
Introducing the ``reduced'' Jost function
\be\label{rejo}
    \tilde \ff_k \equiv { \ff_k \ov \Ga (1-i \om )} \,,     
\ee
we can rewrite~\eqref{gadef} as
\be \label{gadtf}
    e^{2 i \ga_k} = {\tilde \ff_{-k} \ov \tilde \ff_k}   \ .
\ee
From~\eqref{heb12} and~\eqref{Nphsh}, we can  express $G_+ (k)$ and  $G_{12} (k)$ in terms of $\tilde \ff_k$ as 
\bega \label{g+n}
    G_{\pm}(k) = {e^{\pm \pi \om} \ov \pi}  {1 \ov  \tilde \ff_k \tilde \ff_{-k} } \,, \qquad  G_{12} (k) =   {1 \ov \pi}  {1 \ov  \tilde \ff_k \tilde \ff_{-k} }  \ .
\end{gather} 
From~\eqref{gadtf} and~\eqref{g+n}, we find that the function $\fg_k$ introduced in~\eqref{tgk}, which determines the evolution kernel of boundary operators, can be simply identified with the inverse of $\tilde \ff_k$, 
\be
 \fg_k = {2 \ov \tilde \ff_k}  = {2 \Ga (1-i \om) \ov \ff_k} \ .
\ee
In terms of $\tilde \ff_k$, equations~\eqref{krr}--\eqref{krl} become
\begin{align}
    K^{RR} (k, k';s) &= {\tilde \ff_{k'} \ov \tilde \ff_{k}}  \de_{q_i q'_i} \times \bca I_{\om \om'} (-s)  \,, &  s < 0 \cr 
    {\sinh \pi \om \ov \sinh \pi \om' } I_{\om \om'} (s) \,, &  s > 0  \eca \,, \label{krr1} \\
    K^{RL} (k, k';s) &= {\tilde \ff_{-k'} \ov \tilde \ff_{k}}  \de_{q_i,-q'_i} \times \bca  0 \,, &  s < 0 \cr 
    {\sinh \pi (\om + \om') \ov \sinh \pi \om' } I_{\om, - \om'} (s) \,, &  s > 0  \eca \,. \label{krl1}
\end{align}
Similarly, equations~\eqref{scf00}--\eqref{gpm01} and~\eqref{kjs10} become
\begin{align}
    \mathcal{F}(k,k';s) &= {\tilde \ff_{-k'}   \ov \tilde \ff_{k}}  (-s)^{- i (\om +\om')} \Ga (i (\om+\om') +\ep)\de_{q_i, -q'_i}  , \quad s \in \CC\backslash (0,\infty) \,, \label{scf0} \\
    G_{\pm}(k,k';s) &= {1 \ov \pi}  {1  \ov \tilde \ff_{k}  \tilde \ff_{k'}}  \de_{q_i , -q'_i} \times
    \bca  e^{\mp \pi \om'}  I_{\om,- \om'} (-s) \,, &  s < 0 \cr 
    e^{\pm \pi \om}   I_{\om, - \om'} (s) \,, & s > 0 
    \eca \,, \label{gpm1} \\
    \mathcal{F}(k';se^t) &= \tilde \ff_{-k'}  \int {\mathrm{d}\om \ov 2 \pi} \, (-s e^t)^{-i \om} \, 
    { \Ga (i \om + \ep) \ov \tilde \ff (\om - \om', -q'_i) } \ . \label{slna}
\end{align}

\subsection{Analytic structure of Jost function and  quasinormal modes} \label{sec:Jost}

We now examine the analytic structure of the Jost function $\ff_k$ and its implications for that of $G_+, G_R$ and the evolution kernel $K^{\al \b} (k,k';s)$. 

Given that~\eqref{inba0}--\eqref{inba3} satisfy a real linear equation even in $\om$ and $q_i$, we have for general complex $k$, 
\be
    (g_k (z))^{\ast} = g_{k^*} (z)\,, \qquad (\tilde g_k (z))^{\ast} = \tilde g_{k^{\ast}} (z) \,, \qquad (h^R_k (z))^{\ast} = h^A_{k^{\ast}}(z) = h^R_{-k^{\ast}} (z) \ .
\ee
It then follows from~\eqref{defff}--\eqref{defff1} that
\be\label{refS}
    \ff^{\ast}_k  =\ff_{-k^{\ast}}\,, \qquad  \mathfrak{k}^{\ast}_k  =\mathfrak{k}_{-k^{\ast}} \ .
\ee
Applying the standard scattering theory (see e.g.~\cite{New82}) to the Schr\"odinger equation~\eqref{schE}, one can further deduce that~\cite{FesLiu05,FesLiu07}: 
\ben
    \item At given $\mathrm{z}>0$, $g_k (\mathrm{z})$ and $\tilde g_k (\mathrm{z})$
    are entire functions of $\om, q_i$. 
    \item At given $\mathrm{z}>0$, $h^R_k (\mathrm{z})$ is analytic in the upper half complex-$\om$ plane, while $h^A_k (\mathrm{z})$ is analytic in the lower half complex-$\om$ plane. 
    \item For a potential of the form~\eqref{djsnV}, the only
    singularities of $h^R_k (\rz)$ in the lower half complex $\om$-plane are simple poles, located at Matsubara frequencies 
    \be\label{inm}
        \om = -i {2 \pi n \ov \beta} \,, \qquad  n =1,2, \cdots \ .
    \ee
    \item Since $g_k$ and $\tilde g_k$ are entire functions of
    $\om,q_i$, it follows from~\eqref{defff1} that $\ff_k$ and $\mathfrak{k}_k$ have the same analytic properties as $h^R_k(\rz)$, i.e. they are analytic in the upper half complex $\om$-plane and have only simple poles in the lower half complex $\om$-plane located at~\eqref{inm}. \\
    In~\eqref{rejo}, the poles~\eqref{inm} of $\ff_k$ and those of the Gamma function factor in the denominator precisely cancel. Therefore, the reduced Jost function $\tilde \ff_k$ is entire in the complex $\om$-plane. 
    \item For real $q_i$, the function $\ff_k$ does have not any zeros in the upper half complex $\om$-plane, and likewise with $\tilde \ff_k$. For correlation functions at real $q_i$, this implies:
    \begin{itemize}
        \item From~\eqref{g+n}, the only singularities of $G_+(k)$ in the complex $\omega$-plane are poles, arising from the zeros of $\tilde \ff_k$ in the lower complex $\om$-plane. Due to~\eqref{refS}, these obey a reflection symmetry: if there is a pole  at $\om_0$, then there are poles at $-\om_0, \om^*_0, - \om^*_0$. In other words, the poles are symmetric with respect to the real and imaginary $\om$-axes.
        \item From~\eqref{eq:GRk}, the only singularities of $G_R (k)$ in the complex $\om$-plane are poles, due to zeros of $\ff_k$ in the lower half plane. (Note that the poles~\eqref{inm} cancel between $\mathfrak{k}_k$ and $\ff_k$.)
    \end{itemize}
    Thus for real $q_i$, the zeros of $\tilde \ff_k$ in the lower half complex $\om$-planes are exactly the locations of quasinormal modes (QNMs). 
    \item From the above properties of $\tilde \ff_k$, for real $q_i$ the phase-shift factor $e^{2 i \ga_k}$~\eqref{gadtf} has: 
    \ben 
        \item poles in the lower complex $\om$-plane at the locations of QNMs;
        \item zeros in the upper complex $\om$-plane at the reflections of QNMs with respect to the real $\om$-axis (anti-QNMs).
    \een
\een
For the rest of this paper, we will assume that $q_i\in\mathbb{R}$. Unless otherwise specified, we take $q_i$ to be constant, for which we often suppress the explicit dependence, i.e. $\mathfrak{f}(\omega,q_i) = \mathfrak{f}(\omega)$. The Jost functions for AdS$_2$ and BTZ can be found exactly.

\subsubsection{AdS$_2$} 

In this case, the bulk equation can be solved explicitly to yield
\begin{align}\label{ads2f}
    \ff(\omega) & = 
    c_f  \frac{\Ga (1-i \om)}{\Gamma(\frac{1}{2}+\nu-i\omega)} \,, \qquad
    \tilde{\mathfrak{f}}(\omega) = 
  c_f   \frac{1}{\Gamma(\frac{1}{2}+\nu-i\omega)} , \quad c_f = \frac{2^{\nu +1} \Gamma(1+\nu)  }{\sqrt{2\pi}}  \ .
    \end{align}
The quasinormal modes, which are zeros of $\ff$, fall into a single vertical line, spaced by Matsubara frequencies (for simplicity we assume $2\nu \notin \mathbb{Z}$),
\begin{align}
    \mathfrak{w}_n &= -i(\tfrac{1}{2}+\nu + n) \,, \quad n \in\mathbb{Z}_{\geq 0}  \ . \label{eq:AdS2-QNMs}
\end{align}

\subsubsection{BTZ}

In this case, the bulk equation can be solved explicitly to yield
\begin{align}
    \ff(\omega,q) &=  2^{1+i\omega}\Gamma(1+\nu) {\Ga (1-i \om) \ov \Gamma(\bar{q}_+)\Gamma(\bar{q}_-)}\,, \qquad
    \tilde{\mathfrak{f}}(\omega,q) = \frac{2^{1+i\omega}\Gamma(1+\nu)}{\Gamma(\bar{q}_+)\Gamma(\bar{q}_-)} \,, \label{eq:BTZ-Jost-functions} \\
    \bar{q}_{\pm} &= \frac{\Delta-i(\omega\pm q)}{2} \,, \qquad q_{\pm} = \frac{\Delta+i(\omega\pm q)}{2} \,, \qquad \Delta = 1+\nu  \ .
    \label{ndo}
\end{align}
There are two lines of quasinormal modes located at $\{\mathfrak{w}_n, -\mathfrak{w}_n^{\ast}\}$,\footnote{For $q=0$ these are double zeros of $\mathfrak{f}$. 
} with
\begin{gather}
    \mathfrak{w}_n = q - i(1+\nu + 2n) \,, \qquad n\in\mathbb{Z}_{\geq 0}  \ . \label{eq:BTZ-QNMs}
\end{gather}

\subsection{Asymptotic behavior of Jost function for general $d$}

For the AdS$_{d+1}$ Schwarzschild black brane with general $d \geq 3$, the Jost function can no longer be found exactly.
In the large $|\om|$ limit, we can find its expression through a WKB-style analysis. It is convenient to separate the potential $V_q (\rz)$~\eqref{ScPo} as
\be \label{Vsplit}
V_q (\rz) = V_{\text{AdS$_2$}}(\rz) + \sU(\rz), \quad V_{\text{AdS$_2$}} (\rz) \equiv \frac{\nu^2-\frac14}{\rz^2} ,
\ee
where  $\sU=q^2+O(\rz^{d-2})$ as $\rz\to0$ and $\sU\to-(\nu^2-\frac14)/\rz^2$ as $\rz\to\infty$,
so $\sU$ is integrable on $(0,\infty)$. We have the following proposition.

\begin{prop} \label{prop:jost}
Consider the following ranges of $\arg \om$, with $\delta>0$ arbitrary but fixed,
\begin{align}
\text{I}: &\quad -\th_s+\delta \leq \arg\om \leq \pi+ \th_s-\delta \ , \label{rgI} \\
\text{II}: &\quad -\tfrac{\pi}{2}+\delta \leq \arg\om \leq \tfrac{\pi}{2} - \th_s - \delta \ , \label{rgII} \\
\text{III}: &\quad \tfrac{\pi}{2} + \th_s + \delta \leq \arg\om \leq \tfrac{3\pi}{2} - \delta \ . \label{rgIII}
\end{align}
In the $|\om| \to \infty$ limit, the following hold uniformly in the respective ranges, with the principal branch of $(-i\om)^{\frac12-\nu}$:
\ben
\item  In range I,
\bega\label{ffas}
\ff (\om)=  c_f  (-i\om)^{\ha-\nu} \sB (\om) , \quad c_f = \frac{2^{\nu +1} \Gamma(1+\nu)}{\sqrt{2\pi}} ,
\\
\sB (\om)= e^{iL \ov 2\om}\big[1+O(\om^{-2})\big], \quad L\equiv\int_0^\infty d\rz\,\sU (\rz) , \quad
\sB^*(-\om^*)=\sB(\om) \ .
\label{defBB}
\end{gather}
\item 
In range II,
\begin{gather}\label{main}
\ff (\om)=c_f\,(-i \om)^{\frac12-\nu}\, \sB(\om) \big[1-X(\om) \big(1 + o(1) \big) \big],  \\
\label{main1}
X(\om) = \sR e^{2i\om \rz_s} , \quad \sR = \sR_b \sR_s , \quad \sR_b =e^{-i\pi(\nu+\frac12)} , \quad \sR_s = - 2i  \ .
\end{gather}
The $o(1)$ in~\eqref{main} is $O(|\om|^{-\kappa})$, with $\kappa$ some positive number. $\sR_s$ and $\sR_b$ are certain reflection amplitudes of null rays from the black hole singularity and boundary, respectively.

\item  In range III, 
\begin{align} \label{main2}
\ff (\om) &= c_f\,(-i \om)^{\frac12-\nu}\, \sB^* (- \om^*) \big(1-X^*(-\om^*) (1+o(1)) \big)\\
&= c_f\,(-i \om)^{\frac12-\nu}\, \sB(\om) \big(1- Y^{-1} (\om) (1+o(1))\big) , \quad Y(\om) \equiv {1 \ov X^* (-\om^*)} ,
\label{main3}
\end{align}
where~\eqref{main2} is obtained from~\eqref{main} by using~\eqref{refS}, and~\eqref{main3} uses the last relation of~\eqref{defBB}.
\een
\end{prop}
Ranges I and II overlap for $-\th_s < \arg\om < \frac{\pi}{2}-\th_s$, where $X(\om)$ is exponentially small, and~\eqref{ffas} and~\eqref{main} agree to all orders in $1/\om$. The upper end of range II, $\arg\om = \frac{\pi}{2}-\th_s$, is a Stokes line, beyond which the $X$ term is absent. The same applies to ranges I and III, with $X$ replaced by $Y^{-1}$.

We give a derivation of Proposition~\ref{prop:jost} in Appendix~\ref{app:Jost}. Here we highlight some crucial elements behind the derivation and discuss its implications. The leading term in~\eqref{ffas}~(with $\sB$ approximated by $1$) can also be written as
\be \label{Apas}
\ff (|\om| \to \infty) = \ff_{\text{AdS$_2$}} (|\om| \to  \infty)  \le(1 + O(\om^{-1}) \ri)  ,
\ee
where $\ff_{\text{AdS$_2$}}$ is the Jost function for AdS$_2$~\eqref{ads2f}, and $\arg\om$ is in range I~\eqref{rgI}.
Equation~\eqref{Apas} can be heuristically understood as follows. At large $|\om|$, the potential~\eqref{Vsplit} is negligible compared with $\om^2$ except in the near-boundary region $\rz\lesssim1/|\om|$, where $V_{\text{AdS$_2$}}$ is comparable to $\om^2$ and $\sU$ is negligible. Therefore, to leading order in the large-$|\om|$ expansion, we recover the Jost function of AdS$_2$.

To derive the explicit expressions~\eqref{ffas} and~\eqref{main}, we use the definition of $\ff_k$ as the Wronskian $W[h^R_k,g_k]$~\eqref{ronS}. Since~\eqref{schE} has no first-derivative term, $W$ is independent of $\rz$, and thus can be evaluated at any point to which both solutions are continued. It is convenient to evaluate it in the near-boundary region $\rz\ll1$, where we can solve for $g_k$ by replacing $V_q (\rz)$ by $V_{\text{AdS$_2$}}$. To compute $W$, we need to ``carry'' $h^R_k$, which is defined at the horizon, to the near-boundary region. For real $\om$, this can be achieved straightforwardly in the large-$|\om|$ limit by performing the standard WKB approximation along the real $\rz$-axis\footnote{For $\arg \om$ in range I~\eqref{rgI}, along a straight ray $\rz=s\,e^{i\alpha}$, $s>0$, with $|\alpha|<\th_s$ and $0<\arg\om+\alpha<\pi$.}, resulting in the $1/\om$ expansion of~\eqref{ffas}.

\begin{figure}[t]
\centering
\includegraphics[width=\textwidth]{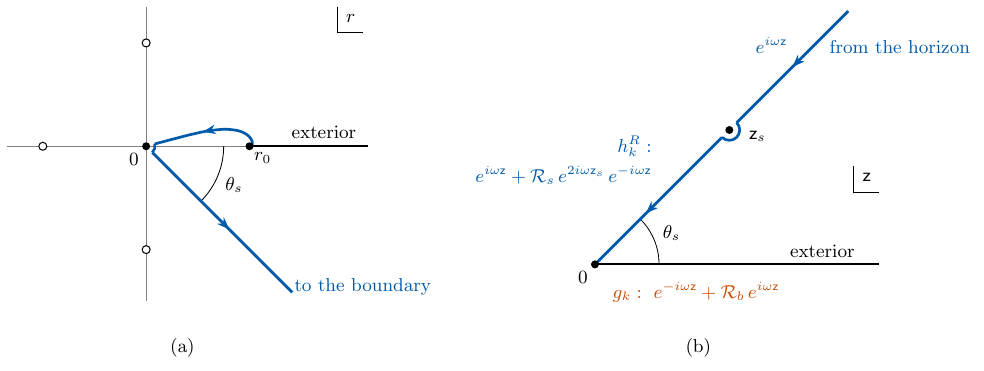}
\caption{The path (blue) for deriving~\eqref{main}, drawn for $d=4$ and $\arg \om = -\th_s$, in the complex $r$-plane (a) and in the complex $\rz$-plane (b). The horizon $r=r_0$, the black hole singularity $r=0$, and the boundary $r=\infty$ in (a) are mapped respectively to $\rz = \infty$, $\rz=\rz_s$, and $\rz=0$ in (b), and the exterior $r > r_0$ is mapped to the positive real $\rz$-axis. The path consists of three parts: (i) from the horizon to the singularity, the curve spiraling out of $r_0$ in (a) is mapped to the straight half-line ending at $\rz_s$ in (b); (ii) the small arc around $r=0$ is mapped to the clockwise half-circle around $\rz_s$; (iii) from the singularity to the boundary, the ray $\arg r = -\th_s$ is mapped to the straight segment from $\rz_s$ to $0$. In (b) we also indicate the leading behavior of $h^R_k$ along (i) and (iii), and of $g_k$ near the boundary, up to overall factors: $\sR_s$ arises from going around the singularity, and $\sR_b$ from the solution near the boundary. The open circles in (a) are the other zeros of the blackening factor.}
\label{fig:path}
\end{figure}

Equation~\eqref{ffas} does not have any zeros. To capture the zeros of $\ff_k$, i.e., the quasinormal mode frequencies, new ingredients beyond the standard WKB approximation are needed. The only places where the WKB approximation breaks down are the black hole singularity and the boundary, and the latter is already accounted for in $g_k$. Thus to carry $h^R_k$ from the horizon to the boundary, instead of along the real $\rz$ axis, we will deform the path to first go from the horizon to the black hole singularity and then from the black hole singularity to the boundary, as indicated in Fig.~\ref{fig:path}.\footnote{For $\arg\om=-\th_s$, the path is the same as that used in the derivation of asymptotic quasinormal frequencies in~\cite{CarNat04,NatSch04} (extending the earlier work~\cite{MotNei03} on asymptotically flat black holes), and the analyses near the black hole singularity and the boundary are also parallel.} 

This can be carried out consistently for $\arg \om$ in range II~\eqref{rgII}. From the horizon to the singularity, $h^R_k$ is given by a single wave $e^{i \om \rz}$. Near the singularity, the potential depends only on $\rz - \rz_s$, and going around the singularity generates a second wave,
\be
e^{i \om (\rz-\rz_s)} \; \to \; e^{i \om (\rz-\rz_s)} + \sR_s e^{- i \om (\rz-\rz_s)} \ .
\ee
We thus find that between the singularity and the boundary
\be
h^R_k \propto e^{i \om \rz} + \sR_s e^{2 i \om \rz_s} e^{- i \om \rz} \ .
\ee
Near the boundary, $g_k \propto e^{-i \om \rz} + \sR_b e^{i \om \rz}$. The Wronskian of the two then gives the factor $1- \sR_b \sR_s e^{2 i \om \rz_s}$ in~\eqref{main}. See Fig.~\ref{fig:path} for an illustration. The explicit values of $\sR_s$ and $\sR_b$ in~\eqref{main1} are obtained in Appendix~\ref{app:Jost}.

Some further remarks:
\begin{enumerate}
\item The derivation for~\eqref{ffas} uses only two properties of the potential: $V_q$ does not depend on $\om$, and it has the split~\eqref{Vsplit} with $\sU$ integrable. Thus~\eqref{ffas} holds, at least in the upper half plane, for any black hole with these two properties. Examples are black holes with matter fields, and charged black holes probed by a neutral scalar.

\item  The zeros of $1-X$ give the following set of quasinormal modes (at large $|\om|$)
 \bega\label{5qnm}
X (\om)= 1 \quad \to \quad 
   \fw_n = \fa n + \fb ,   \quad n \in \ZZ \to +\infty , \\
 \fa ={ \pi \ov \rz_s} \,, \quad  {\fb \ov \fa} = - {\log \sR \ov 2 \pi i} 
 = \frac{1+\nu}{2} + \frac{i\log 2}{2\pi} \ .
 \label{abws}
\end{gather} 
We see that in the large $|\om|$ limit, the leading behavior $\fa$ of the quasinormal modes is controlled by $\rz_s$ while the subleading term $\fb$ is given by a combination of the reflection amplitudes from the black hole singularity and the boundary. 

Zeros of equation~\eqref{main2} give a second set of quasinormal modes $\{\bar \fw_n = -\fw_n^*\}$, with 
\be \label{abws1}
\bar \fw_n = \bar \fa n + \bar \fb , \quad \bar \fa = -\fa^* = {\pi \ov (- \rz_s^*)} , \quad {\bar \fb \ov \bar \fa} = 
 \frac{1+\nu}{2} - \frac{i\log 2}{2\pi}  \ .
\ee

Writing $\om = |\om| e^{i \phi}$, from~\eqref{abws} and~\eqref{abws1}, we thus find that asymptotically the quasinormal modes 
lie in the directions $\phi = - \th_s, -\pi + \th_s$. 

\item By Proposition~\ref{prop:jost} and Stirling's formula, 
\be\label{ass1}
\log|\tilde\ff_k|=O(|\om|\log|\om|), 
\ee
outside the sector $|\arg\om+\frac\pi2|<\delta$. Inside it, write $1/\Ga(1-i\om)=i\,\Ga(i\om)\sinh(\pi\om)/\pi$. Using $\Im\rz_s=\frac\pi2$ and $\sR/\sR^*=e^{-2\pi i\nu}$, the dominant terms of~\eqref{main} and~\eqref{main2}, divided by $\Ga(1-i\om)$, are the values on the two edges of the sector of the single function
\be
F(\om)=-\frac{i}{2\pi}\,c_f\,(-i\om)^{\frac12-\nu}\,e^{iL/2\om}\,\sR\,e^{2i\om\rz_s}\,\Ga(i\om)\,e^{\pi\om},
\ee
which is analytic in the sector when $(-i\om)^{\frac12-\nu}$ is continued from the right across the negative imaginary axis. Since $\tilde\ff_k/F\to1$ on both edges, we should have  $\tilde\ff_k/F\to1$ throughout the sector. We thus find, on the axis $\om=-i\sigma$,
\bega
\tilde\ff_k(-i\sigma)=\frac{c_f}{\pi}\,\Ga(\sigma)\,\sigma^{\frac12-\nu}\,e^{2\sigma\Re\rz_s-L/2\sigma}\,\big[1+o(1)\big] , \\
\label{ass2}
\log|\tilde\ff_k|=\sigma\log\sigma+(2\Re\rz_s-1)\sigma-\nu\log\sigma+O(1) \ .
\end{gather} 
 
\item From~\eqref{ffas}, we find for the same range of $\arg \om$, 
\be \label{lwb}
\frac{\tilde\ff(\om)}{\tilde\ff(\om+i)}=-i\om+(\nu+\ha)+\frac{i}{2\om}\Big(\nu^2-\frac14+L\Big)+O(\om^{-2}) , 
\ee
which is useful later. 

\item Consider~\eqref{slna}. The asymptotic behavior of $\ff (\om)$ implies that for $|z| < 1$, we can close the contour in the upper complex $\om$-plane, giving 
\be\label{sfkz}
    \sF (k';z) =  \sum_{n=0}^\infty {z^n \ov n!} {\tilde \ff_{-k'} \ov \tilde \ff (-\om'+in, -q_i')} \,, \qquad  |z| < 1 \ .
\ee
For $|z| > 1$ (e.g. $s > e^{-t}$), we can close the contour in~\eqref{slna} in the lower half plane, which picks up the zeros of $\tilde \ff (\om-\om', -q'_i)$ (quasinormal poles, which we collectively denote by $\mathfrak{w}_s$), leading to
\begin{align}
    \sF (k';z) &= -i \, \tilde \ff_{-k'}   \sum_{\fw_s}  (-z)^{-i (\fw_s + \om')} \Ga (i (\fw_s + \omega')) R_s (-q'_i) \,, \quad z = s e^t \,, \label{sfkz1} 
\end{align}
where $R_s(q'_i) \equiv \mathop{\mathrm{Res}}\limits_{\omega\to \mathfrak{w}_s} \frac{1}{\tilde{\mathfrak{f}}(\omega,q'_i)}$ are residues 
and we have assumed all poles are simple.

\end{enumerate}

From the analytic structure of $\ff_k$ and its growth in the complex $\om$-plane (Proposition~\ref{prop:jost}), it can be shown that  the reduced Jost function $\tilde\ff_k$~\eqref{rejo} and the phase factor $e^{2 i \ga_k}$~\eqref{gadtf} 
 admit a product formula  in terms of quasinormal modes. 
    \begin{prop} \label{pro:proD}
    Denote the full set of quasinormal modes as $\{\fw_s\}$. $\tilde \ff_k$ and $e^{2 i \ga_k}$ have the following Hadamard decompositions 
            \begin{align}
                \tilde{\mathfrak{f}}_k &= {\ff_k \ov \Ga (1-i \om)}= a e^{ib\omega} \prod_{\mathfrak{w}_s} \Big(1- \frac{\omega}{\mathfrak{w}_s} \Big) e^{\omega/\mathfrak{w}_s}, \label{eq:ftk} \\
                e^{2i\gamma_k} &= \frac{\tilde{\mathfrak{f}}_{-k}}{\tilde{\mathfrak{f}}_k} = e^{-2ib\omega} \prod_{\mathfrak{w}_s} \frac{\mathfrak{w}_s+\omega}{\mathfrak{w}_s-\omega} e^{-2\omega/\mathfrak{w}_s} \label{eq:igamma}
            \end{align}
            where $a , b \in \mathbb{R}$ are fixed by the quasinormal modes together with the asymptotic behavior in Proposition~\ref{prop:jost}.
                \end{prop}
This proposition follows from that:

\ben[(i)]
\item $\tilde\ff_k$ is entire.
\item $\tilde\ff_k$ has order one, which follows from~\eqref{ass1} and~\eqref{ass2}. 

\item Hadamard's factorization theorem then gives~\eqref{eq:ftk}, assuming $\tilde\ff (\om=0)\neq0$. The factors $e^{\om/\fw_s}$ are needed because $\sum_s1/|\fw_s|$ diverges.

\item  By~\eqref{refS} and $\Ga(z^*)=\Ga(z)^*$, $\tilde\ff(-\om^*)=\tilde\ff(\om)^*$, the set $\{\fw_s\}$ is invariant under $\fw_s\to-\fw_s^*$, the product is mapped into itself, with $a=\tilde\ff(0)$ and $b=-i\,\p_\om\log\tilde\ff (\om=0)$ both real.  $a$ and $b$ can be determined with the knowledge of $\{\fw_s\}$ by comparing~\eqref{eq:ftk} with~\eqref{ffas}, say, along $\om = i \ka, \; \ka \to +\infty$. 

\item \eqref{eq:igamma} is the ratio of~\eqref{eq:ftk} at $-\om$ and at $\om$.

\een
                
Motivated by the asymptotic behavior~\eqref{5qnm}, we can construct \emph{a model} for $\ff(\om)$ of AdS$_{d+1}$ black holes ($d \geq 3$) by taking the form~\eqref{5qnm} to be valid for all $n \geq 0$ (and similarly for the other set $-\fw_n^*$) and using the product formula~\eqref{eq:ftk}, 
\begin{equation}
    \tilde \ff_\om^{(\rm model)} = C {e^{i \om \fc}  \ov \Gamma(\frac{\mathfrak{b}-\omega}{\mathfrak{a}}) \Gamma(\frac{\mathfrak{b}^{\ast}+\omega}{\mathfrak{a}^{\ast}})}\,, \quad \fc  = 2\,\mathrm{Im}\frac{\log(i\mathfrak{a})}{\mathfrak{a}},  
   \quad  C = \Gamma(1+\nu) 2^{1+\nu} |(i\mathfrak{a})^{\frac{1}{2}-\frac{\mathfrak{b}}{\mathfrak{a}}}|^2 \ .
    \label{model} 
\end{equation}
This model captures the large $|\om|$ behavior of $\tilde \ff (\om)$.


\section{Analytic structure of the translation form factor and black hole singularity spectroscopy} \label{sec:keyan}

In momentum space, the translation form factor $\sF(k,k';s)$ takes a particularly simple form~\eqref{scf0}: it is analytic on $\CC\setminus[0,\infty)$, and its only singularity is a power-law branch point at $s=0$. Upon analytic continuation, it has infinitely many sheets, which differ only by an overall multiplicative constant (at fixed $k,k'$); in particular, no new singularities appear on higher sheets.

In this section, by contrast, we analyze the translation form factor $\sF(k';se^t)$~\eqref{slna} in mixed coordinate-momentum space. We will see that it has a rich analytic structure: its higher sheets carry new branch singularities, whose locations and prefactors encode the reflection of null rays off the black hole singularities in the Kruskal spacetime. This forms the basis for ``black hole singularity spectroscopy.'' Below, we first discuss the analytic properties of $\sF(k';se^t)$ at an abstract level, then give an explicit bulk interpretation, and finally show how its behavior near the singularities on higher sheets incorporate the reflection amplitudes of null rays off the black hole 
singularities.


\subsection{General structure} \label{sec:tsge}

We first consider the general structure of the translation form factor $\sF (k'; se^t)$~\eqref{slna}, 
which we copy here for convenience 
\be \label{forFa}
    \sF (k';z) =  \tilde \ff_{-k'}  \int {\mathrm{d} \om \ov 2 \pi} \,(-z)^{-i \om} {\Ga (i \om + \ep) \Ga (1-i (\om -\om') )\ov \ff (\om-\om', -q_i')} \,, \quad z = s e^t \ .
\ee
To analyze the behavior of~\eqref{forFa} it is convenient to  
 introduce the Fourier transform of $1/\ff_k$, 
\be \label{cedc}
\chi (\ft, q_i)  =  \sum_\omega\,\frac{e^{-i\omega \ft}}{\ff_k}  \ .
\ee
Below for notational simplicity, we will often suppress $q_i$ unless when explicitly needed. 
Since $1/\ff (\om)$ has poles only in the lower half complex $\om$-plane, we have 
\be 
\chi (\ft) \propto \th (\ft)  \ .
\ee
In particular, from the large $|\om|$ behavior~\eqref{ffas} of $1/\ff_k$, we find the small $\ft$ behavior\footnote{
Here $\ft_+^{-a}$ denotes the distribution equal to $\ft^{-a}$ for $\ft>0$ and zero for $\ft<0$, defined for ${\rm Re}\, a \geq 1$ by analytic continuation in $a$ from ${\rm Re}\, a<1$, where it is locally integrable.  $\chi (\ft)$ is a distribution as 
the integral~\eqref{cedc} does not converge for $\nu \geq \ha$. 
}
\begin{equation}\label{chiS}
\chi (\ft \to 0_+)=  \chi_{\text{AdS$_2$}} (\ft \to 0_+) = 
{1 \ov c_f} \frac{\ft_+^{-\nu-\frac12}}{\Gamma(\frac12-\nu)} \ .
\end{equation}
The inverse transform of~\eqref{cedc}  has the form 
\be  \label{inVF}
{1 \ov \ff_k} = \int_0^\infty d\ft \, e^{i \om \ft} \chi (\ft)  \ . 
\ee

Plugging~\eqref{inVF} into~\eqref{forFa} and performing the $\om$-integral using the Mellin-Barnes formula
\begin{equation}\label{MB0}
\Gamma(b) (1+ y)^{-b}=\int {d \om \ov 2 \pi}  \, \Gamma(i \omega + \ep)\,\Gamma(b-i\omega) y^{-i \om},
\end{equation}
we find 
\bln
   \sF (k';z) & =  \tilde \ff_{-k'} \Ga (1 +i \om') \int_0^\infty d\ft \, e^{\ft}  \chi (\ft) \le(e^\ft - z\ri)^{-1 -i \om'}   \\
   &=   \ff_{-k'} \int^{-1}_{-\infty} d U \, \tilde \chi (U) \le(- U  - z\ri)^{-1 -i \om'}  ,
   \label{MB1}
   \end{align}
 where in the second line we have made a change of variable\footnote{The meaning of the variable change will be clear in the next subsection.} $U = - e^{\ft}$ and  introduced 
 \be\label{tchi}
 \tilde \chi (U) \equiv \chi ( \log (-U)) \ .
 \ee  
By definition $\tilde \chi (U)$ is supported only for $U \in (-\infty, -1]$ and from~\eqref{chiS} has the behavior near $-1$, 
 \begin{equation}\label{TchiS}
\tilde \chi (U \to -1)= \tilde \chi_{\text{AdS$_2$}} (U \to -1)= 
{1 \ov c_f} \frac{(- U -1)_+^{-\nu-\frac12}}{\Gamma(\frac12-\nu)} \ .
\end{equation}

The integral~\eqref{MB1} is well defined and single-valued for $z < 1$, but the branch point of $\le(- U  - z\ri)^{-1 -i \om'}$ falls into the integration range for $z >1$.  We thus conclude that $\sF (k';z)$ is an analytic function on the complex-$z$ plane with a branch point at $z=1$ and a branch cut  along $(1,\infty)$. This confirms the expectation at the end of Sec.~\ref{sec:TFD} (in particular, recall Fig.~\ref{fig:cuts} and the discussion  around it).

 The behavior of the branch point singularity at $z =1$ can be readily obtained using~\eqref{TchiS}, 
\bln \label{12K}
    \mathcal{F}(k'; z \to 1_-)  = { \ff_{-k'}  \ov  \ff_{\rm AdS_2} (-\om')}  \le(1- z \ri)^{-\ha -\nu - i \om'}    \  . 
\end{align}
The exponent  $-\ha -\nu - i \om'$ is universal for general AdS black holes.  
   
 For real $z>1$ and $-1>U> -z$, $-U -z \pm i0=(z+U)e^{\pm i\pi}$. From~\eqref{nabs}, we thus conclude that 
\begin{align}\label{00KRR}
K^{RR} (x, k';s) &=e^{i k' \cdot x} \ff_{k'} \int^{-z}_{-\infty} dU \,\tilde \chi (U)\,(-U-z)^{i\omega'-1},\\ 
K^{RL} (x,k';s) &=-e^{- i k' \cdot x} \ff_{-k'} \int_{-z}^{-1} dU\,\tilde \chi (U)\,(z+U)^{-i\omega'-1} \ .
\label{00KRL}
\end{align}

The branch of $\mathcal F(k';z)$ defined by~\eqref{MB1} on the cut complex $z$-plane $\CC \setminus [1, \infty)$ is the physical branch, which we denote by $\mathcal F^{(0)}(k';z)$. Analytically continuing across the cut leads to other sheets. We define the sheet reached by continuing $\mathcal F^{(0)}(k';z)$ across the cut from the lower edge $z=y-i0$ ($y>1$) to be the first sheet, and denote the corresponding branch by $M_0 \mathcal{F}^{(0)}(k';z)$. More explicitly, 
\be\label{defII} 
    M_0 \mathcal{F}^{(0)}(k';z) = \mathcal F^{(0)}(k';z)-\mathcal R(k';z)\ .
\ee
Here $\mathcal R(k';z)$ is the analytic continuation of the discontinuity of $\mathcal F^{(0)}$ across the cut,
\be\label{defsR}
    \begin{aligned}
    \mathcal R(k';y)
    &=\mathcal F_{\rm dis}(k';y)
    =\mathcal{F}^{(0)}(k';y+i0)-\mathcal{F}^{(0)}(k';y-i0)\\
    &=-2e^{ik'\cdot x}\sinh(\pi\omega')K^{RL}(x,k';s) \,,
    \qquad y=se^t>1 \,.
    \end{aligned}
\ee
Thus, up to the displayed kinematic factor and the change of variable $z=se^t$, we can regard $\mathcal R(k';z)$ as the analytic continuation of $K^{RL}(x,k';s)$ into the complex $s$-plane. 

\begin{figure}[t]
\centering
\includegraphics[width=\textwidth]{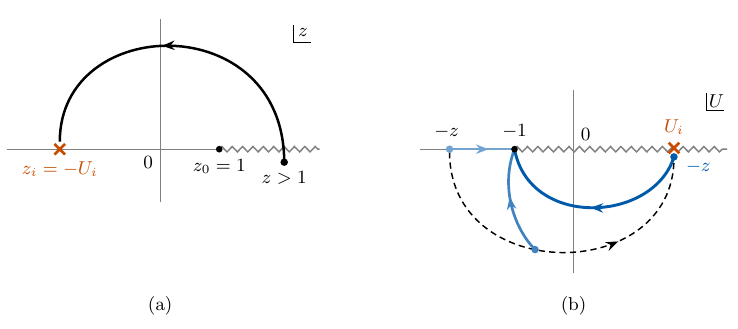}
\caption{Analytic continuation of $\sF (\om';z)$ to the first sheet. (a) Starting from real $z > 1$, just below the branch cut, we continue $z$ ``under'' the cut into the upper half-plane. (b) The corresponding contour of the integral~\eqref{AnaI} in the complex $U$-plane. The initial contour runs along the real axis from $-z < -1$ to $-1$. As $z$ moves along the path in (a), the endpoint $-z$ moves through the lower half-plane along the dashed curve, dragging the contour with it, as shown for an intermediate and the final position (darker blue). 
$\sI (\om';z)$ becomes singular when the endpoint reaches a singularity $U_i$ of $\tilde \chi^{(-)} (U)$ (taken here to be real and positive for illustration), i.e., at $z = z_i = - U_i$.}
\label{fig:contour}
\end{figure}

The analytic continuation can be performed using the integral in~\eqref{00KRL}, 
\be\label{AnaI}
\sI (\om'; z) \equiv \int_{-z}^{-1} dU\,\tilde \chi (U)\,(z+U)^{-i\omega'-1}  ,
\ee
which in turn requires analytically continuing $\tilde \chi(U)$ to the complex $U$-plane from its defining region of $U < -1$. 
From~\eqref{TchiS}, the analytically continued $\tilde \chi(U)$ has a branch point at $U =-1$ with a branch cut lying 
at $(-1, \infty)$.  
For the first sheet of $\sF (\om';z)$, we start with $z > 1$ just below the branch cut and move ``under'' it into the upper half complex $z$-plane, which means that we should analytically continue $\tilde \chi (U)$ through the {\it lower half} complex $U$-plane.
We will denote the corresponding function 
$\tilde \chi^{(-)} (U)$.\footnote{$\tilde \chi^{(+)} (U)$, defined by analytically continuation through $\Im U > 0$ gives $\sF (\om';z)$ on the $-1$-sheet.} 
As we vary $z$, the integration contour should be such that no singularity of the integrand is encountered. 
This can always be arranged except when $-z$ approaches a singularity of $\tilde \chi (U)$, where $\sI (\om';z)$ develops a singularity, which give rise to singularities of $M_0\mathcal{F}^{(0)}(k';z)$ on the first sheet. See Fig.~\ref{fig:contour}.

From~\eqref{TchiS},  $\sI (\om';z)$ has a singularity $z=1$, 
\be 
\sI (\om';z \to 1) = \frac{\sqrt{2\pi}}{2^{1+\nu}\Gamma(1+\nu)} \frac{\Gamma(-i\omega')}{\Gamma(\frac{1}{2}-\nu-i\omega')} (z-1)^{-\frac{1}{2}-\nu-i\omega'} + \text{less singular}  ,
\ee
which leads to the singularity of $M_0\mathcal{F}^{(0)}(k';z)$ at $z=1$ of the form 
\begin{align}\label{1sing}
    M_0\mathcal{F}^{(0)}(k';z \to 1) &= e^{-2\pi i(\frac{1}{2}+\nu+i\omega')}\, \frac{\mathfrak f_{-k'}}{\mathfrak f_{\rm AdS_2}(-\omega')}\,(1-z)^{-\frac12-\nu-i\omega'} + \text{less singular} \\
    &= e^{-2\pi i(\frac{1}{2} + \nu+i\omega')} \mathcal{F}^{(0)}(k';z \to 1) + \text{less singular} \,.
\end{align}
In addition to the singularity at $z=1$ ``inherited'' from the physical sheet, we will show in Sec.~\ref{sec:BHS} that $M_0\mathcal{F}^{(0)}(k';z)$ has other singularities which encode information about the black hole singularity.

Below in Sec.~\ref{sec:bulk} we first give a bulk interpretation of $\tilde \chi (U)$ and the translation form factor $\sF (\om';z)$, then in Sec.~\ref{sec:BHS} derive additional singularities of  $M_0\mathcal{F}^{(0)}(k';z)$ and their connections to the black hole singularity.

\subsection{Bulk interpretation of the translation form factor}\label{sec:bulk}

Here we give a bulk interpretation of the expression~\eqref{MB1} by re-deriving it using a bulk perspective. 
Such a derivation enables us to identify possible singularities of $\tilde \chi (U)$ using the bulk geometry. 

\begin{figure}[t]
\centering
\includegraphics{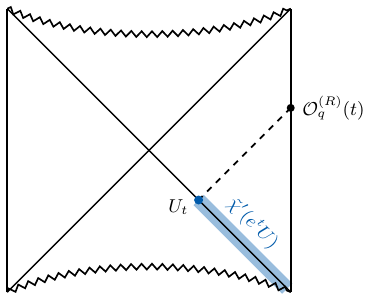}
\caption{The boundary operator $\sO^{(R)}_q(t)$ can be expressed in terms of the bulk field on the past horizon $V=0$, smeared with the kernel $\tilde \chi' (e^t U)$, which is supported on the shaded region $U < U_t$. The upper limit $U_t = - e^{-t}$ is the intersection of the past light ray from the boundary point at time $t$ (dashed) with the past horizon.}
\label{fig:supo}
\end{figure}

Since half-sided modular translation $U(s) = e^{-i \sG_- s}$ acts on the past horizon as a local translation, it is convenient to express the boundary operator in terms of the bulk field  on the past horizon. From~\eqref{bdo0} and~\eqref{bdo1}, we can write  $\sO^{(R)}_q (t) \equiv \sum_\omega e^{-i\omega t}\sO^{(R)} (\omega,q_i)$ 
as 
\be \label{orda}
\sO^{(R)}_q (t) =\sum_\om {1 \ov \sqrt{2 |\om|}} N_k  e^{- i \om t} a_k^{(R)} \ .
\ee
Using~\eqref{IMellin} to solve for $a_k^{(R)}$ in~\eqref{orda} and using~\eqref{djeN}, we find\footnote{Here $\tilde{\chi}'$ denotes the distributional derivative, $\int_{-\infty}^{-1} \mathrm{d}U \, \tilde{\chi}'(U) f(U) = -\int_{-\infty}^{-1} \mathrm{d}U\, \tilde{\chi}(U) f'(U)$.
Note that there is no boundary term here, since it is contained in the distributional definition of $\tilde{\chi}$ itself.
\label{ft:dis}} 
\bln
\sO^{(R)}_q(t) &=\int {d \omega \ov 2 \pi} \,e^{-i\omega t}\Big(-\frac{2i\omega}{\ff(\omega)}\Big)\int du \, e^{i\omega u}\,\Phi_q^{(R)} (U) , \quad U = - e^{-u}, \\
& =\int du\,\Phi_q^{(R)} (U)\int {d \omega \ov 2 \pi} \,\frac{(-2i\omega)\,e^{-i\omega(t-u)}}{\ff(\omega)} \\
& =  - 2 e^t \int_{-\infty}^{U_t} dU  \,\Phi^{(R)}_q(U) \tilde \chi' (e^t U) , \quad U_t \equiv -e^{-t} 
\label{shal}
\end{align} 
where in the third equality we have used~\eqref{cedc} and~\eqref{tchi}, and $U$ is the Kruskal $U$-coordinate on the past horizon $V=0$. 
The upper limit of the integration in~\eqref{shal} follows from the fact that $\tilde \chi (U)$ is supported only for $U \in (-\infty, -1]$. We thus find that $\tilde \chi$, the Fourier transform of $1/\ff_k$, gives the smearing kernel of the boundary operator $\sO^{(R)}_q (t)$ on the past horizon, through its derivative $\tilde \chi'$. The upper limit of the integral, $U_t = - e^{-t}$, is the intersection of the past light ray from the boundary point with the past horizon. See Fig.~\ref{fig:supo}.

We make some further remarks: 

\ben 

\item The appearance of $e^t$ factor in the argument of $\tilde \chi$ in~\eqref{shal} can be  understood from that a translation in $t \to t+c$ on the boundary corresponds to a boost $U \to e^{-c} U$.

\item There is another, closely related, bulk interpretation of $\tilde \chi (U)$. By~\eqref{defff1}, 
\be
{2\nu \ov \ff_{-k}}\, h^A_k (\rz) = \tilde g_k (\rz) - {\fk_{-k} \ov \ff_{-k}}\, g_k (\rz) \ .
\ee
So $(2\nu/\ff_{-k})\, h^A_k$ is the solution whose non-normalizable coefficient, the source, is $1$, and which is purely
outgoing at the past horizon. That is, it is the
advanced boundary-to-bulk propagator in momentum space.\footnote{In Euclidean signature the boundary-to-bulk propagator is
fixed by a delta-function source and regularity in the interior. In Lorentzian signature a condition at the horizon is
needed instead, and it is not unique: $(2\nu/\ff_{k})\, h^R_k$, purely infalling at the future horizon, gives the retarded
propagator, and $(2\nu/\ff_{-k})\, h^A_k$, purely outgoing at the past horizon, the advanced one.}
Denote by $\mathcal K_q (U, V)$ the advanced boundary-to-bulk propagator in coordinate time, i.e., the solution
of~\eqref{eq:wave} with boundary source $\de (t)$ at $t=0$ that is purely outgoing at the past horizon. Its value on the
past horizon $V=0$ is the Fourier transform of $(2\nu/\ff_{-k})\, h^A_k = (2\nu/\ff_{-k})\, e^{-i\om\rz}$,
\be \label{bbP}
2 \nu \sum_\om {e^{-i \om (t + \rz)} \ov \ff_{-k}} = 2 \nu\, \chi (- (t + \rz)) = 2\nu\, \tilde \chi (U)
= \mathcal K_q (U, V=0), \quad U = - e^{- (t+ \rz)} \ .
\ee

The smearing kernel of $\sO^{(R)}_q (t)$ on the past horizon is not $\mathcal K_q(U,0)$ itself but its derivative along
the horizon, $\partial_U \mathcal K_q (U,0)$, up to normalization.

\item The singular behavior~\eqref{chiS} of $\chi (\ft)$ at $\ft =0$ (and accordingly the singular behavior~\eqref{TchiS} of $\tilde \chi (U)$ at $U=-1$) can be interpreted as the usual light-cone singularity where 
the light ray from a boundary source at $t=0$ crosses the past horizon. The exponent $\nu + \ha$ is the dimension of the operator in AdS$_2$. More explicitly, recall that in the derivation of~\eqref{ffas}, in the large frequency limit (with fixed transverse momentum $q_i$), the transverse dimensions and details of the black hole geometry do not matter, leading to an effective AdS$_2$ geometry. 
An operator $\mathcal{O}^{(R)}(t,x_i)$ of conformal dimension $\Delta=\frac{d}{2}+\nu$, after ``dimensional reduction'' along the spatial directions, results in an operator in one-dimension of dimension $\ha + \nu$. 

\begin{figure}[t]
\centering
\includegraphics{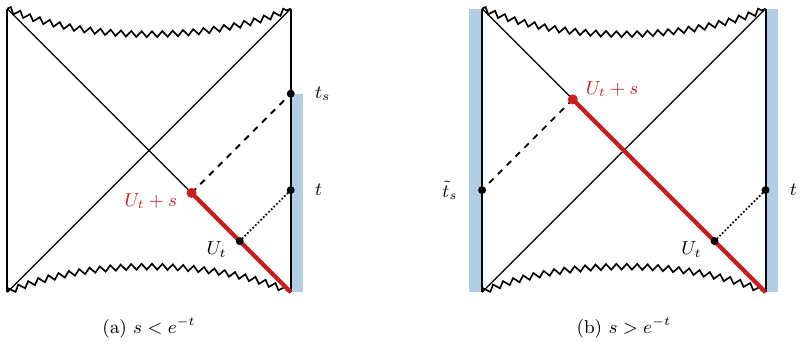}
\caption{The support of $\sO^{(R)}_q (t;s)$ on the horizon $V=0$ (red). (a) For $s<e^{-t}$, $U_t + s < 0$, and the support still lies within the past horizon of the $R$ region. ``Projecting'' it back to the right boundary yields a non-local operator supported in the region $t' \leq t_s$ (shaded). (b) For $s>e^{-t}$, $U_t + s > 0$, and the support now extends to the future horizon of the $L$ region. As we will see later, the boundary support of $\sO^{(R)}_q (t;s)$ then fills both the left and right boundaries (shaded). The point $\tilde{t}_s$ on the $L$ boundary, which is connected by a null ray to the point $U = U_t+s$ on the horizon, will be important in later discussions.}
\label{fig:supo1}
\end{figure}

\item From~\eqref{shal} and~\eqref{horT} we can now readily obtain the action of $U(s)$ on $\sO^{(R)}_q (t)$,  
\begin{align}\label{transl}
\sO^{(R)}_q (t;s) & \equiv U(s)^\dagger\,\sO^{(R)}_q (t)\,U(s) =- 2 e^t \int_{-\infty}^{U_t} dU \, \tilde \chi' (e^t U) \Phi^{(R)}_q(s+ U)
\ .
\end{align}
In~\eqref{transl}, the horizon field $\Phi^{(R)}_q$ is evaluated at the point $s+U$. For $s + U_t = U_t (1-z)
<0$~(or $z = s e^t < 1$) the whole support $U \leq U_t$ stays at $U<0$. For $s + U_t > 0$ the part $-s < U \leq U_t$ (or $-z < e^t U < -1$) has been moved to $U>0$, onto the left future horizon. See Fig.~\ref{fig:supo1}.

\item \label{item:Sh}
For $s < e^{-t}$, the smearing function of $\sO^{(R)}_q (t;s)$ is $\tilde \chi' (e^t U - z)$, with its edge at $U = -e^{-t} + s = U_t + s < 0$. ``Projecting'' this support back to the right boundary yields a non-local operator supported in the region $t' \leq t_s$, where $t_s$ is defined by $U_{t_s} = U_t + s = U_t (1-z)$, i.e., $t_s = t - \log (1-z)$.\footnote{Recall~\eqref{Nts} and the discussion at the end of Sec.~\ref{sec:TFD}.}. See Fig.~\ref{fig:supo1}(a).  We will see in Sec.~\ref{sec:fiZ} that, up to a scale factor, the ``front'' of the boundary support is given by the local operator $\sO^{(R)}_q (t_s)$. As $s \to e^{-t}$, the edge of the support on the past horizon reaches the bifurcation surface, while on the right boundary the front at $t_s$ reaches future infinity.

For $s > e^{-t}$, the support of $\sO^{(R)}_q (t;s)$ on the $V=0$ slice now also includes part of the future horizon of the $L$ region. We will later see in Sec.~\ref{sec:fiZ1} that the support of $\sO^{(R)}_q (t;s)$ on the boundaries involves both the full $R$ and $L$ boundaries. 
The edge of the support on the $V=0$ singles out a special point $\tilde t_s$ (see Fig.~\ref{fig:supo1}(b)) on the $L$ boundary, which will also play a role in the discussions of Sec.~\ref{sec:fiZ1} and Sec.~\ref{sec:Corrs}.

\een

We further note that 
\be \label{bBco}
\vev{\Om|\Phi^{(R)}_q(U)  \sO^{(R)} (k')|\Om} = \delta_{q+q',0}\;C_{k'}\,(-U +i0)^{-i\omega'}, 
\quad C_{k'}=\frac{-i\,e^{-\pi\omega'}}{2\ff_{k'}\sinh\pi\omega'}  \ .
\ee
where we have used~\eqref{dePhi} and~\eqref{Acor}, and the $i 0$ prescription again follows from that $e^{-i \sG_- s}$, which generates 
translation of $\Phi^{(R)}_q(U)$, is analytic in the lower half $s$-plane. 

From~\eqref{transl} and~\eqref{bBco} we then find that
\bln
G_+ (t, k';s) \de_{q+q',0} & = \vev{\Om|\sO^{(R)}_q (t;s)  \sO^{(R)} (k')|\Om}  \\
& = -2 e^t \int_{-\infty}^{U_t } dU \, \tilde \chi' (e^t U) \vev{\Om|\Phi^{(R)}_q(U + s)  \sO^{(R)} (k')|\Om} \\
& = -2 \delta_{q+q',0}\;C_{k'}\, e^t  \int_{-\infty}^{U_t} dU \, \tilde \chi' (e^t U) (-U - s +i0)^{-i\omega'} \\
& = 2 \delta_{q+q',0}\;C_{k'}\, i \om' e^{i \om' t} \int_{-\infty}^{-1} dU \, \tilde \chi (U) (-U - z +i0)^{-i\omega'-1} ,
\label{fiEx}
\end{align} 
where in the last line we have rescaled $e^t U \to U$ and performed integration by parts (recall footnote~\ref{ft:dis}).
Dividing~\eqref{fiEx} by $e^{i \om' t} G_+ (-k')$ (equation~\eqref{heb}) precisely recovers~\eqref{MB1}. 
Note that the rescaling $e^t U \to U$ in~\eqref{fiEx} is equivalent to shifting $\sO^{(R)}_q (t)$ to $t=0$. 


Some further remarks:

\ben[(i)]

\item We now have a clear interpretation of the integrand of~\eqref{MB1}: 
$U$ labels a point on the past horizon of the support of the smearing function $\tilde \chi (U)$ of $\sO^{(R)}_q (t=0)$, while the factor $(-U - z)^{-i\omega'-1}$ comes from the overlap~\eqref{bBco}~(with $\Phi^{(R)}_q(U)$ shifted by $z$ from a half-sided translation), which is the ``wave function'' of $ \sO^{(R)} (k')$ on the past horizon.

\item The branch point $z=1$ is where the translation brings the edge $U=-1$ of the support to the bifurcation surface. For real $z>1$ part of the translated support is on the left future horizon.

\begin{figure}[t]
    \centering
    \includegraphics{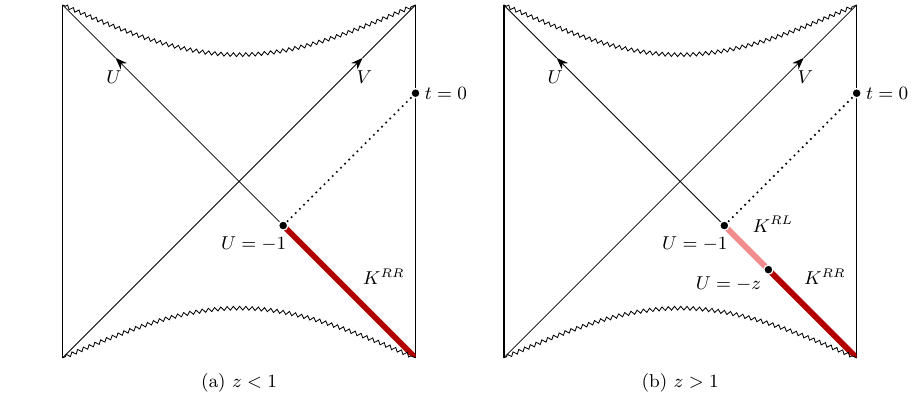}
    \caption{Integration ranges of $K^{RR}$ and $K^{RL}$ for $z < 1$ and $z > 1$ respectively.}
    \label{fig:supo2}
\end{figure}

\item Equations~\eqref{00KRR}--\eqref{00KRL} now have a simple interpretation:  $K^{RR}$ involves the range of $U$ ($U<-z$) where the translated operator still lies on the right past horizon, while $K^{RL}$ involves the range of $U$ ($-1>U >-z$) that has crossed the bifurcation surface and is pushed onto the left future horizon from the translation. See Fig.~\ref{fig:supo2}.

\een

\subsection{Singularities on the first sheet and black hole singularity spectroscopy} \label{sec:BHS}

We now proceed to search for the singularities of  $\tilde \chi (U)$  based on its bulk interpretation discussed in the last subsection. 
We will see that the singularities of $\tilde \chi (U)$ encode geometric and ``scattering'' information of the black hole singularity.

\subsubsection{Singular behavior from ray tracing}

Recall that $\tilde \chi (U)$ is defined from the Fourier transform of $1/\ff (\om)$ (\eqref{cedc} and~\eqref{tchi}), has support 
for $U < -1$ (as a consequence of causality), and has a ``light-cone'' singularity~\eqref{TchiS} at $U=-1$.  As discussed below~\eqref{AnaI}, 
its analytic continuation has a branch cut at $(-1, \infty)$ and the relevant branch is $\tilde \chi^{(-)} (U)$, obtained through analytic continuation with $\Im U < 0$. 

To find the singularities of $\tilde \chi^{(-)} (U)$, we use the identification~\eqref{bbP}, copied here for convenience 
\be
2 \nu \tilde \chi (U) = \sK_q (U, V=0) \ .
\ee
Here $\sK_q (U, V)$ is the advanced boundary-to-bulk propagator with a boundary source $\de (t)$ at the right boundary point $S_0 = (U_0, V_0) = (-1, 1)$.  $ \sK_q (U, V)$ has the following properties: 
\begin{itemize}
\item It solves the equation~\eqref{eq:wave} and is supported in the causal past $J^-(S_0)=\{U\leq-1\}$. 
In this region, it is singular only along the past light cone $U=-1$.

\item  It is normalizable at the boundary, except at $S_0$.
\end{itemize}

We can identify
\be 
\tilde \chi^{(-)} (U) = {1 \ov 2 \nu} \sK_q^{(-)} (U, V=0)
\ee
where $\sK_q^{(-)} (U, V)$ is the analytic continuation of $ \sK_q (U, V)$ from $J^- (S_0)$ to complex values of $U, V$ through the lower complex $U$-plane.  Singularities of $\tilde \chi^{(-)} (U) $ can thus be obtained from those of $\sK_q^{(-)} (U, V)$ at the $V=0$ axis. 

\begin{figure}[t]
\centering
\includegraphics{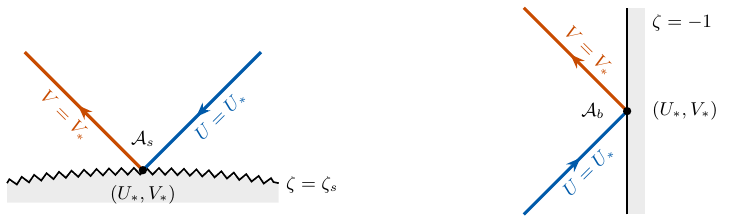}
\caption{Singular behavior~\eqref{fron} along a characteristic line (blue) can be ``transferred'' to an intersecting characteristic line (orange) when they meet at a point $(U_{\ast},V_{\ast})$ on a singular curve of $\tilde V_q (\ze)$, i.e., at the black hole singularity $\ze = \ze_s$ (left) or the boundary $\ze = -1$ (right). The magnitude of the singular front on the outgoing characteristic is related to that on the ingoing one by the reflection amplitudes $\mathcal{A}_s$ and $\mathcal{A}_b$, respectively. The same applies with $U$ and $V$ exchanged.}
\label{fig:reflect}
\end{figure}

For a differential equation of the form~\eqref{eq:wave}, in a region where $\tilde V_q$ is analytic, singularities of a solution must  propagate along
the characteristic lines
\be
U=\text{constant}\qquad\text{or}\qquad V=\text{constant} \ .
\ee
Along a singular ray, say $U=U_*$, the most singular piece of a solution $\psi$ to~\eqref{eq:wave} can be written as 
\be\label{fron}
\psi \simeq A (U-U_*)^{-\lam}  ,
\ee
where $A$ is a constant along the ray. In a regular region, two crossing singular lines $U= U_*$ and $V= V_*$ simply pass through each other without any change. However, at a singular curve of $\tilde V_q$, i.e., at the boundary or the black hole singularity, singular behavior 
can be ``transferred'' between the two intersecting lines. See Fig.~\ref{fig:reflect}. How the singular behavior gets transferred can be obtained from the local analysis near the intersection. See Appendix~\ref{app:prop} for more details.

\begin{figure}[t]
\centering
\includegraphics{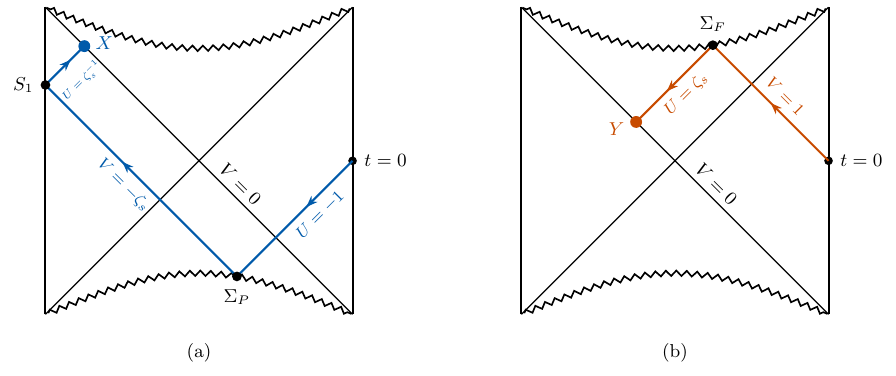}
\caption{$\tilde \chi^{(-)}(U)$ has singularities at the $U$-coordinates of two points $X$ and $Y$ on the horizon $V=0$, reached by null rays from the boundary point at $t=0$, $(U,V) = (-1,1)$. (a) $X$, at $U=\ze_s^{-1}$, is reached by bouncing off $\Sig_P = (-1, -\ze_s)$ on the past singularity and then $S_1 = (\ze_s^{-1}, -\ze_s)$ on the $L$ boundary. (b) $Y$, at $U=\ze_s$, is reached by bouncing off $\Sig_F = (\ze_s, 1)$ on the future singularity. Each segment is labeled by its constant null coordinate.}
\label{fig:XY}
\end{figure}

Applying this to $\sK_q (U, V)$ before performing analytic continuation, we  conclude that its only singular line is the past light ray $U=-1$ of $S_0$, and near $U=-1$, 
\be\label{siK0}
\sK_q (U, V) \simeq  A_0 \,(-1-U)_+^{-\nu-\tfrac12} ,  \quad A_0 = 2 \nu a_0, \quad a_0 = {1 \ov c_f} {1 \ov \Gamma(\frac12-\nu)} 
, \quad 
\ee
where $a_0$ is the prefactor in~\eqref{TchiS}. Below we will suppress the subscript $_{+}$ for notational simplicity. The value of $A_0$ follows from that since it is constant along the ray, it can thus be determined from~\eqref{TchiS} at $V=0$. Singular lines of $\sK_q^{(-)} (U, V)$ outside $J^- (S_0)$ can then be obtained from~\eqref{siK0} by analytic continuation and performing ray tracing. In particular, following the rules outlined in the previous paragraph, we can immediately identify points $X$ ($U= \ze_s^{-1}, V=0$) and $Y$ ($U= \ze_s, V=0$) in Fig.~\ref{fig:XY} as the 
singularities of $\tilde \chi^{(-)} (U)$.

In Appendix~\ref{app:details}, we give a detailed discussion of the ray-tracing procedure. Here we state the main results. 

For point $X$,  the singular ray $U= U_0 = -1$ bounces from the past singularity at $\Sig_P = (-1, -\ze_s)$ into the ray $V = V_1 = - \ze_s$, which is in turn bounced from the boundary point $S_{1} = (\ze_s^{-1} , - \ze_s)$ into $U = U_1 = \ze_s^{-1}$ to intersect with the $V=0$ line at $X$. The local analysis described in Appendix~\ref{app:prop} can be straightforwardly applied to the ``reflections'' at $\Sig_P$ and $S_1$ 
to show that 
\bega \label{cgrie}
\tilde \chi^{(-)}  (U) =  {1 \ov 2 \nu} \sK_q^{(-)} (U, V=0) =  a_+ (\ze_s^{-1} -U)^{-(\nu +\ha)} +\text{less singular},  \quad U \to (\ze_s^{-1})_-  , \\
    a_+ = a_0  e^{-i \pi (\frac{1}{2}+\nu)} \mathcal{A}_b \mathcal{A}_s = {e^{-i \pi (\frac{1}{2}+\nu)} \ov c_f} {1 \ov \Gamma(\frac12-\nu)} 
     \frac{\cos\pi\gamma}{\cos\pi\nu}  \ze_s^{-\ha - \nu} ,\\
  \sA_b = \ze_s^{-1-2 \nu} , \quad
  \sA_s = \frac{\cos\pi\gamma}{\cos\pi\nu}  \ze_s^{\ha + \nu}, \quad \ga = \bca 0 & d \geq 3 \cr i q & d=2 \eca ,
  \end{gather} 
where $\sA_b$ and $\sA_s$ are certain reflection amplitudes of null rays off the boundary and black hole singularity respectively. 
A key element for the derivation of~\eqref{cgrie} is that~\eqref{siK0} is a pure front (as a consequence of causality), which means that~\eqref{siK0} does not contain a regular part near $U=-1$.

For point $Y$, we first need to analytically continue~\eqref{siK0} to obtain the behavior close to the line $V = V_0 =1$, 
and follow $V =V_0$ ray to the future black hole singularity at $\Sig_F = (U_{-1}, V_0)$, which is reflected  into the line $U = U_{-1}$ with $U_{-1} = \ze_s$. $U= U_{-1}$ intersects with $V=0$ at $Y = (\ze_s, 0)$. The story here is more intricate as the analytic continuation does not in general give a pure front. For even $d$ (which includes AdS$_5$ Schwarzschild and BTZ), it is possible to show that the front pure and the singular behavior can be traced to $Y$, leading to 
\bega\label{cgrie1}
\tilde \chi^{(-)}  (U) =  {1 \ov 2 \nu} \sK_q^{(-)} (U, V=0) = a_- (\ze_s -U)^{-(\nu +\ha)} +\text{less singular},  \quad U \to (\ze_s)_-  , \\
a_- = a_0  e^{-i \pi (\frac{1}{2}+\nu)}  \mathcal{A}_s =  {e^{-i \pi (\frac{1}{2}+\nu)} \ov c_f} {1 \ov \Gamma(\frac12-\nu)} 
     \frac{\cos\pi\gamma}{\cos\pi\nu}  \ze_s^{\ha + \nu} \ .
\end{gather} 
For odd $d$, such as the AdS$_4$ Schwarzschild, while we expect there exists a singularity at $U = U_{-1} = \ze_s$ with the same exponent, the prefactor can no longer be determined. We elaborate more on this using the model~\eqref{model} below in Sec.~\ref{sec:EXA}. 

\subsubsection{$X$-image singularity directly from Fourier transform} 

We can also derive~\eqref{cgrie} (for $d \geq 3$) from~\eqref{main}--\eqref{main1} by performing directly the Fourier transform~\eqref{cedc}. From~\eqref{main}, we can write $1/\ff$ as 
\be\label{inVF2}
\frac1{\ff(\om)}=\frac{(-i \om)^{\nu-\frac12}}{c_f \sB}\Big[1+X(\om)+\frac{X^2 (\om)}{1-X(\om)} \Big],
\ee
where we have decomposed $1/(1-X)$ in a way that will be useful below. Given~\eqref{tchi} and that $\Im U < 0$, we should consider $\Im \ft > 0$. It is then convenient to split~\eqref{cedc} as 
\be 
\chi (\ft)  = \chi_+ + \chi_- , \quad \chi_+ = \int_{0}^\infty {d \om \ov 2 \pi} \,{e^{-i\om \ft} \ov \ff(\om)} , \quad
\chi_- = \int_{-\infty}^0{d \om \ov 2 \pi} \,{e^{-i\om \ft} \ov \ff(\om)}  ,
\ee
and $\chi_- (\ft)$ is analytic for $\Im \ft > 0$. We thus focus on $\chi_+ (\ft)$, and note that  
\begin{gather}
S_+(v) \equiv \int_0^\infty {d \om \ov 2 \pi}\frac{e^{-i\om v}\,(-i \om)^{\nu-\frac12}}{c_f}=c_+\,(iv)^{-\nu-\frac12},\quad c_+=(-i)^{\nu -\ha} \frac{\Gamma(\nu+\frac12)}{2\pi c_f} \ . \label{eq:Spm}
\end{gather}

Now insert~\eqref{inVF2} into $\chi_+ (\ft)$, which is enough for our purpose as the singular behavior of $\chi_+ (\ft)$ should come from the region $\om \to \infty$. The term $1$ in the bracket contributes to the singularity at $U=-1$, which we already considered.\footnote{The $1/\sB = 1 + O(1/\om)$ factor gives less singular terms and can be ignored for our purpose.}   
The $X$-term gives a contribution of the form  
\be\label{spm1}
\sR\int_0^\infty {d \om \ov 2 \pi} \, e^{-i\om(\ft-2 \rz_s)}(- i \om)^{\nu-\frac12}/c_f=\sR\,S_+(\ft- 2 \rz_s) \ .
\ee
It can be readily checked that~\eqref{spm1} precisely agrees with~\eqref{cgrie} upon using~\eqref{tchi} (and $\ga =0$). 
It can be also checked that the term $X^2/(1-X)$ gives an integral that converges for $\ft \sim 2 \rz_s$ and is analytic there. 

We have thus precisely recovered the singularity due to the $X$-image from Fourier transform of $1/\ff (\om)$. 
The $Y$-image singularity cannot be obtained in the same way: on the positive real axis,~\eqref{inVF2} contains no term that can give rise to such a singularity directly.\footnote{Naively, one can get something analogous to the $Y$-image singularity by using~\eqref{main2}. However, for $\chi_+$, we need the behavior of $1/\ff$ along the positive real axis and~\eqref{main2} cannot be used.} This mirrors the more subtle situation in the treatment of $Y$-image singularity in the ray-tracing approach. 
 It is conceivable that the $Y$-image singularity arises from the large-order behavior of the $1/\om$ expansion of $1/\ff$ (i.e., of $1/\sB$) via resurgence, which we will not pursue here.


Note that we have encountered two sets of ``scattering amplitudes'' from the black hole singularity and the boundary: $\sA_s$, $\sA_b$ for the propagation of fronts of $\sK_q(U,V)$ in position space, and $\sR_s$, $\sR_b$ for waves in frequency space, in obtaining $\ff(\om)$. 
Of course, they contain physically equivalent information. 




\subsubsection{Implications for translation form factor and correlation functions}

From~\eqref{cgrie} and~\eqref{cgrie1}, $\sI (\om';z)$ and $M_0\mathcal{F}^{(0)}(k';z)$ have singularities (which are absent from  the physical sheet) at\footnote{Note $z_\pm$ is approached from the upper half plane, so $-1 = e^{i \pi}$.} 
\be
z_\pm = - U_{\pm 1} = - \ze_s^{\mp 1} =  e^{\pm {\tilde \b \ov 2} + i \pi} = e^{2 \rz_s} , e^{-2 \rz_s^*} ,
\ee  
of the form 
\begin{gather}
    \mathcal{I}(\omega';z\to z_{\pm}) \simeq a_{\pm} e^{\pi\omega'} \frac{\Gamma(-i\omega')\Gamma(\frac{1}{2}+\nu+i\omega')}{\Gamma(\frac{1}{2}+\nu)} (z-z_{\pm})^{-\frac{1}{2}-\nu-i\omega'} ,\\
    \label{newSi}
        M_0\mathcal{F}^{(0)}(k';z \to z_\pm) \simeq C_\pm (\om') \frac{\tilde{\mathfrak{f}}(-k')}{\tilde{\mathfrak{f}}_{\mathrm{AdS}_2}(-\omega')} \Big(1-\frac{z}{z_\pm}\Big)^{-\frac{1}{2}-\nu-i\omega'} , \\
        C_\pm  \equiv  -2i \cos(\pi\nu) e^{\pi\omega'} \frac{a_{\pm}}{a_0} (-z_\pm)^{-\frac{1}{2}-\nu-i\omega'} 
        = -2i \cos (\pi \ga ) e^{-i \pi (\nu +\ha)} e^{\pi\omega'} \ze_s^{\pm i \om'} 
        \ .
    \end{gather}
    
For $d\geq3$ ($\ga=0$), using~\eqref{main1},~\eqref{main3} and~\eqref{abws}, we can further write $C_\pm$ as 
\bega\label{c+}
   C_+  = X (-\om') = e^{- 2 \pi i {\fb \ov \fa} - 2 i \om' \rz_s }  = e^{- 2 \pi i {\fb  + \om' \ov \fa}  }, \\
   C_-   =  4 Y(-\om')  =  e^{- 2 \pi i {\fb \ov \fa} + 2 i \om' \rz_s^* } = 4  e^{- 2 \pi i \le({\fb^* \ov \fa^*} - {\om' \ov \fa^*}\ri) }  \ .
    \label{c-}
\end{gather}    
  Denoting the prefactor in~\eqref{1sing} at $z =1$ as $C_1 = e^{- 2 \pi i (\nu + \ha + i \om')}$, we note that 
\be \label{c1}
C_1 =- {C_+ C_- \ov 4 } = - X(-\om') Y (-\om')  \ .
\ee

From~\eqref{nab0} and~\eqref{kjs}, $G_+ (x,k';s)$ can be extended to the first sheet, which we will denote as $G_+^{(1)} (x,k';s)$, and we have
\be
G_+^{(1)} (x,k';s) = e^{- i k' \cdot x}  M_0 \sF^{(0)} (k'; s e^t) G_- (k') ,
\ee
which then has singularities at 
\be 
s_\pm e^t = - e^{\pm {\tilde \b \ov 2}}  \quad \to \quad s_\pm = e^{ -t + 2 \rz_s}, e^{- t - 2 \rz_s^*} \ .
\ee

For BTZ black hole, $\tilde \b =0, \ze_s= 1$,  $X$ and $Y$ images coincide and $C_+ = C_-$. We have a single singularity at $z =-1$ near which 
     \begin{gather} \label{2sing}
    M_0\mathcal{F}^{(0)}(k';z \to -1) \simeq C  \frac{\tilde{\mathfrak{f}}(-k')}{\tilde{\mathfrak{f}}_{\mathrm{AdS}_2}(-\omega')} \Big(1+ z\Big)^{-\frac{1}{2}-\nu-i\omega'} \\
       C = C_+ = C_- =  -2i e^{-i \pi (\nu +\ha)} \cosh (\pi q )  e^{\pi\omega'}  =  e^{-2\pi i q_+'} + e^{-2\pi i q_-'} ,
       \label{2sing2}
\end{gather}
where we have used~\eqref{ndo}.

\subsection{More on BTZ and a model for higher dimensional black holes} \label{sec:EXA}

The discussion of Sec.~\ref{sec:BHS} probes the singular structure of $\sF (k';z)$ and half-sided evolved correlation function $G_+ (x, k';s)$ around $z = z_\pm$ on the first sheet.
In this section we probe the full structure of these quantities on the first sheet. For BTZ, $\sF (k';z)$ and thus $M_0 \sF (k';z)$ can be obtained in closed form. For $d \geq 3$, closed expressions cannot be obtained. We instead use the model~\eqref{model} to gain some insight, in particular on the singularity of $G^{(1)} (x,x')$ (recall its definition~\eqref{defg1}) on the first sheet.

For AdS$_2$ and BTZ, the integral in~\eqref{slna} can be evaluated in closed form, and we find
\begin{alignat}{2}
    &\mathrm{AdS}_2: \quad &&\sF (\om'; z) = (1-z)^{-\frac{1}{2}-\nu-i\omega'} \,, \label{adssF} \\
    &\text{BTZ}: \quad && \mathcal{F}(k'; z) = \pi^{-\frac{1}{2}} \Gamma(q_+'+\tfrac{1}{2})\Gamma(q_-'+\tfrac{1}{2})\, {}_2\tilde{F}_1\big(2q_+', 2q_-', \tfrac{3}{2}+\nu+i\omega'; \tfrac{1+z}{2} \big) \,. \label{tsh}
\end{alignat}
 It can be readily seen from~\eqref{adssF} and~\eqref{tsh} that~\eqref{12K} is recovered near $z=1$. Below we will suppress $'$ in $k'$.

For $\mathrm{AdS}_2$, it can be seen from \eqref{adssF} that there is no new structure on higher sheets as anticipated earlier. In contrast, the expression~\eqref{tsh} for BTZ exhibits a richer structure. To see this, it is useful to rewrite~\eqref{tsh} using the connection formula for hypergeometric functions as
\begin{align}
    \mathcal{F}^{(0)} (k; z) &= -\frac{2^{\frac{1}{2}-\nu-i\omega}\pi^{3/2}}{\Gamma({q}_+)\Gamma({q}_-)} \frac{(1-z)^{-\frac{1}{2}-\nu-i\omega}}{\cos(\pi(1+\nu+i\omega))} {}_2\tilde{F}_1\big(\tfrac{1}{2}+iq, \tfrac{1}{2}-iq, \tfrac{1}{2}-\nu-i\omega; \tfrac{1-z}{2}\big) \nonumber \\
    &\hspace{5mm} + \frac{\cosh(\pi q)}{\cos(\pi(1+\nu+i\omega))} \frac{\Gamma({q}_++\frac{1}{2}) \Gamma({q}_-+\frac{1}{2})}{\pi^{1/2}} {}_2\tilde{F}_1\big(2{q}_+, 2{q}_-,  \tfrac{3}{2}+\nu+i\omega; \tfrac{1-z}{2} \big) \ .
    \label{eq:BTZ-mathcalFmkz-connection-formula} 
\end{align}
From the discontinuity across the branch cut $(1, \infty)$, the function $\sR (k;z)$ defined in~\eqref{defsR} then has the form 
\be
    \sR(k;z) =  i \frac{(2 \pi)^{3 \ov 2} 2^{-\nu-i\omega}}{\Gamma({q}_+)\Gamma({q}_-)} (z-1)^{-\frac{1}{2}-\nu-i\omega}  {}_2\tilde{F}_1\big(\tfrac{1}{2}+iq, \tfrac{1}{2}-iq, \tfrac{1}{2}-\nu-i\omega; \tfrac{1-z}{2}\big) \ .
\ee
Note that in addition to the branch point singularity at $z_0\equiv1$, $\sR(k;z)$ also has a branch point singularity at $z=-1$, with a branch cut along $(-\infty,-1)$. The new branch point and cut lie only on the first sheet.

We thus have
\begin{align}
    M_0\sF^{(0)} (k;z) & =\sF^{(0)} (k;z) -  \sR(k;z) \\
    & = \pi^{-\frac{1}{2}} \Gamma({q}_++\tfrac{1}{2})\Gamma({q}_-+\tfrac{1}{2})\, {}_2\tilde{F}_1\big(2{q}_+, 2{q}_-, \tfrac{3}{2}+\nu+i\omega; \tfrac{1+z}{2}\big) \nonumber \\
    & 
     -  i \frac{(2 \pi)^{3 \ov 2} 2^{-\nu-i\omega}}{\Gamma({q}_+)\Gamma({q}_-)}  (z-1)^{-\frac{1}{2}-\nu-i\omega}  {}_2\tilde{F}_1\big(\tfrac{1}{2}+iq, \tfrac{1}{2}-iq, \tfrac{1}{2}-\nu-i\omega; \tfrac{1-z}{2}\big) \, . 
     \label{btzD}
\end{align}
It can be checked that the singular structures at $z =1$ and $z=-1$ agree with~\eqref{1sing} and~\eqref{2sing}, respectively.

For $d \geq 3$, it appears not to be possible to obtain $\sF (k';z)$ in a closed form. Here we consider the model~\eqref{model} to gain some insight. 
The model is special in that the quasinormal mode spectrum $\{\fw_n, - \fw_n^*\}$ with (using~\eqref{abws} and~\eqref{eyb})
\be\label{qnm00}
\fw_n = \fa n + \fb , \quad n=0, 1, \cdots , \quad {\pi \ov \fa} =\rz_s = |\rz_s| e^{i \th_s} = {\tilde \b \ov 4} + i { \pi \ov 2}, 
\ee
is {\it evenly spaced at all frequencies}, which is not the case for general AdS black holes~\cite{FesLiu08}~(except for BTZ and AdS$_2$). We will see that while it still appears not possible to obtain a closed expression for  $\sF (k';z)$, it is nevertheless possible to derive an explicit relation to express $\sF (k';z)$ on higher sheets in terms of that on the physical sheet due to the even-spaced spectrum structure. 

We are interested in understanding the behavior of $\sF (k';z)$ on the first sheet. 
For this purpose, we consider a real $x < -1$ and consider the analytic continuation of $\sF (k';z)$
under the variation $\vp$ for  $z =x e^{i \vp}$. 
The physical sheet ($0$-th sheet) corresponds to $\vp \in (-\pi, \pi)$, with $\vp = - \pi + \ep$ and $\vp = \pi - \ep$ corresponding to the upper and lower edges of the real axis $z > 1$.  
The first sheet corresponds to $\vp \in (\pi, 3 \pi)$, and so on.

For $|z| > 1$, from~\eqref{sfkz1}, we can write $\sF (k';z)$ as 
\be 
 {i \ov \tilde \ff_{-k'}  }  \sF (k';z) = \sQ_R (z) + \sQ_L (z) ,
\ee
where $\sQ_R$ and $\sQ_L$ denote the contributions from the two pole lines $\{\fw_n\}$ and $\{-\fw_n^*\}$, respectively, 
\bln
 \sQ_R (z) &=  \sum_{n=0}^\infty  (-z)^{-i (\fw_n + \om')} \Ga (i (\fw_n + \om')) R_n ,\\
 \sQ_L (z) &=  \sum_{n=0}^\infty  (-z)^{-i (-\fw_n^*+ \om')} \Ga (i (-\fw_n^* + \om')) (-R_n^*) \ .
\end{align} 
We will analytically continue the above expressions in $z$ to upper half plane from below the positive real $z$-axis. 

For this purpose, note 
\bega\label{erwo}
 e^{-2\pi/\fa}z=\ze_s x e^{i (\vp -\pi)} , \quad
 e^{2\pi/\fa^*}z=\ze_s^{-1} x e^{i (\vp-\pi)}, \\
\le(-z e^{-{2 \pi \ov \fa}}\ri)^{-i (\fw_n + \om')} = \le(-z e^{-{2 \pi \ov \fa}}\ri)^{- i (\fa n + \fb + \om')} 
=X^{-1} (-\omega') \le(-z \ri)^{-i (\fw_n + \om')} , \\
\le(-z e^{{2 \pi \ov \fa^*}}\ri)^{-i (-\fw_n^* + \om')} = \le(-z e^{{2 \pi \ov \fa^*}} \ri)^{-i (-\fa^*n - \fb^* + \om')} =Y^{-1} (-\omega')
\le(-z \ri)^{-i (-\fw_n^* + \om')},
\end{gather} 
where $X(\om)$ and $Y(\om)$ were introduced earlier in~\eqref{main1} and~\eqref{main3}, which we copy here for convenience
\be 
X(\omega')  = e^{-2\pi i(-\omega' + \fb)/\fa}, \quad Y (\om') =e^{-2\pi i(\omega' + \fb^*)/\fa^*},
\quad X (\om') Y (\om') = e^{-2 \pi i (\nu +1 - i \om')}
 \ .
\ee

We thus find that 
\begin{equation}\label{eq:quasi}
\sQ_R(z)=X (-\omega')\,\sQ_R \le(e^{-{2 \pi \ov \fa}} z \ri),\qquad \sQ_L(z) =Y(-\omega')\,\sQ_L\big(e^{{2 \pi \ov \fa^*}} z \big) \ .
\end{equation}
It  then follows that (suppressing $k'$ and $-\om'$ dependence in $\sF$ and $X, Y$) 
\bega
 {i  X \ov \tilde \ff_{-k'}  }  \sF \le(e^{-{2 \pi \ov \fa}} z \ri) = X \sQ_R  \le(e^{-{2 \pi \ov \fa}} z \ri)  + X \sQ_L  \le(e^{-{2 \pi \ov \fa}} z \ri) 
= \sQ_R(z) + X Y \sQ_L  \le(e^{{2 \pi \ov \fa^*}}  e^{-{2 \pi \ov \fa}} z \ri)  \\
=  \sQ_R(z) +  X Y \sQ_L  \le(e^{- 2 \pi i} z \ri) ,\\
  {i  Y \ov \tilde \ff_{-k'}  }  \sF \le(e^{{2 \pi \ov \fa^*}} z \ri) = Y \sQ_R  \le(e^{{2 \pi \ov \fa^*}} z \ri)  + Y \sQ_L  \le(e^{{2 \pi \ov \fa^*}} z \ri) 
= X Y \sQ_R  \le(e^{-{2 \pi \ov \fa}} e^{{2 \pi \ov \fa^*}}   z \ri)  + \sQ_L (z)   \\
=  \sQ_L (z) +  X Y \sQ_R  \le(e^{- 2 \pi i} z \ri) ,
\end{gather} 
where we have used that $e^{{2 \pi \ov \fa^*}}  e^{-{2 \pi \ov \fa}} = e^{- 2 \pi i}$. 
Adding the above equations together, we obtain
\be \label{keyI}
\sF (k';z) = X(-\om')  \sF \le(k'; e^{-{2 \pi \ov \fa}} z \ri)  + Y (-\om') \sF \le(k'; e^{{2 \pi \ov \fa^*}} z \ri) - X (-\om') Y (-\om') \sF  \le(k'; e^{- 2 \pi i} z \ri) \ .
\ee
Taking $\vp \in (\pi, 2 \pi)$, the left hand side is evaluated on the first sheet, i.e., $M_0 \sF^{(0)}$, while  from~\eqref{erwo} the right hand side is evaluated on the physical sheet. 

From the singular behavior~\eqref{12K} of $\sF (k';z)$ on the physical sheet, from~\eqref{keyI} we immediately deduce that on the first sheet 
$\sF$ has singularities at 
\be
z_+ =  e^{2 \pi \ov \fa} = e^{2 \rz_s} = - \ze_s^{-1} , \quad
z_- =  e^{- {2 \pi \ov \fa^*}} = e^{-2 \rz_s^*} = - \ze_s, \quad z_0 = 1 ,
\ee
with prefactors given respectively by $X(-\om')$, $Y (-\om')$, and $- X (-\om') Y (-\om') $. Comparing with~\eqref{1sing} and~\eqref{newSi}, we see the locations of the singularities agree precisely with the earlier discussion. This is not surprising; the locations of the singularities are determined by the large frequency behavior, which is captured by the model~\eqref{model}. Comparing the corresponding prefactors
with~\eqref{c+},\eqref{c-} and~\eqref{c1} (for $\ga =0$), we find that the prefactor for $z_+$ and $z_0$ agree while that for $z_-$ differs by a factor of $4$(!). Again this should be related to the intricacy associated with the $z_-$ singularity. 

The quasinormal spectrum of BTZ also satisfies~\eqref{qnm00} with $\tilde \b =0$ and $\fb =q - i (\nu +1)$, for which
\be \label{xyd}
X (\om) = - e^{- \pi i \nu} e^{\pi (q  -\om )}, \quad Y(\om) = - e^{- \pi i \nu}  e^{-\pi (q + \om)}  , 
\ee
and thus~\eqref{keyI} applies to BTZ as well, as can be checked explicitly using~\eqref{btzD}. 
Note that 
\be
X(-\om')+Y(-\om')=e^{-2\pi i q'_+}+e^{-2\pi i q'_-}
\ee
is the coefficient $C$ of the BTZ singularity at $z=-1$ found in~\eqref{2sing2}. 

From~\eqref{nab0} and~\eqref{kjs}, we can also express correlation functions $G_+ (x,k';s)$ on the first sheet in terms of that on the physical sheet. More explicitly, from~\eqref{keyI}, we have
\bln
G_+^{(1)} (x,k';s) & =  e^{- i k' \cdot x} \le[ X(-\om')  \sF \le(k';e^{-{2 \pi \ov \fa}} z \ri)  + Y (-\om')  \sF \le(k';e^{{2 \pi \ov \fa^*}} z \ri) \ri. \\
&  \quad \le. - X (-\om') Y (-\om') \sF  \le(k'; e^{- 2 \pi i} z \ri) \ri] G_- (k')  \nonumber \\
\label{fsgG}
& =  e^{-2\pi i \fb/\fa} G_+ \le(t -{2 \pi \ov \fa},k'; s \ri)  +  e^{- 2\pi i \fb^*/\fa^*}  G_+ \le(t + {2 \pi \ov \fa^*},k'; s \ri) \\
& \quad -  e^{-2 \pi i \nu} G_+ \le(t - 2 \pi i,k'; s \ri)    \ . \nonumber 
\end{align}

In particular, taking $s=0$, Fourier transforming in $k'$, and using $G_+(t-i\pi,x')=G_{12}(x,x')$, we find
\be
G_+^{(1)} (x, x') = e^{-2\pi i \fb/\fa}\, G_{12}\big(t-\tfrac{\tilde\b}{2},x'\big) + e^{-2\pi i \fb^*/\fa^*}\, G_{12}\big(t+\tfrac{\tilde\b}{2},x'\big) - e^{-2 \pi i \nu}\, G_- (x,x') \ .
\ee
The first two terms are two-sided correlators translated in real time by $\mp\tilde\b/2$, and are regular for real $t$. For $x_i=x_i'$, $G_+^{(1)}$ is singular at $t=t'$, from the last term, and at
\be
t = t' + \frac{2 \pi}{\fa} = t' + \frac{\tilde \b}{2} + i\pi, \qquad t = t' - \frac{2 \pi}{\fa^*} = t' - \frac{\tilde \b}{2} + i\pi ,
\ee
where the translated two-sided correlators reach the light-cone singularity at the edge of their strip of analyticity. Note these singularities are distinct from those at $z_\pm$ discussed earlier: those are images of the singularity of $\sF$ at $z=1$, while these are images of the light-cone singularity of $G_+$; only the complex translations in~\eqref{keyI} are common to both.

The story is a bit different for BTZ as $\fb$ is $q$-dependent, for which~\eqref{fsgG} becomes
\bln
G_+^{(1)} (x,k';s) & = - e^{- i \pi \nu}  G_+ \le(t -i \pi, \chi - i \pi ; k'; s \ri) - e^{- i \pi \nu}  G_+ \le(t - i \pi, \chi + i \pi ; k'; s \ri) \\
& \quad -  e^{-2 \pi i \nu} G_+ \le(t - 2 \pi i, \chi; k'; s \ri)    \ . \nonumber
\end{align}
Setting $s=0$ and Fourier transforming $k'$ to $x'$ leads to
\be
G_+^{(1)} (x,x') = - e^{- i \pi \nu} \le[G_{12} \le(\de t, \de \chi - i \pi + i0 \ri) + G_{12} \le(\de t , \de \chi + i \pi - i0 \ri) \ri] - e^{-2 \pi i \nu} G_- \le(x-x' \ri) ,
\ee
where $\de t = t-t'$ and $\de \chi = \chi - \chi'$. Since $G_{12}(t,\chi)$ is analytic in the strip $|\Im\chi|<\pi$, the first two terms are its limits from inside the strip, and $G_{12}(t,\chi\mp i\pi)\propto\big[-\sinh\frac{\chi-t}{2}\,\sinh\frac{\chi+t}{2}\big]^{-\Delta}$, with $\Delta=1+\nu$, has the form of the one-sided correlator. We thus find that $G_+^{(1)} (x,x')$ is singular on the light cone $\de \chi=\pm \de t$. In contrast to $d\geq3$, where the images sit at the complex times $t'\pm\frac{\tilde\b}{2}+i\pi$, for BTZ the imaginary shift of $\chi$ compensates that of $t$, and the images lie on the real light cone.

\section{Evolution of boundary operators under half-sided translations} \label{sec:GenB}

    We now discuss more explicitly  the evolution~\eqref{iso} of a single-trace operator $\sO^{(R)}(x)$ under half-sided modular translations for holographic systems. Although the flow is non-local for general spacetimes, as anticipated in Sec.~\ref{sec:bulk},  the support of $\sO^{(R)}(x;s)$ separates into a ``wavefront'' with universal features, and a lagging ``tail'' or ``wake'' behind it. In particular, we will see that the tail can be characterized by the quasinormal modes. This elaborates on and generalizes the picture of~\cite{LeuLiu22} obtained for the BTZ black hole. We start by giving explicit expressions for the evolution kernels $K^{RR}$ and $K^{RL}$ for various $s$, along with certain sum rules for quasinormal modes.  We then consider the infinitesimal action induced by the flow. This can be used to work out the commutator $[\mathcal{G}_+, \mathcal{G}_-]$ of~\eqref{jenO}. Finally, we consider finite $s$ evolution in the regimes $s< e^{-t}$ and $s>e^{-t}$.

\subsection{More on evolution kernels and sum rules on quasinormal modes}

For $s< e^{-t}$ (i.e. $z < 1$), from~\eqref{gsa1}--\eqref{gsa2},~\eqref{sfkz} and that $\sF (k';z)$ is analytic for $z < 1$, we conclude that
\begin{alignat}{2}
    K^{RL} (x, k';s) &= 0 \,, \qquad && s < e^{-t} \,, \label{00krl} \\
    K^{RR} (x, k'; s) &= e^{i k' \cdot x}  \sum_{n=0}^\infty {z^n \ov n!} {\tilde \ff_{k'} \ov \tilde \ff (\om'+in, q_i')} \,, \qquad && z = s e^t \,, \quad |z| < 1 \, .  \label{00krr} 
\end{alignat}
From~\eqref{sfkz1}, we have for $s > e^{-t}$
\begin{align}
    K^{RL}(x,k';s) &= - \pi e^{- i k' \cdot x} {\tilde \ff_{-k'} \ov \sinh \pi \om'} 
    \sum_{\mathfrak{w}_s} \frac{(s e^t)^{-i(\omega'+\mathfrak{w}_s)}}{\Gamma(1-i(\omega'+\mathfrak{w}_s))} R_s (-q'_i) \,, \label{krlB} \\
    K^{RR}(x,k';s) &= - i\, e^{i k' \cdot x}
    {\tilde \ff_{k'} \ov \sinh \pi \om'}  \sum_{\mathfrak{w}_s} (s e^t)^{-i(\mathfrak{w}_s- \omega')} \Gamma(i(\mathfrak{w}_s- \omega')) \sinh(\pi\mathfrak{w}_s) R_s (q'_i)  \,, \label{krrB}
\end{align}
With $K^{RL}$ becoming nonzero, now $U^\da (s) \sO^{(R)} (x) U(s)$ develops support in CFT$_L$ for $s > e^{-t}$. 

Using~\eqref{12K} and~\eqref{gsa1}--\eqref{gsa2}, we also find the behavior of $K^{RR} (x, k'; s)$ and $K^{RL} (x, k'; s)$
for $s e^t \to 1_-$ 
 \begin{align}\label{krrSi}
    K^{RR} (x, k'; s) & =e^{i k' \cdot x} \frac{\sqrt{2\pi}  }{2^{\nu +1} \Gamma(1+\nu)  }   \tilde \ff_{k'}   \Ga (\nu+\ha-i \om')  \le(1- se^t \ri)^{-\ha -\nu + i \om'} \,  , 
    \end{align}
    and $s e^t \to 1_+$, 
    \begin{align}
    K^{RL} (x, k'; s) &=  - i e^{- i k' \cdot x} \frac{\sqrt{2\pi^3}   }{2^{1+\nu} \Gamma(1+\nu)  }  {\tilde \ff_{-k'}   \ov \sinh \pi \om'}  {1 \ov  \Ga (\frac{1}{2} - \nu- i \om')} \le(se^t - 1\ri)^{-\frac{1}{2} -\nu - i \om'} \,, \label{gsa3} \\
    K^{RR} (x, k'; s) &= -i e^{i k' \cdot x} \frac{\sqrt{2\pi}  \cos \pi\nu  }{2^{1+\nu} \Gamma(1+\nu)}  
    {\tilde \ff_{k'}  \ov  \sinh \pi \om' }  \Ga (\tfrac{1}{2} + \nu-i \om')  \le(se^t - 1\ri)^{-\frac{1}{2} -\nu + i \om'}  \ . \label{gsa4} 
\end{align} 
Equation~\eqref{krrSi} can be understood by using the asymptotic behavior~\eqref{ffas} of $\ff_k$ in~\eqref{00krr}. 
Comparing~\eqref{gsa3}--\eqref{gsa4} with~\eqref{krlB}--\eqref{krrB}, we deduce that the asymptotic behavior of the quasinormal modes and the residues $R_s (q_i)$ should satisfy the following sum rules for $se^t \to 1_+$:
\begin{align}
    &\sum_{\mathfrak{w}_s} \frac{(s e^t)^{-i \mathfrak{w}_s}}{\Gamma(1-i(\omega'+\mathfrak{w}_s))} R_s (-q_i) \nonumber \\
    &\hspace{5mm} \approx  \frac{i \sqrt{2\pi}   }{2^{\nu+1} \Gamma(1+\nu) } { (se^t)^{-\frac{1}{2} -\nu} \ov  \Ga (\frac{1}{2} - \nu- i \om')} \le(1 - (se^t)^{-1} \ri)^{-\frac{1}{2} -\nu - i \om'} \,, \label{gsa5} \\
    &\sum_{\mathfrak{w}_s} (s e^t)^{-i \mathfrak{w}_s}  \Gamma(i(\mathfrak{w}_s- \omega')) \sinh(\pi\mathfrak{w}_s)
    R_s (q_i) \nonumber \\
    &\hspace{5mm} \approx \frac{\sqrt{2\pi}  \cos \pi \nu}{2^{\nu+1} \Gamma(1+\nu)} (se^t)^{-\frac{1}{2} -\nu} \Ga (\ha + \nu-i \om')  \le(1 - (se^t)^{-1}\ri)^{-\frac{1}{2} -\nu + i \om'}  \ . \label{gsa6}
\end{align}
In~\eqref{gsa5}--\eqref{gsa6}, $\approx$ means that the leading asymptotic behavior of the quasinormal modes $\fw_s$ should be used.    
Note that the right hand sides of~\eqref{gsa5} and~\eqref{gsa6} do not depend on spatial momentum. For $d \geq 3$ Schwarzschild black holes/branes, $\fw_s$ are independent of $q$ at the leading order in large overtone. In such cases, the residue $R_s(q)$ must be independent of spatial momentum at large overtone.

\subsection{Infinitesimal evolution of a local boundary operator}

To understand how $\sO^{(R)} (x)$ evolves under half-sided modular translations, we first consider the infinitesimal transformations, i.e., the action generated by the operators $\sG_\pm$ on $\sO^{(R)}$. Again for definiteness, we will focus on the actions of $\sG_-$, with a parallel story for $\sG_+$.

From~\eqref{iso}, we have 
\begin{align}
    \mathcal{L}^n_- \mathcal{O}^{(R)}(x) & \equiv \overbrace{[i \sG_-, \cdots, [i \sG_-}^n, \sO^{(R)} (x)] \cdots ] \\
    &=  \sum_{k'}  \p_s^n K^{R\beta}(x,k';s) \big|_{s=0} \, \mathcal{O}^{(\beta)}(k') \ . \label{gasn}
\end{align}
From~\eqref{00krl}--\eqref{00krr} we thus find that 
\begin{align}
    \mathcal{L}^n_- \mathcal{O}^{(R)}(x) &=  \sum_{k'}\sK_-^{(n)} (x, k') \, \mathcal{O}^{(R)}(k') \,, \qquad
    \sK_-^{(n)} (x, k') := e^{i k' \cdot x} e^{nt}  {\tilde \ff(\omega',q'_i) \ov \tilde \ff (\om'+in, q'_i)} \ . \label{bsq} 
\end{align} 
We can also consider different coordinate- and momentum-space variants
of~\eqref{gasn}. For example, Fourier transforming~\eqref{bsq} in $x$ gives
\bega
    \mathcal{L}^n_- \sO^{(R)}(\om,q_i) = {\tilde \ff(\om-in,q_i)\,\ov \tilde \ff(\om,q_i)} \sO^{(R)}(\om-in,q_i) \,, \label{g-ac}
\end{gather}
where we have used the formal identity
\be\label{hma}
    I(\lambda) \equiv \int_{\mathbb R} \mathrm{d}t\, e^{i(\lambda-in)t} = 2\pi \de(\lambda-in) \ .
\ee
The right-hand side of~\eqref{hma} is understood as an evaluation functional on analytic test functions, rather than as an ordinary delta distribution on the real $\lambda$-axis. Specifically, for a test function $f(\lambda)$ analytic in a neighborhood of the closed strip $0\leq\Im \lambda \leq n$, with sufficient decay as $|\mathrm{Re}\, \lambda|\to\infty$ to justify contour deformation, the prescription is
\be
    \int_{\mathbb R}\frac{\mathrm{d}\lambda}{2\pi}\, f(\lambda) I(\lambda)=f(in) \ .
\ee

    More explicitly, consider a momentum-space smearing function $\varphi_k$ analytic in $\mathrm{Im}\,\omega \in [\omega_-,\omega_+]$ with $\omega_-\leq 0\leq\omega_+$, and decaying sufficiently fast for $|\mathrm{Re}\,\omega|\to\infty$. We then have
    \begin{align}\label{l-a1}
        \mathcal{L}_-^n \Big( \sum_k \varphi_k \mathcal{O}_k^{(R)} \Big) &= \sum_k \varphi^{(n)}_k \mathcal{O}^{(R)}_k \,, \qquad 0 \leq n \leq \omega_+ \\
        \varphi^{(n)}(\omega,q_i) & 
        = \varphi(\omega+in,q_i) \frac{\tilde{\mathfrak{f}}(\omega,q_i)}{\tilde{\mathfrak{f}}(\omega+in,q_i)}  \ . \label{eq:Gmn-OR-smeared}
    \end{align} 
    We see that the infinitesimal action shifts the smearing function upwards by $n$ Matsubara frequencies, and multiplies it by a shifted ratio of reduced Jost functions. The new smearing function $\varphi^{(n)}_k$ has a modified region of analyticity, but is well-defined for any $n\geq 0$ if the original smearing function $\varphi_k$ is analytic in the upper half $\omega$-plane.

It is also instructive to consider the following mixed coordinate-momentum space description,
\begin{align}
    \mathcal{L}_-^n \sO^{(R)} (t, q_i) &= \int \mathrm{d}t'\, \sK^{(n)}_- (t, t'; q_i) \, \sO^{(R)} (t',q_i) \,, \\
    \sK^{(n)}_- (t, t'; q_i) & \equiv e^{nt} \sum_{\om'}e^{- i \om' (t-t') }   {\tilde \ff (\om', q_i) \ov \tilde \ff (\om'+in, q_i)} \,, \label{eunb}
\end{align}
where the kernel $\sK^{(n)}_- (t, t'; q_i)$ gives the support of actions of $\sG_-$ on $\sO^{(R)} (t, q_i)$ in terms of coordinate time operators $\sO^{(R)} (t', q_i)$.
 
Consider~\eqref{eunb} with $n=1$. The integral over $\om'$ does not converge due to the first two terms in~\eqref{lwb}, and thus it should be understood as a distribution. 
We can isolate the contribution of the first two terms by writing  
\be
    \frac{\tilde{\mathfrak{f}}(\omega',q_i)}{\tilde{\mathfrak{f}}(\omega'+i,q_i)}  = -i\omega' + (\nu+\tfrac{1}{2})  + \mathcal{T}(\om', q_i) \ . \label{eq:ft-shift-ratio-expansion}
\ee
The integral over $\mathcal{T}(\om', q)$ is convergent and can be evaluated by contour integration. Since the left-hand side of \eqref{eq:ft-shift-ratio-expansion} only has singularities at poles in the lower-half complex $\om'$-plane~(at $\om' = -i + \fw_s$), we find that 
\begin{align}
    \int \frac{\mathrm{d}\omega'}{2\pi}\, e^{-i\omega' (t-t')} \mathcal{T}(\om', q_i) &= \th (t-t') \, \tilde{\mathcal{T}} (t-t'; q_i) \,, \\
    \tilde{\mathcal{T}} (t-t'; q_i) &= - i e^{- (t-t')} \sum_{\fw_s} e^{- i \fw_s (t-t')} R_s (q_i) \, \tilde \ff(\fw_s -i; q_i) \,, \label{usg}
\end{align}
where we again assume the case of simple zeroes, and $R_s(q_i)$ denotes the residue of $1/\tilde \ff (\omega',q_i)$ at $\om' = \fw_s$. We then obtain 
\be 
    \sK_-^{(1)}(t,t'; q_i) = e^t \delta(t-t') \Big(\partial_{t'} + (\tfrac{1}{2}+\nu)\Big) +   \th (t-t') e^t \, \tilde{\mathcal{T}} (t-t'; q_i)  \ . \label{eq:general-KiGm-ttp-explicit}
\ee

Consider the first term in~\eqref{eq:general-KiGm-ttp-explicit}, which is a local contribution involving $\delta(t-t')$ and its derivative. This term is universal, independent of any features of the bulk spacetime or $q_i$. Its structure can be seen more transparently by introducing the coordinate $U = - e^{-t}<0$, in terms of which\footnote{The coordinate $U$ in fact corresponds to the boundary limit of the bulk Kruskal coordinate. Here $\sO^{(R)}(U,q_i)$ merely denotes $\sO^{(R)}(t,q_i)$ at $t=-\log(-U)$, as opposed to being a conformal transformation of the field.}, 
\begin{align}
    [i \sG_-, \sO^{(R)} (U, q_i)]_{\rm loc} &= (\p_U- \tfrac{\nu+1/2}{U}) \sO^{(R)} (U, q_i) \\
    &= U^{\frac{1}{2}+\nu} \p_U \big(U^{-(\frac{1}{2}+\nu)} \sO^{(R)} (U, q_i) \big) \ . \label{lsn}
\end{align}

The second term in~\eqref{eq:general-KiGm-ttp-explicit} is non-local in time, but supported only for $t' < t$, i.e., it generates a ``tail'' behind the original operator. 
From~\eqref{usg}, this non-local term is exponentially suppressed in $t-t'$ with the suppression exponents given by the quasinormal frequencies.

For $\mathrm{AdS}_2$, the tail is completely absent, and $\mathcal{G}_-$ generates a local evolution of boundary operators. Making a conformal transformation to $U=-e^{-t}$, $\tilde{\mathcal{O}}^{(R)}(U) \equiv (\frac{\mathrm{d}U}{\mathrm{d}t})^{-\Delta} \mathcal{O}^{(R)}(t)$ for $\Delta=\frac{1}{2}+\nu$, we see that $\mathcal{G}_-$ is just a $U$-translation
    \begin{align}
        [i \sG_-, \tilde{\mathcal{O}}^{(R)} (U)]_{\mathrm{AdS}_2} &= \partial_U \tilde{\mathcal{O}}^{(R)} (U) \,. \label{eq:iGm-action-position-AdS2}
    \end{align}
    
    The local term~\eqref{lsn} admits a similar interpretation for $d>1$. Although the reparameterization to $U=-e^{-t}$ is no longer conformal, we can consider the dimensionally reduced theory by integrating over the boundary spatial  manifold. An operator $\mathcal{O}^{(R)}(t,x_i)$ of conformal dimension $\Delta=\frac{d}{2}+\nu$ gets mapped to $\bar{\mathcal{O}}^{(R)}(t)$, whose short-time behavior is that of a 1D operator of effective dimension $\Delta_{\mathrm{eff}} = \Delta - \frac{d-1}{2} = \frac{1}{2}+\nu$, which is the exponent in \eqref{lsn}.\footnote{The reduced two-point function behaves as $|t|^{-2\Delta_{\rm eff}}$ as $t\to 0$.} Applying the corresponding effective conformal transformation from $t$ to $U$ brings the local term~\eqref{lsn} to the form~\eqref{eq:iGm-action-position-AdS2}. 
    
\begin{figure}[h!]
    \centering
    \includegraphics[width=0.95\linewidth]{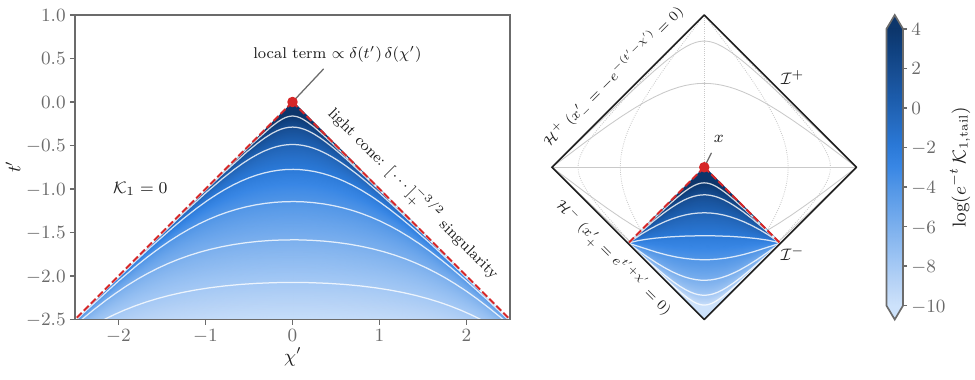}
    \caption{Contour plots for the position-space BTZ infinitesimal evolution kernel $\mathcal{K}_1(x,x')$, with $\Delta=2.5$ and $t=\chi=0$, in Rindler coordinates $(t',\chi')$ (left) and on a Penrose diagram (right). The Penrose diagram uses null coordinates $(u,v) = (\arctan x_-, \arctan x_+)$, where $(x_-,x_+) = (-e^{-t+\chi},e^{t+\chi})$.}
    \label{fig:BTZ-infinitesimal-kernel-tchi-plot}
\end{figure}

For BTZ, it is possible to write an explicit expression for $\tilde{\mathcal{T}} (t-t'; q)$ 
\begin{align}
    \tilde{\mathcal{T}}(t-t';q) &= \tfrac{1+4q^2}{8} (e^{-(t-t')})^{\frac{1}{2}+\nu} {}_2F_1\big(\tfrac{3}{2}+iq, \tfrac{3}{2}-iq, 2; -\sinh^2(\tfrac{t-t'}{2})\big) \,.
\end{align}
In particular, Fourier transforming $q$ to spatial coordinate space reveals that the tail is supported only within the past light cone of $\sO^{(R)} (t,\chi)$ (see Fig.~\ref{fig:BTZ-infinitesimal-kernel-tchi-plot}) 
\begin{align}
    \mathcal{K}_1(t,\chi;t',\chi') &= e^t \Big( \delta(t-t')\delta(\chi-\chi') \big(\partial_{t'} + (\tfrac{1}{2}+\nu)\big) \label{eq:BTZ-KiGm-xxp-sleq0-full} \\
    &\hspace{10mm} + \theta(\delta t-\delta\chi)\theta(\delta t+\delta\chi) \frac{(e^{-\delta t})^{2+\nu}}{\pi} \Big[(1-e^{-\delta t+\delta\chi})(1-e^{-\delta t-\delta\chi})\Big]_+^{-3/2} \Big) \,,\nonumber
\end{align}
where $(\delta t,\delta\chi) = (t-t',\chi-\chi')$. Here $[ \cdots ]_+^{-3/2}$ denotes the plus distribution\footnote{The distribution $[y]_+^{-3/2}$ is defined through its action on test functions,
\begin{align}
    \int_{-\infty}^{\infty} \mathrm{d}y\, \varphi(y) [y]_+^{-3/2} &= \int_0^{\infty} \mathrm{d}y\, y^{-3/2} (\varphi(y) - \varphi(0)) \,.
\end{align}}, taken as a distribution in $\delta\chi$ at fixed $\delta t>0$. It vanishes outside the past light cone of $(t,\chi)$ and is regular in the interior of the past light cone (whereby the distribution reduces to a regular function, $[\cdots ]_+^{-3/2} = [\cdots ]^{-3/2}$). 

We can similarly examine $\sK_-^{(n)}$ in~\eqref{eunb} with $n \geq 2$, which in principle should also be obtainable by iterating $\sK_-^{(1)}$.  While $\sK_-^{(n)}$ should naturally include local terms generated solely by iterating the local term in~\eqref{eq:general-KiGm-ttp-explicit}, it contains  (for $d \geq 2$) additional local terms involving $\de (t-t')$ and its derivatives.\footnote{More explicitly, after subtracting local terms generated solely by iterating the local term in~\eqref{eq:general-KiGm-ttp-explicit}, the integrand on the right hand side of~\eqref{eunb} contains a polynomial in $\om$ with the leading power given by $\om^{n-2}$.} These extra terms can be interpreted as arising from the nontrivial interplay between the local and nonlocal terms in~\eqref{eq:general-KiGm-ttp-explicit}. 

For BTZ, we note that $\mathcal{K}^{(2)}_-$ is exactly local even though $\mathcal{K}_-^{(1)}$ is not:
    \begin{align}
        \mathcal{K}^{(2)}(x,k') &= e^{ik'\cdot x} e^{2t} 4\bar{q}_+' \bar{q}_-' = e^{ik'\cdot x} e^{2t} \Big[(\Delta-i\omega')^2 + q^{\prime 2}\Big] \,, \\
        \mathcal{K}^{(2)}(t,\chi; t',\chi') &= e^{2t} \delta(t-t')\delta(\chi-\chi') (\Delta + \partial_{t'}+\partial_{\chi'})(\Delta+\partial_{t'}-\partial_{\chi'}) \,.
    \end{align}
    That is, the action of $i\mathcal{G}_-$ can be written as a square root of a second-order differential operator. 
    
We can also consider the correlation function under the action of $\sL_-$,
\begin{align}
    \vev{\sL^n_- \sO^{(R)} (x) \sO^{(R)}_{k'}} 
    &= \sum_{k''} \sK^{(n)}_-(x, k'') \langle \sO^{(R)}_{k''} \sO^{(R)}_{k'} \rangle = \sum_{k''} \sK_-^{(n)} (x, k'') G_+ (k'') \de_{k'' + k', 0}  \\
    &= e^{-i k' \cdot x} e^{nt}  {\tilde \ff_{-k'} \ov \tilde \ff (-\om'+in, -q_i')} G_+ (-k') \nonumber \\
    &= {1 \ov \pi} e^{-i k' \cdot x} e^{nt} e^{-\pi \om'}  {1\ov \tilde \ff (-\om'+in, -q_i') \tilde \ff_{k'}} \,.
\end{align}
Fourier transforming in $t$ we obtain  
\begin{align}
    \langle \sL^n_- \sO^{(R)} (k) \sO^{(R)} (k') \rangle
    &= \sL_-^n G_+ (k) \, 2\pi \delta(\omega'+\omega-in) \delta_{q_i, -q_i'} \\
    \sL_-^n G_+ (k)  & \equiv  \frac{e^{\pi (\om - in)}}{\pi}  \frac{1}{\tilde \ff_k \tilde \ff (-\om + i n, -q_i)} \,,
\end{align}
where we have used~\eqref{hma}. Its use  is justified as $e^{-\pi \om'}  {1\ov \tilde \ff (-\om'+in, -q_i') \tilde \ff_{k'}} $ is analytic in the strip $\Im \om' \in [0, n]$.  It is instructive to compare $\sL_-^n G_+(k) $ with $G_+ (k)$ \eqref{g+n}: we see the poles of $G_+(k)$ in the lower half complex $\om$-plane (QNMs) are untouched while those in the upper half complex $\om$-plane (anti-QNMs) are uniformly shifted upwards by Matsubara frequencies $i n$. This can be readily interpreted from the bulk setting. In the vicinity of the past horizon, the half-sided flow acts as $U\to U+s$. QNMs correspond to purely infalling modes $\sim V^{-i\omega}$ and are unaffected by the flow, while anti-QNMs correspond to purely outgoing modes $\sim (-U)^{i\omega}$, which undergo an affine translation. The aforementioned $\omega\to \omega+in$ shift is the boundary momentum-space avatar of this effect.

By using the expressions in Appendix~\ref{app:Uplus}, we can also work out the actions of $\sG_+$ and $U_+ (s) = e^{- i \sG_+ s}$. For example, 
\begin{align}
    \mathcal{L}^n_+ \mathcal{O}^{(R)}(\omega,q_i) &\equiv \overbrace{[i \sG_+, {\cdots} \ [i \sG_+}^n, \sO^{(R)} (x)] \cdots ] \\
    &= (-1)^n {\tilde \ff (- \om - i n, q)   \ov \tilde \ff (-\om, q)}  \sO^{(R)} (\om+ i n, q_i) \  . \label{g+ac}
\end{align}
The counterpart of~\eqref{l-a1}--\eqref{eq:Gmn-OR-smeared} for $\sG_+$ is 
\bega
   \mathcal{L}_+^n \Big( \sum_k \varphi_k \mathcal{O}_k^{(R)} \Big) = \sum_k  \tilde \varphi^{(n)}_k
   \mathcal{O}^{(R)}_k \,, \quad 0 \leq n \leq -\omega_- \, ,  \label{eq:Gpmn-OR-smeared} \\
    \tilde \varphi^{(n)}_k =  (-1)^n \varphi(\omega-in,-q_i)\, \frac{\tilde{\mathfrak{f}}(-\omega,q_i)}{\tilde{\mathfrak{f}}(-\omega+in,-q_i)}  \ .
\end{gather}

We note a curious fact involving mixed iterated actions of $\mathcal{L}_-^n$ and $\mathcal{L}_+^m$ on $\mathcal{O}_k^{(R)}$: they can be  ill-defined even for an entire smearing function $\varphi_k$. 
    To see this, recall \eqref{eq:Gmn-OR-smeared}:
    \begin{align}
        \mathcal{L}_- \Big[ \sum_k \varphi_k \mathcal{O}^{(R)}_k \Big] &= \sum_k \varphi^{(1)}_k \mathcal{O}^{(R)}_k \,,\quad 
        \varphi^{(1)}(\omega,q_i) = \varphi(\omega+i,q_i) \frac{\tilde{\mathfrak{f}}(\omega,q_i)}{\tilde{\mathfrak{f}}(\omega+i,q_i)} \,.
    \end{align} 
    Since $\varphi_k$ is $\omega$-entire, the new smearing function $\varphi^{(1)}_k$ is analytic in $\mathrm{Im}\,\omega \geq \mathrm{Im}\,\mathfrak{w}_0-1$, where $\mathfrak{w}_0$ is the QNM closest to the real axis. Now consider:
    \begin{align}
        \mathcal{L}_+^m \mathcal{L}_- \Big[ \sum_k \varphi_k \mathcal{O}^{(R)}_k \Big] &= \mathcal{L}_+^m \Big[ \sum_k \varphi_k^{(1)} \mathcal{O}^{(R)}_k \Big] \,.
    \end{align}
By \eqref{g+ac}, this will not be well-defined if $m > |\mathrm{Im}\,\mathfrak{w}_0| + 1$, since the Matsubara shifts induced by the $\mathcal{G}_+$'s will bring a quasinormal mode into the positive half-plane. For $\mathcal{L}_+\mathcal{L}_-$ and $\mathcal{L}_-\mathcal{L}_+$~(which we will need to compute the commutator), we run into no such issues.

\subsection{Algebra of half-sided translations and a hidden $\mathfrak{sl}(2, \RR)$}

We are now ready to find the commutator~\eqref{jenO} through the actions of $\sG_\pm$ on $\sO^{(R)}$. Alternatively, we can obtain the commutator by examining the actions of $\sG_\pm$ on the states in the GNS Hilbert space generated by single-trace operators $\sO^{(R)}$ and $\sO^{(L)}$.\footnote{From the discussion below~\eqref{g-ac}, $\sG_-$ does not act on generic normalizable states. Instead, its domain is restricted to states whose wave functions are analytic in the upper half complex $\om$-plane. Similarly, $\sG_+$ acts on states whose wave functions are analytic in the lower half-plane. Thus, states acted on by both $\sG_\pm$ must be analytic in the full complex $\om$-plane; nevertheless, these states form a dense subset of the GNS Hilbert space.}

From~\eqref{g-ac} and~\eqref{g+ac}, we have
\begin{align}
    [\sG_+, [\sG_-, \sO^{(R)} (\om, q_i)]] &= C (-\om, -q_i) \, \sO^{(R)} (\om, q_i) \,, \\
    [\sG_-, [\sG_+, \sO^{(R)} (\om, q_i)]] &= C (-\om - i, -q_i) \,  \mathcal{O}^{(R)}(\omega,q_i) \,,
\end{align}
where 
\begin{align}
    C(\om, q_i) &= \frac{e^{2i \gamma(\omega+i,q_i)}}{e^{2i \gamma(\omega,q_i)}} = {\tilde \ff (\om, q_i) \tilde \ff (-\om - i, -q_i) \ov \tilde \ff (-\om, -q_i)  \tilde \ff (\om+ i, q_i)} \,, \qquad (C (\om, q_i))^* &= C (\om^{\ast} -i, q^{\ast}_i) \ .
\end{align}
On left CFT operators $\mathcal{O}^{(L)}$, we find 
\begin{align}
    [\sG_+, [\sG_-, \sO^{(L)}_k]] &= C (-\om - i, -q_i)\,  \sO^{(L)}_k \,, \qquad  [\sG_-, [\sG_+, \sO^{(L)}_k]] = C (-\om, -q_i)\,  \sO^{(L)}_k \,.
\end{align}
Altogether, 
\begin{align}
    \big[ [\mathcal{G}_+, \mathcal{G}_-], \mathcal{O}^{(R)}_k \big] &= \Big[ e^{2i \gamma(\omega,q_i)} e^{-2i \gamma(\omega-i,q_i)} - e^{2i \gamma(\omega+i,q_i)} e^{-2i \gamma(\omega,q_i)} \Big] \mathcal{O}^{(R)}_k \,, \\
    \big[ [\mathcal{G}_+, \mathcal{G}_-], \mathcal{O}^{(L)}_k \big] &= \Big[ e^{2i \gamma(\omega+i,q_i)} e^{-2i \gamma(\omega,q_i)} - e^{2i \gamma(\omega,q_i)} e^{-2i \gamma(\omega-i,q_i)} \Big] \mathcal{O}^{(L)}_k \,.
\end{align}
In both cases, \color{black} we thus find the following.
\begin{prop}
    The commutator \eqref{jenO} of the half-sided Hamiltonians is given by:
    \begin{align} \label{eq:GpGm-commutator}
        [\sG_+, \sG_-] &= h (\hat H, \hat P_i) = C (\hat H, \hat P-i) - C (\hat H -i, \hat P_i) \\
        &= e^{2i \gamma(\hat{H}+i, \hat{P}_i)} e^{-2i \gamma(\hat{H},\hat{P}_i)} - e^{2i \gamma(\hat{H}, \hat{P}_i)} e^{-2i \gamma(\hat{H}-i,\hat{P}_i)}\\
        &= {\tilde \ff (\hat{H}, \hat{P}_i) \tilde \ff (-\hat{H} - i, -\hat{P}_i) \ov \tilde \ff (-\hat H, -\hat{P}_i)  \tilde \ff (\hat{H}+i, \hat{P}_i)} - {\tilde \ff (\hat{H}-i , \hat{P}_i) \tilde \ff (-\hat{H} , -\hat{P}_i) \ov \tilde \ff (-\hat{H} +i, -\hat{P}_i)  \tilde \ff (\hat{H}, \hat{P}_i)} \ .
    \end{align}
    \end{prop}
    Note that 
    \be \label{oddh}
        h^\da (\hat H, \hat P_i) = - h (\hat H, \hat P_i) = h (-\hat H, \hat P_i) \,, \qquad h(\hat{H}, \hat{P}_i) = h(\hat{H}, -\hat{P}_i) \ .
    \ee

Together, $\sG_\pm$ and $\hat H$ form an algebra with $\hat P_i$ being a central element 
\be\label{gpmA}
    [\sG_{\pm}, \hat H] = \pm i\sG_\pm \,, \qquad [\sG_+, \sG_-] = h (\hat H, \hat P_i)  \ . 
\ee
Since the function $h$ is constructed from the reduced Jost function $\tilde \ff$, which is in turn determined by the quasinormal mode spectrum of the single-trace operator $\sO$, the algebra thus depends on which GNS Hilbert space it acts upon.\footnote{At leading order in the large-$N$ limit, the total GNS Hilbert space factorizes into a tensor product of the spaces corresponding to individual single-trace operators.}

The function $C (\hat H, \hat P_i)$ from which $h$ is constructed in fact has a nice physical interpretation itself; it gives the Casimir of the algebra~\eqref{gpmA}. More explicitly, it can be readily checked that 
\be 
    \sC = \sG_+ \sG_- - C (\hat H, \hat P_i)
\ee
is a Casimir of the algebra~\eqref{gpmA}. That $\sC$ commutes with $\hat H$ follows from the first equation in~\eqref{gpmA}. 
Now consider 
\begin{alignat}{2}
    [\sC, \sG_+] &= [\sG_+ \sG_- , \sG_+] - [C (\hat H, \hat P_i), \sG_+] &&= - \sG_+ \big(h (\hat H, \hat P_i) - C (\hat H, \hat P_i)\big) - C (\hat H, \hat P_i)\, \sG_+ \nonumber \\
    &= \sG_+\, C (\hat H-i, \hat P_i) -  C (\hat H, \hat P_i)\, \sG_+ &&= 0 \,,
\end{alignat}
where in the last equality we have used~\eqref{comHg}. Similarly,  $\sC$ commutes with $\sG_-$.

From large-$\om$ behavior~\eqref{lwb} of the ratio of the reduced Jost functions, we find that in the large-$|\om|$ limit
\begin{align}
       h(-\om, -q_i) &= -2 i \om + O(\om^{-3}) \,,
\end{align}
where the $\om^0$ and $\om^{-2}$ terms vanish, since $h$ is an odd function in $\om$ by~\eqref{oddh}. Furthermore, the $\omega^{-1}$ term vanishes by the form of \eqref{lwb}. We thus find a universal $\mathfrak{sl}(2, \RR)$ algebra in the large (real) frequency limit 
\be 
    [\sG_\pm, \hat H] = \pm i \sG_\pm\,, \qquad [\sG_+, \sG_-] = 2 i \hat H \ .
\ee
For $\mathrm{AdS}_2$, where the half-sided evolutions are local, we expect the $\mathfrak{sl}(2,\RR)$ algebra to be exact. Indeed from~\eqref{ads2f}, we find exactly $h_{\mathrm{AdS}_2}(-\om) = -2 i \om$ for all $\om$. 

In~\cite{CheIvo23} it was argued from the bulk that the operator
\be 
    \tilde K \equiv \hat H - i \ep (\sG_+ + \sG_-) , \qquad \ep>0 \ \text{small},
\ee
has a spectrum given by the quasinormal-mode frequencies. It should be possible to verify this explicitly within our framework; we leave this for future work.

\subsection{Finite evolution} \label{sec:kernels-finite-evolution}

We will now consider the behavior of $\sO (x;s)$~\eqref{iso} for finite $s$.  

\subsubsection{Case 1: $s<e^{-t}$} \label{sec:fiZ} 

  Iterating~\eqref{lsn} leads to,  
\bln
    \Big[U^\da (s) \sO^{(R)} (U, q_i) U(s)\Big]_{\rm loc} 
    & = \sum_{n=0}^\infty {s^n \ov n!} U^{\frac{1}{2}+\nu} \Big[ \p_U^n U^{-(\frac{1}{2}+\nu)} \sO^{(R)} (U, q_i) \Big] \\
    & =\le(1 +{s \ov U} \ri)^{-\frac{1}{2}-\nu}  \sO^{(R)} (U +s, q_i)  \ .
    \label{00fn}
\end{align}
In terms of $t$, the above equation becomes 
\begin{align}
    &\Big[U^\da (s) \sO^{(R)} (t, q_i) U(s)\Big]_{\rm loc} = \lambda_s(t) \, \sO^{(R)} (t_s, q_i) \,, \label{fn2} \\
    &\hspace{5mm} t_s \equiv - \log(e^{-t}  - s) \,, \qquad \lambda_s(t) \equiv (1-s e^t)^{-\frac{1}{2}-\nu}  \ . \label{fn3}
\end{align}
The factor $\lambda_s(t)$ can also be seen from the earlier discussion in item~\ref{item:Sh} of Sec.~\ref{sec:bulk} (see also Fig.~\ref{fig:supo1}(a)) where the edge singularities~\eqref{chiS} of $\tilde \chi (e^t U- z) $ and $ \tilde \chi (e^{t_s} U)$ differ precisely by  $\tilde \chi (e^t U- z) = \lambda_s(t) \tilde \chi (e^{t_s} U)$.

Equation~\eqref{fn2} applies for $s < e^{-t}$.  As $s \to (e^{-t})_-$, we have $t_s \to +\infty$, and the prefactor $\lambda_s(t)$ diverges with a universal exponent.\footnote{Note as  $s \to -\infty$, $t_s \to -\infty$, with $\lam_s (t) \to 0$. That is, while it takes an infinite amount of $s$-evolution to reach the past time infinity, it takes a finite $s$-evolution to reach the future time infinity.}

The complete finite $s$-evolution kernel $K^{RR} (x,k';s)$ for $s < e^{-t}$ is given by the full sum~\eqref{00krr}. Its mixed coordinate-momentum space counterpart is given by 
\begin{align}
    K^{RR} (t, t'; q_i ; s) &=  \sum_{n=0}^\infty {(s e^t)^n \ov n!} \int \frac{\mathrm{d}\omega'}{2\pi}  e^{- i \om' (t-t') }  {\tilde \ff (\om' , q_i) \ov \tilde \ff (\om'+in, q_i)}  \ . \label{yeb1} 
\end{align}
While finite $s$ evolution is complicated, the ``wavefront'' and ``tail'' picture exhibited by~\eqref{eq:general-KiGm-ttp-explicit} still applies: for $s < e^{-t}$, the kernel $K^{RR} (t, t'; s, q_i) $ is supported for $t' \leq t_s$, although its detailed structure can be obtained explicitly only in specific examples. 

For $\mathrm{AdS}_2$, $K^{RR}(t,\omega';s)$ can be readily obtained by taking the $\omega'$ Fourier transform of~\eqref{adssF}, leading to
\be
    K^{RR}(t,t';s) = (1-se^t)^{-\frac{1}{2}-\nu} \delta(t'-t_s) = (e^{t-t'})^{-\frac{1}{2}-\nu} \delta(t'-t_s) \ .
\ee
Comparing with~\eqref{fn2}, we conclude that the tail is absent and the evolution (for $s < e^{-t}$) is fully captured by the local evolution~\eqref{fn2}.  By making a conformal transformation to $\tilde{\mathcal{O}}^{(R)}(U) = (\frac{\mathrm{d}U}{\mathrm{d}t})^{-\Delta} \mathcal{O}^{(R)}(t)$ for $\Delta=\frac{1}{2}+\nu$, we can write~\eqref{fn2} as 
\be
\tilde{\mathcal{O}}^{(R)}(U;s) = \tilde \sO (U+s) , \quad s < e^{-t} \ . 
\ee

\begin{figure}[h!]
    \centering
    \includegraphics[width=0.8\linewidth]{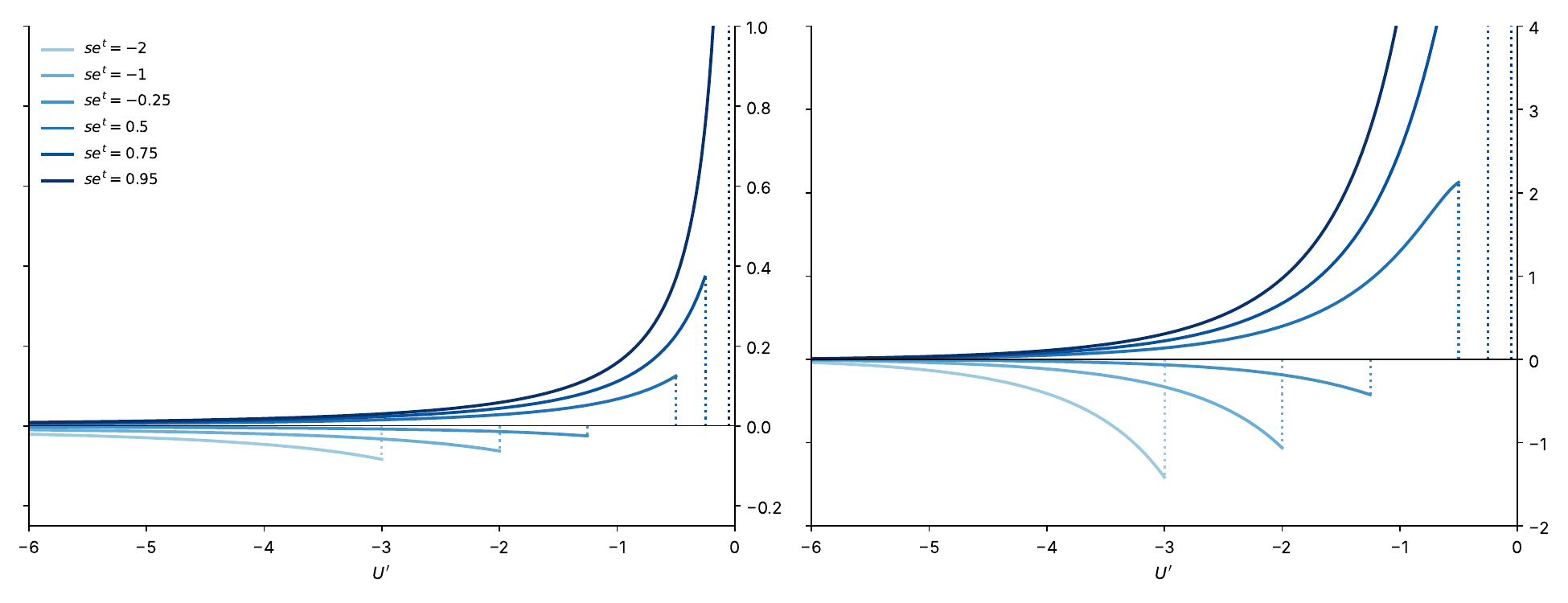}
    \caption{The regular (tail) piece of the BTZ boundary kernel $K^{RR}(t,t';q;s)$, for $q=0$ (left) and $q=2$ (right), plotted in affine coordinate $U'=-e^{-t'}$, for various values of $se^t<1$. We have fixed $U=-1$ and $\Delta=3/2$. Note that $K^{RR}(t,t';q;s)$ is purely real.}
    \label{fig:BTZ-kernel-tqs}
\end{figure}

For BTZ, a closed form of $K^{RR}(x,k';s)$ follows from~\eqref{tsh}. Its Fourier transform~\eqref{yeb1} can be obtained in a closed form, 
\begin{align}
    K^{RR}(x,k';s) &= e^{i k' \cdot x} \pi^{-\frac{1}{2}}\Gamma(\bar{q}'_++\tfrac{1}{2})\Gamma(\bar{q}'_-+\tfrac{1}{2})\, {}_2\tilde{F}_1\big(2\bar{q}'_+, 2\bar{q}'_-, \tfrac{3}{2}+\nu-i\omega', \tfrac{1+se^t}{2}\big) \,, \\
    K^{RR}(t,t';q;s) &= (e^{t-t'})^{-\frac{1}{2}-\nu} \Big[ \delta(t_s-t') \label{eq:BTZ-bdry-KRR-tq-RI}  \\
    &\hspace{25mm} + \theta(t_s-t') \, (se^t)\, \tfrac{1+4q^2}{8} \, {}_2F_1 \big(\tfrac{3}{2}+iq, \tfrac{3}{2}-iq, 2; \rho(t,t';s) \big) \Big] \,, \nonumber \\
    \rho(t,t';s) &:= \frac{1}{2} + \frac{(se^t)^2 e^{-(t-t')} - (e^{t-t'} + e^{-(t-t')})}{4} = \frac{s^2-(U-U')^2}{4UU'}  \ . \label{eq:BTZ-rho-ttps}
\end{align}
As in~\eqref{fn2}--\eqref{fn3}, the kernel $K^{RR} (x,k';s)$ is singular as $s \to (e^{-t})_-$, as was already exhibited in~\eqref{krrSi}. The tail is completely regular; in the region $s<e^{-t}$ and $t'<t_s$, we have $\rho(t,t';s)<1/2$ so the ${}_2F_1$ stays away from its branch point. Later, we will need that for $t'<t_s$ (i.e. where the tail is supported):
\begin{align}
    \rho(t,t';s) &\leq 0 \,,\ \text{for}\ s<0 \,; \qquad    \rho(t,t';s) \in (0,1/2) \,,\ \text{for}\ s\in(0,e^{-t}) \,. \label{eq:BTZ-rho-ttps11}
\end{align}
The behavior of the tail is plotted in Fig.~\ref{fig:BTZ-kernel-tqs}. 

\begin{figure}[h!]
        \centering
        \includegraphics[width=0.6\linewidth]{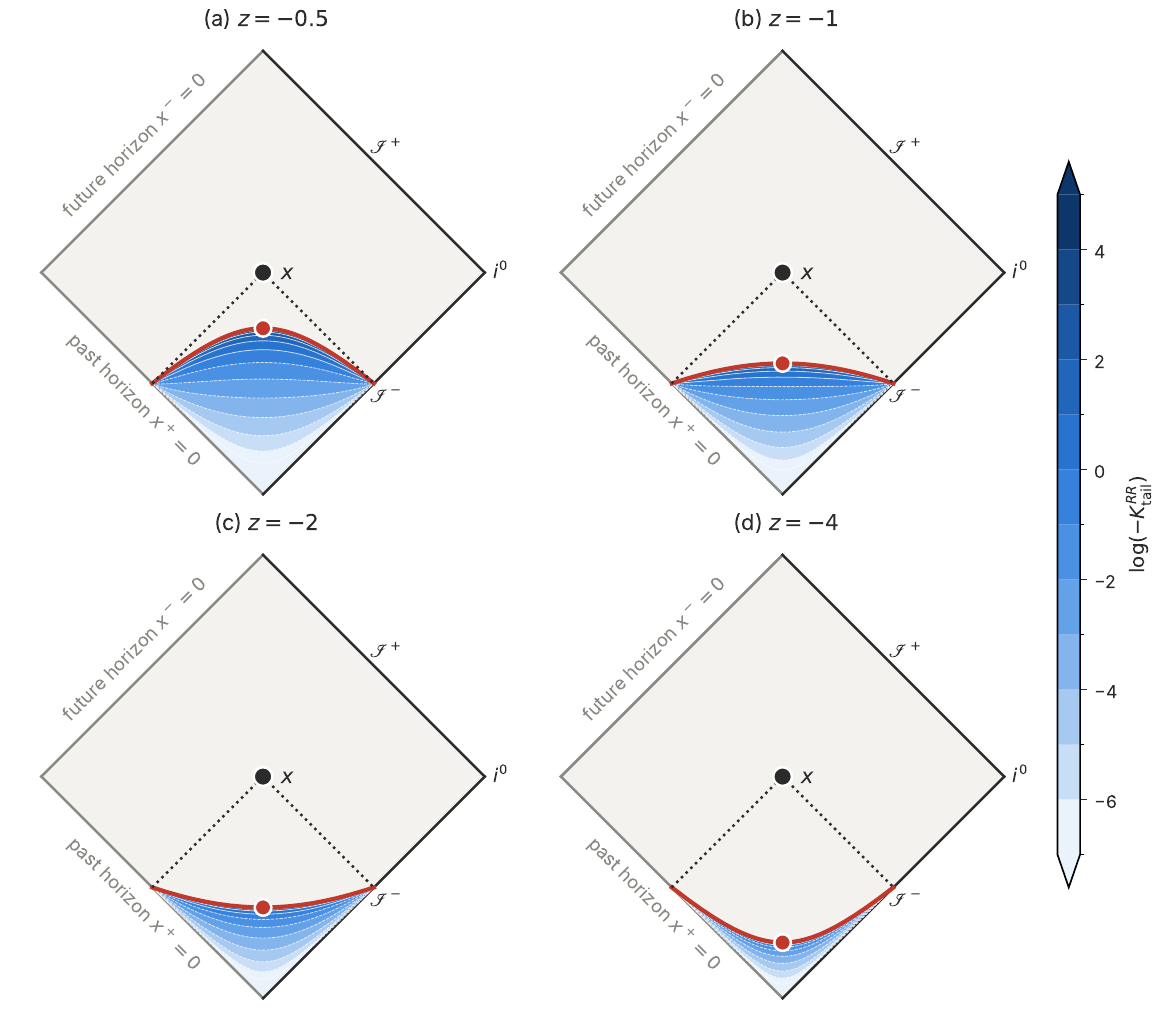}
        \caption{We plot the finite coordinate-space BTZ evolution kernel $K^{RR} (x,x';s)$ on a Penrose diagram, for different values of $z=se^t<0$. We have fixed $\Delta=2.5$ and $t=\chi=0$. The wavefront $C_{WF}(x;s)$ is shown as a red line, and the $\delta$-function contribution at $(t_s,\chi)$ as a red dot. The tail has support behind the wavefront, and its magnitude is shown through a contour plot.}
        \label{fig:BTZ-kernel-tchis-plot}
    \end{figure}

    Finally, we can consider the full coordinate-space kernel by taking a Fourier transform in $q$.\footnote{In this section we take the spatial coordinate $\chi$ to be uncompact. The kernel with compact $\chi$ can be obtained by a sum over images.} The cases $s<0$ and $s>0$ are qualitatively different. For $s<0$, the Fourier integral converges without smearing, and we find:\footnote{Note that taking the $s$-derivative of this and evaluating at $s\to 0$ reproduces \eqref{eq:BTZ-KiGm-xxp-sleq0-full}, which is a non-trivial consistency check.}
    \begin{align}
        K^{RR}(x,x';s) &= (1-se^t)^{-\frac{1}{2}-\nu} \delta(t_s-t') \delta(\chi-\chi') \\
        &\hspace{5mm} + \theta(t_s-t') e^{-\delta t(\frac{1}{2}+\nu)} \frac{se^t}{\sqrt{8\pi^2}} \big(1-2\rho(t,t';s) - \cosh\delta\chi\big)_+^{-3/2} \nonumber \\
        &= e^{-\delta t (\frac{1}{2}+\nu)} \Big[ \delta(t_s-t')\delta(\chi-\chi') \label{eq:BTZ-KRR-xxps-sleq0} \\
        &\hspace{25mm} + \theta(t_s-t') \frac{se^t}{\pi} \Big(4\sinh\tfrac{\delta t+\delta\chi}{2}\sinh\tfrac{\delta t-\delta\chi}{2} - s^2e^{t+t'}\Big)_+^{-3/2}  \Big] \,, \nonumber 
    \end{align}
    where again $(\cdots )_+^{-3/2}$ denotes the plus distribution, taken as a distribution in $\delta\chi$ at fixed $\delta t>0$. The support of the spatially resolved kernel continues to separate into a wavefront and tail. The spatially-resolved wavefront is a codimension-1 spacelike curve contained in the past lightcone of $(t,\chi)$, parameterized by:\footnote{Another way to parameterize the wavefront is the set of points of proper time $|s|$ to the past of $x$, in the Weyl rescaled (flat) boundary metric $\mathrm{d}\hat{s} = e^{-2t}(-\mathrm{d}t^2 + \mathrm{d}\chi^2)$. }
    \begin{alignat}{2}
        C_{WF}(x;s)\big|_{s<0} &= \Big\{(t',\chi')\in R \quad &&\mathrm{s.t.} \quad e^{-t'} = e^{-t}\Big[\cosh\delta\chi + \sqrt{(se^t)^2 + \sinh^2(\delta\chi)} \Big] \Big\} \nonumber \\
        &= \Big\{(x_+',x_-')\in R \quad &&\mathrm{s.t.} \quad s = -\sqrt{(-x_-+x_-')(x_+^{-1} - x_+^{\prime -1})} \Big\} \,.\label{eq:BTZ-KRRxxps-WF}
    \end{alignat}
    The tail is non-vanishing only in the causal past of the wavefront. Both are plotted in Fig.~\ref{fig:BTZ-kernel-tchis-plot}. The apex of the wavefront $C_{WF}(x;s)$ (i.e. the point with maximum $t'$) is given by $(t_s,\chi)$, at which the kernel \eqref{eq:BTZ-KRR-xxps-sleq0} has an additional $\delta$-function support. 
    \pagebreak
    
    For $s>0$, attempting to take the $q$ Fourier transform of \eqref{eq:BTZ-bdry-KRR-tq-RI} leads to a divergent integral (or a divergent sum in the compact case). To see this, we note that the large $q$ asymptotics of the tail is given by:
    \begin{align}
        \lim\limits_{q\to\pm\infty} (1+4q^2)\, {}_2F_1\big(\tfrac{3}{2}+iq, \tfrac{3}{2}-iq, 2; \rho\big) \propto \sum_{\pm} \frac{1\pm 2iq}{\sqrt{\pm iq}} e^{\pm 2iq \log(\sqrt{-\rho}+\sqrt{1-\rho})} \Big[ 1 + \mathcal{O}(q^{-1})\Big] \,, \label{eq:BTZ-KRR-xxps-Fourier-divergence}
    \end{align}
    where $\rho = \rho(t,t';s)$ is given by \eqref{eq:BTZ-rho-ttps}. From \eqref{eq:BTZ-rho-ttps}, $\rho \in (0,1/2)$ for $0<s<e^{-t}$, leading to an $e^{|q|\arccos(1-2\rho)}$ exponential blowup of the Fourier integrand, where $\arccos(1-2\rho) \in (0,\pi/2)$. The coordinate-space kernel $K^{RR}(x,x';s)$ cannot be understood as a standard distribution on the space of Schwartz-class test functions $\varphi(t',\chi')$. In other words, for $s > 0$, the evolution requires a more restricted class of test functions.\footnote{This is completely analogous to the coordinate space divergence of the HKLL kernel discussed in~\cite{Mor14}.} In Sec.~\ref{sec:Corrs}, we will see that coordinate-space correlators $G_+(x,x';s)$ is nevertheless well-behaved, and we can use it to study the support of $\mathcal{O}^{(R)}(x;s)$ for $s>0$.

\subsubsection{Case 2: $s>e^{-t}$} \label{sec:fiZ1}
For $s > e^{-t}$, the half-sided evolution also generates support on left CFT operators $\sO^{(L)}$. We find that supports in both $\sO^{(R)}$ and $\sO^{(L)}$ cover the full time axis.

For AdS$_2$, from~\eqref{adssF} and~\eqref{gsa1}--\eqref{gsa2} we can compute
\begin{align}
    \begin{dcases}
        K^{RR}(t,\omega';s) = e^{-i\omega' t}(se^t-1)^{-\frac{1}{2}-\nu+i\omega'} \frac{-i\cos(\pi\nu)}{\sinh(\pi\omega')} \\
        K^{RL}(t,\omega';s) = e^{i\omega' t} (se^t-1)^{-\frac{1}{2}-\nu-i\omega'} \frac{\sinh(\pi(\omega'-i(\frac{1}{2}+\nu)))}{\sinh(\pi\omega')}
    \end{dcases}  \ . \label{eq:AdS2-bdry-kernels-tomegapsgeqs0}
\end{align}
Note that $K^{RR}$ is exponentially small at large frequencies as there is no sharp front on $R$ any more, and both $K^{RR}$ and $K^{RL}$ go to zero as $s \to + \infty$. 

The Fourier transform to coordinate space yields
\begin{alignat}{2}
     &\begin{dcases}
        K^{RR}(t,t';s) \hspace{-3mm} &= (se^t-1)^{-\frac{1}{2}-\nu} \frac{-1}{1+e^{t'-\tilde t_s}} \frac{\cos(\pi\nu)}{\pi} \\
        K^{RL}(t,t';s) \hspace{-3mm} &= (se^t-1)^{-\frac{1}{2}-\nu} \Big[-\sin(\pi\nu) \delta(t'-\tilde t_s) + \frac{\cos(\pi\nu)}{\pi} \, \mathrm{PV.} \Big(\frac{1}{1-e^{t'-\tilde t_s}}\Big) \Big]
    \end{dcases} , \label{eq:AdS2-bdry-kernels-position-space}
\end{alignat}
where $\mathrm{PV}.$ denotes the Cauchy principal value, and 
\be\label{tts}
    \tilde t_s \equiv   -\log(s - e^{-t}) 
\ee
is the location on the $L$ boundary highlighted in Fig.~\ref{fig:supo1}(b). 

\begin{figure}[t]
    \centering
    \includegraphics[width=0.6\linewidth]{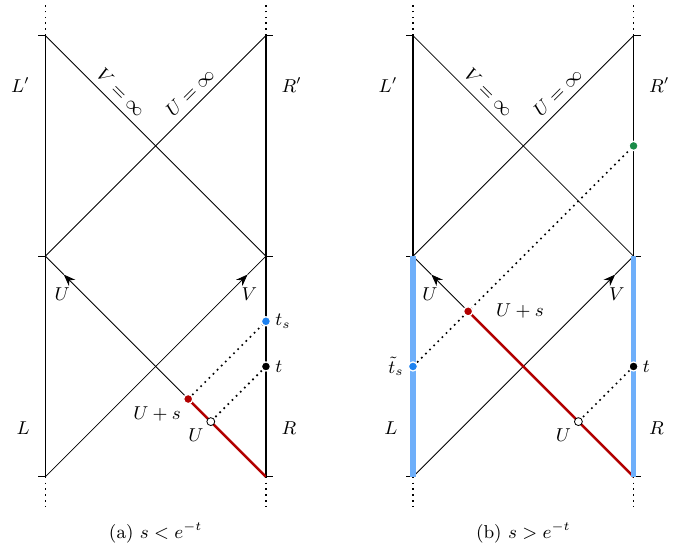}
    \caption{Global $\mathrm{AdS}_2$ with both Rindler boundaries extended. In boundary Kruskal coordinates, $R$ and $R'$ correspond to $U<0$ and $U>0$. For $s<e^{-t}$, the half-sided flow is local, taking a field at $t$ to a rescaled field at $t_s$ (blue dot). For $s>e^{-t}$ the half-sided flow is seemingly non-local when written in terms $R$- and $L$-fields (shaded light blue), but is manifestly local when written in terms of $R'$-fields. Its $R'$ support is the point (green dot) null-separated from $U+s$ on the past horizon.} 
    \label{fig:AdS2-flows}
\end{figure}

    Although the support~\eqref{eq:AdS2-bdry-kernels-position-space} of the half-sided flow is non-local when written in terms of $\mathcal{O}^{(R)}$ and $\mathcal{O}^{(L)}$, it is in fact possible to restore locality if we extend the right boundary. To see this, note that the right boundary region parameterized by $t\in\mathbb{R}$ (or $U<0$) only covers the segment of the global $\mathrm{AdS}_2$ right boundary homologous to a bulk Rindler patch (see Fig.~\ref{fig:AdS2-flows}). Proceeding in the Kruskal coordinate, we denote the region $U>0$ on the right boundary by $R'$, with operators $\tilde{\mathcal{O}}^{(R')}(U)$ in the $U$-conformal frame. The operator $\tilde{\mathcal{O}}^{(R')}(U)$ can be written in terms of $\tilde{\mathcal{O}}^{(R)}$ and $\tilde{\mathcal{O}}^{(L)}$ via kernels $\tilde{L}^{R'R}$ and $\tilde{L}^{R'L}$ (here tilded operators and kernels denote the $U$-conformal frame), which are given by
    \begin{align}
        \tilde{\mathcal{O}}^{R'}(U) &= \int_{-\infty}^0 \mathrm{d}U'\, \tilde{L}^{R'R}(U,U') \tilde{\mathcal{O}}^R(U') + \int_0^{\infty} \mathrm{d}U' \,\tilde{L}^{R'L}(U,U') \tilde{\mathcal{O}}^L(U') \,,\qquad U>0 \,, \label{eq:AdS2-bdry-analc} \\
        \tilde{L}^{R'R}(U,U') &= \frac{\sin(\pi\Delta)}{\pi} \Big(\frac{-U'}{U}\Big)^{\Delta} \frac{1}{U'-U} \,, \\
        \tilde{L}^{R'L}(U,U') &= \cos(\pi\Delta)\delta(U-U') + \frac{\sin(\pi\Delta)}{\pi} \Big(\frac{U'}{U}\Big)^{\Delta} \mathrm{PV.} \Big(\frac{1}{U'-U}\Big) \,.
    \end{align}
    The half-sided flow now becomes local when written in terms of operators $\tilde{\sO}^{(R)}$ and $\tilde{\sO}^{(R')}$, 
    \begin{align}
        \tilde{O}^{(R)}(U;s) &= \int_{-\infty}^0 \mathrm{d}U'\, \tilde{K}^{RR}(U,U';s) \tilde{\mathcal{O}}^{(R)}(U') + \int_0^{\infty} \mathrm{d}U'\, \tilde{K}^{R'R}(U,U';s) \tilde{\mathcal{O}}^{(R')}(U') \,, \\
        \tilde{K}^{RR}(U,U';s) &= \delta(U'-U_s) \theta(-U-s) \,,\qquad \tilde{K}^{R'R}(U,U';s) = \delta(U'-U_s) \theta(U+s) \,, \label{eq:AdS2-KRR-KRpR-UUps}
    \end{align}
    which can be seen by comparing \eqref{eq:AdS2-bdry-kernels-position-space} to \eqref{eq:AdS2-bdry-analc}. That is,
    \begin{align}
        \tilde{\mathcal{O}}^{(R)}(U;s) &=
        \begin{cases}
            \tilde{\mathcal{O}}^{(R)}(U+s)\,, & s<-U \\
            \tilde{\mathcal{O}}^{(R')}(U+s)\,, & s>-U \\
        \end{cases} \,. \label{eq:AdS2-OtRUs-flow}
    \end{align}
 See Fig.~\ref{fig:AdS2-flows}.    

For BTZ we find from~\eqref{tsh} and~\eqref{gsa1}--\eqref{gsa2} that for $s > e^{-t}$, 
\begin{align}
   K^{RR}(t,\om';q;s)  &= \frac{e^{-i\omega' t}}{\sinh(\pi\omega')} \frac{\pi^{\frac{1}{2}}}{\Gamma(\bar{q}_+) \Gamma(\bar{q}_-)} \label{eq:BTZ-bdry-KRR-momentum-RIIIp-QNM-exp} \\
    &\times \bigg[- (se^t)^{-2\bar{q}_+} \frac{\sin(\pi(\Delta-iq))}{\sinh(\pi q)} \Gamma(\bar{q}_+)\Gamma(\bar{q}_++\tfrac{1}{2}) \,{}_2\tilde{F}_1\big(\bar{q}_+, \bar{q}_++\tfrac{1}{2}, 1-iq; \tfrac{1}{(se^t)^2}\big) \nonumber \\
    &\hspace{5mm}+ (se^t)^{-2\bar{q}_-} \frac{\sin(\pi(\Delta+iq)}{\sinh(\pi q)} \Gamma(\bar{q}_-)\Gamma(\bar{q}_-+\tfrac{1}{2}) \,{}_2\tilde{F}_1\big(\bar{q}_-, \bar{q}_-+\tfrac{1}{2}, 1+iq; \tfrac{1}{(se^t)^2}\big) \bigg] \,, \nonumber \\
    K^{RL}(t,\om';q;s)
    &= \frac{e^{i\omega' t}}{\sinh(\pi\omega')} \frac{\pi^{\frac{1}{2}}}{\Gamma(q_+) \Gamma(q_-)} \\
    & \times \bigg[ (se^t)^{-2q_+} \frac{\sin(2\pi q_+)}{\sinh(\pi q)} \Gamma(q_+)\Gamma(q_++\tfrac{1}{2}) \,{}_2\tilde{F}_1\big(q_+, q_++\tfrac{1}{2}, 1+iq; \tfrac{1}{(se^t)^2}\big) \nonumber \\
    &\hspace{5mm}+ (se^t)^{-2q_-} \frac{\sin(2\pi q_-)}{\sinh(-\pi q)} \Gamma(q_-)\Gamma(q_-+\tfrac{1}{2}) \,{}_2\tilde{F}_1\big(q_-, q_-+\tfrac{1}{2}, 1-iq; \tfrac{1}{(se^t)^2}\big) \bigg] \,. \nonumber 
\end{align}

    These expressions simplify in the limit of large real $\omega'\to\pm\infty$, for which:
    \begin{align}
        K^{RL}(t,\omega';q;s)
        &\to e^{i\omega't}\Big[ \frac{\sinh(\pi(\omega'-i(\frac{1}{2}+\nu)))}{\sinh(\pi\omega')} (se^t-1)^{-\frac{1}{2}-\nu-i\omega'} \Big(1 + O(\omega^{\prime-1})\Big) \label{eq:BTZ-KRLzgeq1-largerealomega} \\
        &\hspace{15mm} - \frac{e^{-\pi|\omega'|}}{\sinh\pi|\omega'|} \cosh(\pi q) e^{i\pi(\mathrm{sgn}\,\omega')\, (1+\nu)} (se^t+1)^{-\frac{1}{2}-\nu-i\omega'} \Big(1 +O(\omega^{\prime-1})\Big) \Big] \,, \nonumber \\
        K^{RR}(t,\omega';q;s)
        &\to e^{-i\omega't} \Big[ \frac{-i\cos(\pi\nu)}{\sinh(\pi\omega')} (se^t-1)^{-\frac{1}{2}-\nu+ i\omega'} \Big(1 +O(\omega^{\prime-1})\Big) \label{eq:BTZ-KRRzgeq1-largerealomega} \\
        &\hspace{15mm} + \frac{-i\cosh(\pi q)}{\sinh(\pi\omega')} e^{-i\pi(\mathrm{sgn}\,\omega')(\frac{1}{2}+\nu)} (se^t+1)^{-\frac{1}{2}-\nu+i\omega'} \Big(1 + O(\omega^{\prime-1})\Big) \Big] \,, \nonumber
    \end{align}
    up to non-perturbative (n.p.) corrections in $\omega'$. Comparing this to \eqref{eq:AdS2-bdry-kernels-tomegapsgeqs0}, we can write:
    \begin{align}
        K^{RL}(t,\omega';q;s)
        &\to K^{RL}_{\mathrm{AdS}_2}(t,\omega';s) \Big[1 + O(\omega^{\prime-1})\Big] + (\text{n.p.}) \,, \label{eq:KRL-tomegapqs-largeomegap} \\
        K^{RR}(t,\omega';q;s)
        &\to K^{RR}_{\mathrm{AdS}_2}(t,\omega';s) \Big[1 + O(\omega^{\prime-1})\Big] \\
        &+ e^{-i\omega't} \frac{-i\cosh(\pi q)}{\sinh(\pi\omega')} e^{-i\pi(\mathrm{sgn}\,\omega')(\frac{1}{2}+\nu)} (se^t+1)^{-\frac{1}{2}-\nu+i\omega'} \Big[ 1 + O(\omega^{\prime-1}) \Big] + (\text{n.p.}) \,. \nonumber
    \end{align}
    We see that to leading order in $\omega'$, $K^{RL}(t,\omega';q;s)$ simplifies to the $\mathrm{AdS}_2$ kernel, whose leading order behavior is $\omega'^0$. Its Fourier transform \eqref{eq:AdS2-bdry-kernels-position-space} has support on the entire left-boundary, and features a $\delta$-function localized at $t'=\tilde{t}_s$ (i.e. Kruskal $U'=U+s$). On the other hand, $K^{RR}(t,\omega';q;s)$, in addition to the $\mathrm{AdS}_2$ piece, has a new term. Both terms decay as $e^{-\pi|\omega'|}$. The second term is always regular for $s>e^{-t}$ (where our expression is valid), and subleading as $s\to (e^{-t})_+$, whereby the $\mathrm{AdS}_2$ piece becomes singular. The $(se^t+1)^{-\frac{1}{2}-\nu+i\omega'}$ factor encodes the first-sheet branch point of $\mathcal{F}$ at $z=se^t=-1$.\footnote{The first-sheet branch point can also be read from $K^{RL}$ via the second term of \eqref{eq:BTZ-KRLzgeq1-largerealomega}, but it is exponentially suppressed by $e^{-2\pi|\omega|}$ with respect to the leading $\mathrm{AdS}_2$ term.} The $\omega'$ Fourier transform yields $K^{RR}(t,t';q;s)$ which is completely regular for $s>e^{-t}$, and has support on the entire right boundary.

In more general spacetimes, the above features at $\omega' \to\pm\infty$ still persist.  Namely, we have the universal $\mathrm{AdS}_2$ behavior $K^{RL}(t,\omega';q;s) \to K^{RL}_{\mathrm{AdS}_2}(t,\omega';s) (1 + O(\omega^{-1}))$, while $K^{RR}(t,\omega';q;s)$ (which is exponentially small) will differ from the $\mathrm{AdS}_2$ kernel at leading order by terms encoding the first sheet branch cuts of $\mathcal{F}$.

As in the case $s \in (0, e^{-t})$, the coordinate-space kernels for $s > e^{-t}$ are complicated and require a more restricted set of test functions. We mention in passing that for the BTZ black hole with a non-compact spatial direction, where the $R$ and $L$ boundaries are the two opposite Rindler wedges of 2D Minkowski spacetime, it appears possible to write the evolved operator in terms of operators in the right and future wedges of the Minkowski spacetime. The resulting operator, however, appears to be nonlocal, and we do not give it here.

\section{Correlation functions of half-sided evolved operators in coordinate space}  \label{sec:Corrs}

In this section we study the analytic behavior of correlation functions of half-sided evolved operators in coordinate space. The expressions for these functions in momentum space, or in mixed coordinate-momentum space, can be readily obtained from our earlier discussion in Sec.~\ref{sec:keyan}. For definiteness, we will focus on $G_+(x,x';s)$. A surprising feature we will find is that $G_+(x,x';s)$ is smooth at $s=e^{-t}$, even though $G_+(x,k';s)$ has a singularity there, which signals the appearance of $\sO^{(L)}$ in the evolved operator $\sO^{(R)}(x;s)$. We examine the singularities of $G_+(x,x';s)$, using BTZ as an illustration, and show that they can be used as a proxy for studying local features of $\sO^{(R)}(x;s)$, in particular for $s>0$, for which the evolution kernels $K^{RR}$ and $K^{RL}$ are no longer well-defined in coordinate space.

The coordinate space correlator $G_{+}(x,x';s)$ is obtained from  $G_{+}(x,k';s)$ by Fourier transforming in $k'$, 
 \be 
 G_+ (x,x';s) = \sum_{k'} e^{i k' \cdot x'} G_+ (x,k';s) \ .
 \ee
Remarkably, while both $G_+ (k,k';s)$ and $G_+ (x,k'; s)$ are piecewise defined on the full real $s$-axis, with singularities signaling the evolution of $\sO^{(R)}$ has reached future time infinity of the CFT$_R$ and the appearance of operators in CFT$_L$, $ G_+ (x,x';s) $ is smooth at $s=e^{-t}$. 

To see this, note from~\eqref{12K} $G_+(x,k';s)$ has the singular behavior near $s=e^{-t}$ (i.e. $z=1$) given by 
\be\label{sinG1}
    G_+ (x,k';s) \simeq {e^{-i k' \cdot x- \pi \om'} \ov \pi  \tilde \ff_{k'} }
   {1 \ov c_f} \Ga (\tfrac{1}{2}+\nu+i \om')  \le(1- z \ri)^{-\frac{1}{2} -\nu - i \om'} (1 + \mathcal{O}(1-z))  \ .
\ee
Now Fourier transform the above expression in $k'$.  As $z \to 1_-$, the $\om'$-integral can be performed by closing the contour in the upper-half complex $\om'$-plane, picking up poles of the factor $\Ga (\frac{1}{2}+\nu+i \om')$. We thus find that 
\begin{align}
    G_+ (x,x';s) & \simeq \frac{e^{- (\frac{1}{2} +\nu) (t-t' + i \pi)}}{\pi c_f}  \sum_{q_i'} e^{- i q_i' (x^i-x'^i)} 
    \sum_{n=0}^\infty {\mathfrak{z}^n \ov n!} {1 \ov \tilde \ff (i(\frac{1}{2}+\nu+n), q_i')} + \cdots \,, \\
    \mathfrak{z} & \equiv e^{-t + t'}(1-z) = e^{-t + t'}  - s e^{t'} = \frac{U+s}{U'} ,
\end{align}
where one should keep in mind that there are additional contributions from the regular terms in~\eqref{sinG1}. 
We notice that the exponents of $(1-z)$ are now all non-negative integers, and the sum is convergent for $|\mathfrak{z}| < 1$. That is, $G_+ (x,x';s)$ is smooth at $s = e^{-t}$,
\begin{align}
    G_+ (x,x';s = e^{-t}) & \simeq \frac{e^{- (\frac{1}{2} +\nu) (t-t' + i \pi)}}{\pi c_f} \, g (x_i - x'_i) + \cdots \,, \\
    g (x_i - x'_i) &= \sum_{q_i'} e^{- i q_i' (x_i-x'_i)} {1 \ov \tilde \ff (i(\ha+\nu), q_i')} \ .
\end{align}
We can also estimate the behavior for $|\mathfrak{z}| \to 1$ by considering the asymptotic behavior of the sum in $n$. We find 
\be\label{whsi}
    G_+ (x,x';s) \simeq {\Ga (\frac{1}{2}+\nu) \ov 2 \sqrt{\pi} \Gamma(1+\nu) } e^{- (\frac{1}{2} +\nu) (t-t' + i \pi)}
    \le(1- \mathfrak{z} \ri)^{-(2 \nu+1)} \de (x^i-x'^i) + \cdots \, , \qquad \mathfrak{z} \to 1_- \ .
 \ee
Note that $\mathfrak{z} =1$ corresponds to 
\be \label{sigL}
    s = e^{-t} - e^{- t'}  = U' - U  \ .
\ee
This has a very simple interpretation: this is the value of $s$ that the local part~\eqref{00fn} of the evolution $\sO^{(R)} (x,s)$ reaches $\sO^{(R)} (x')$. Note that the exponent of the singularity coincides with that of AdS$_2$ (with $\nu = \De -d/2$).

For AdS$_2$, $ G_+(t,t';s)$ can be found in a closed form, 
\begin{align}\label{ads2g1}
    G_+(t,t';s) &= \frac{\Gamma(\Delta)}{2\sqrt{\pi}\Gamma(\frac{1}{2}+\Delta)} \frac{e^{-\Delta(t+t'+i\pi)}}{\big(s-e^{-t}+e^{-t'}-i\epsilon\big)^{2\Delta}} \,,
\end{align}
which is smooth at $s = e^{-t}$, and has a singularity at $s = e^{-t} - e^{-t'}$ as anticipated by the earlier general discussion. In particular, $s = e^{-t} - e^{-t'}$ is the only singular point. Furthermore, we note that~\eqref{ads2g1} can be written as ordinary $\mathrm{AdS}_2$ boundary CFT correlators at shifted times,
\begin{align}
    G_+(t,t';s) =
    \begin{cases}
       (1-se^t)^{-\De}  G_+(t_s,t') \,,  
       & s<e^{-t} \\
      (se^t-1)^{-\De}  e^{-i\pi\Delta} G_{12}(\tilde t_s,t') \,,  
      & s> e^{-t}
    \end{cases} \,, 
\end{align}
where $t_s$ and $\tilde t_s$ have been introduced before in~\eqref{fn3} and~\eqref{tts}, respectively, and the ordinary $\mathrm{AdS}_2$ Wightman functions $G_+$ and $G_{12}$ are given by
\bln\label{ads2g0}
   G_+(t,t') &= \frac{\Gamma(\Delta)}{2\sqrt{\pi}\Gamma(\frac{1}{2}+\Delta)} \frac{e^{-i\pi\Delta}}{\big[2\sinh\big(\tfrac{t-t'-i\epsilon}{2}\big)\big]^{2\Delta}} ,\\ 
   G_{12} (t,t') &= \frac{\Gamma(\Delta)}{2\sqrt{\pi}\Gamma(\frac{1}{2}+\Delta)} \frac{1}{\big[2\cosh\big(\tfrac{t-t'}{2}\big)\big]^{2\Delta}} \ .
\end{align}
    It can be seen from \eqref{ads2g1} that $G_+(t,t';s)$ is analytic in the uniform region $\{\mathrm{Im}\,t\in(-\pi,0)\,, \mathrm{Im}\,s<0\}$, as expected. Note that the branch point at $s=e^{-t}-e^{-t'}$ means that the region of analyticity of $G_+(t,t';s)$ falls short of the standard  KMS strip $\mathrm{Im}\,t\in(-2\pi,0)$~(or $\mathrm{Im}\,t'\in(0,2\pi)$), as discussed earlier in Sec.~\ref{sec:corr1}.\footnote{For $s<-e^{-t'}$, there is a branch point at $\mathrm{Im}\,t=-\pi$, and for $s>e^{-t}$ there is a branch point at $\mathrm{Im}\,t'=\pi$.} 
    
    Making a conformal transformation to $\tilde{\mathcal{O}}^{(R)}(U) \equiv (\frac{\mathrm{d}U}{\mathrm{d}t})^{-\Delta} \mathcal{O}^{(R)}(t)$, the half-sided correlator becomes
    \begin{align}
        \tilde{G}_+(U,U';s) &= (UU')^{-\Delta} G_+(t,t';s) = \frac{\Gamma(\Delta)}{2\sqrt{\pi}\Gamma(\frac{1}{2}+\Delta)} \frac{e^{-i\pi\Delta}}{\big(s+U-U'-i\epsilon\big)^{2\Delta}} \,,
    \end{align}
    for all $s$, including $s>e^{-t}$. This is just the vacuum Wightman function of a 1D CFT on a line with operator insertions at $U+s$ and $U'$, which is consistent with~\eqref{eq:AdS2-OtRUs-flow} that the half-sided flow is Kruskal translation $U\to U+s$ on the extended right boundary.

For BTZ, from~\eqref{tsh} we have 
\begin{align} 
    G_+(x,k';s) &= \frac{e^{i\omega't}e^{-iq'\chi} e^{-\pi\omega'}}{4\pi^{3/2}\Gamma(1+\nu)^2} \Gamma(q_+')\Gamma(q_-')\Gamma(\bar{q}'_+)\Gamma(\bar{q}'_-) \nonumber \\
    &\hspace{5mm} \times \Gamma(q'_++\tfrac{1}{2}) \Gamma(q'_-+\tfrac{1}{2}) {}_2\tilde{F}_1\big(2q'_+, 2q'_-, \tfrac{3}{2}+\nu+i\omega'; \tfrac{1+se^t-i\epsilon}{2}\big)  ,
\end{align}
whose Fourier transform in $\om'$ can be expressed in terms of Appell $F_2$ hypergeometric functions,
\begin{align}
    G_+(t,t';q;s) &= \frac{1}{2\pi\Gamma(\Delta)^2} \bigg[\frac{\Gamma(iq)}{(e^{i\pi \mathrm{sgn}(\delta t)}4\cosh^2(\frac{\delta t}{2}))^{\Delta-iq}} \, \Xi(q;s) + \big(q\to -q\big) \bigg] \,, \label{eq:BTZ-bdry-Gptpq} \\
    \Xi(q;s) &:= \Gamma(\Delta)\Gamma(\Delta-iq) F_2\Big(\Delta-iq, \Delta, \tfrac{1}{2}-iq, \tfrac{1}{2}, 1-2iq; \tfrac{e^{t+t'}(s-i\epsilon)^2}{4\cosh^2(\delta t/2)}, \tfrac{1}{\cosh^2(\delta t/2)}\Big) \nonumber \\
    &\hspace{5mm} - 2\,\mathrm{sgn}(\delta t) \tfrac{e^{\frac{t+t'}{2}}(s-i\epsilon)}{2\cosh(\delta t/2)} \Gamma(\Delta+\tfrac{1}{2})\Gamma(\Delta-iq+\tfrac{1}{2}) \nonumber \\
    &\hspace{10mm}\times F_2\Big(\Delta-iq+\tfrac{1}{2}, \Delta+\tfrac{1}{2}, \tfrac{1}{2}-iq, \tfrac{3}{2}, 1-2iq; \tfrac{e^{t+t'}(s-i\epsilon)^2}{4\cosh^2(\delta t/2)}, \tfrac{1}{\cosh^2(\delta t/2)}\Big) \ .
\end{align}
It can be readily checked that the above expression is regular at $s = e^{-t}$ and has  singularity in $s$ only at~\eqref{sigL}.\footnote{The $q=0$ case may be obtained by taking $q \to 0$ in the above formula, where the singularities $1/q$ of the two terms cancel yield a regular result.}

For spatially uncompact BTZ,  a simpler closed expression can be found by further Fourier transforming in $q$, 
\begin{align}
    G_+(x,x';s) &= G_+(x,x') \frac{\Gamma(\Delta+\frac{1}{2})^2}{\Gamma(\frac{1}{2})\Gamma(2\Delta+\frac{1}{2})} \, {}_2F_1\Big(2\Delta, 2\Delta, 2\Delta+\frac{1}{2}; \frac{1-\eta (\delta t,\delta\chi;s)}{2} \Big) \,,
    \label{eq:BTZ-bdry-Gp-xxp} \\
    \eta(\delta t,\delta\chi;s) &\equiv \frac{e^{\frac{t+t'}{2}}(s-i\epsilon)}{\sqrt{2\sinh\frac{\delta t+\delta\chi-i\epsilon}{2}} \sqrt{2\sinh\frac{\delta t-\delta\chi-i\epsilon}{2}}} \,, \label{eq:BTZ-Gp-zeta-def}
   \end{align}
where $(\delta t,\delta\chi)\equiv  (t-t',\chi-\chi')$, and $G_+(x,x')$ is the ordinary BTZ Wightman function
\begin{align}
    G_+(x,x') &= \frac{1}{2\pi} \frac{e^{-i\pi\Delta}}{(2\sinh\frac{\delta t+\delta\chi-i\epsilon}{2})^{\Delta} (2\sinh\frac{\delta t-\delta\chi - i\epsilon}{2})^{\Delta}} = e^{\Delta(\chi+\chi')} G^{\mathrm{Rindler}}_+(x,x') \, . \label{BTZ-Gpxxp}
\end{align}
The function $G^{\mathrm{Rindler}}_+(x,x')$ is the Minkowski vacuum Wightman function in coordinates $(x_+,x_-)$ restricted to the right Kruskal wedge, where $(x_+, x_-) = (e^{t+\chi}, -e^{-t+\chi})$. 
The factorized structure of~\eqref{eq:BTZ-bdry-Gp-xxp} is interesting. 

We make some remarks on~\eqref{eq:BTZ-bdry-Gp-xxp}: 
\begin{itemize}
    \item For fixed real $(\chi,\chi')$, we can consider~\eqref{eq:BTZ-bdry-Gp-xxp} as a function in complex $(t,t';s)$. The obstructions to analyticity are
    the light-cone branch points, shared by $G_+(x,x')$ and $\eta(\delta t,\delta\chi;s)$, together with the branch point of the ${}_2F_1$ at $\eta=-1$. The correlator is uniformly analytic in the region 
    \begin{align}
        (\mathrm{Im}\,t,\mathrm{Im}\,t',\mathrm{Im}\,s) \in (-\pi, 0) \times (0,\pi) \times (-\infty, 0) \,.
    \end{align}
    Furthermore, the generalized KMS condition \eqref{eq:generalized-KMS-position} is obeyed. 
    
    \item For any $s\neq 0$, $G_+(x,x';s)$ has a logarithmic divergence when $x$ and $x'$ are null-separated. For instance, suppose $\delta t\to |\delta\chi|$. The argument of the ${}_2F_1$ diverges, and we find
    \begin{align}
        G_+(x,x';s) &\approx -\frac{e^{\Delta(t-t'-i\pi)}}{2\pi} \frac{\Gamma(\Delta+\frac{1}{2})}{\Gamma(\frac{1}{2})\Gamma(\Delta)} (s e^t-i\epsilon)^{-2\Delta} \log(\delta t-|\delta\chi|-i\epsilon) \,. \label{eq:BTZ-Gp-xxps-lightcone-divergence}
    \end{align}
A divergence of a QFT correlator generically signals that the supports of the two operators contain null-separated points. The above observation therefore indicates that for any $s\neq0$, the evolved operator $\mathcal{O}^{(R)}(x;s)$ retains a ``mild'' localization on the light cone of the original point $x$. For $s<0$, where the evolution has a well-defined position-space kernel, this can be seen from Fig.~\ref{fig:BTZ-kernel-tchis-plot} and the parameterization~\eqref{eq:BTZ-KRRxxps-WF} of the wavefront: the wavefront asymptotes to the past light cone of $x$ at past null infinity, and thus becomes null-separated from $x'$ if $x'$ sits on the light cone of $x$. For $s>0$, where the evolution lacks a well-defined position-space kernel, the singularities of the correlator can instead be used to diagnose the localization of the evolved operator, on which we will elaborate further below.
    
     \item For fixed $x,x'$, the correlator $G_+(x,x';s)$ is singular at $s=s_{\ast}^{(+)}$
     where
    \begin{align}
        s_{\ast}^{(+)}(x,x') &= -e^{-\frac{t + t'}{2}} \sqrt{2\sinh(\tfrac{\delta t+\delta\chi- i\epsilon}{2})} \sqrt{2\sinh(\tfrac{\delta t-\delta\chi- i\epsilon}{2})}\,,
    \end{align}
    which is real if and only if $(x,x')$ are timelike or null separated. For timelike/null separations, we can further write the above expression as
    \begin{alignat}{2}
        s_{\ast}^{(+)} &= \mathrm{sgn}(t'-t) \sqrt{(e^{-t+\chi}-e^{-t'+\chi'})(e^{-t-\chi} - e^{-t'-\chi'})} &&= \mathrm{sgn}(t'-t) \sqrt{-\delta x_- \delta (x_+^{-1})} \,,
           \end{alignat}
    where $\delta x_- = x_--x_-'$ and $\delta (x_+^{-1}) = x_+^{-1} - x_+^{\prime -1}$. Near this point, the correlator has singular behavior $\propto (s-s_{\ast}^{(+)})^{\frac{1}{2}-2\Delta}$. 
For $\de \chi =0$, $s^{(+)}_{\ast}|_{\delta\chi=0}$ has a simple interpretation: it is the value of $s$ at which the wavefront of the spatially averaged evolved field $\mathcal{O}^{(R)}(t;s)$ reaches $t'$. We will discuss the $\delta\chi\neq 0$ case further below. 

    \item Consider the limit of late half-sided time $s\to\infty$ with fixed $\delta t$. For $\log(s^2) \gg |\delta\chi|$ the fourth argument of the ${}_2F_1$ is large, and we find, 
    \begin{align}
        \lim\limits_{s\to\infty} G_+(x,x';s) &\simeq \frac{e^{-i\pi\Delta}}{2\pi} \frac{\Gamma(\Delta+\frac{1}{2})}{\Gamma(\frac{1}{2})\Gamma(\Delta)} (e^{t+t'}s^2)^{-\Delta} \left[ \log(s^2) + \mathcal{O}(s^0)\right] \,, \label{eq:BTZ-bdry-Gp-position-larges}
    \end{align}
    which falls as $s^{-2\Delta} \log(s^2)$. 
\end{itemize}

For BTZ with $s> 0$, we have seen from Sec.~\ref{sec:kernels-finite-evolution} that the flow of a local operator $\mathcal{O}^{(R)}(t,\chi;s)$ does not have well-defined position-space kernels $K^{R\alpha}(x,x';s)$ due to a divergent Fourier integral over $q$. Nevertheless, we have seen that correlation functions \eqref{eq:BTZ-bdry-Gp-xxp} remain well-behaved. We will now use the correlators to probe the coordinate-space localization of $\mathcal{O}^{(R)}(t,\chi;s)$.

Our method is to fix $x,s$, and consider the set of $x'$ for which $G_+(x,x';s)$ is singular, to which we refer as the singular locus $\mathscr{S}_+(x;s)$. Since we are interested in the $s$-dependent piece, we will omit the universal $|\delta t|=|\delta\chi|$ log lightcone singularity of $G_+$ of \eqref{eq:BTZ-Gp-xxps-lightcone-divergence}. For $s\neq 0$, the singular locus is parameterized by the curve
\begin{align}
   \mathscr{S}_+(x;s) &= \Big\{x' \ \mathrm{s.t.}\ s = -\sqrt{\delta x_- - i\epsilon\vphantom{(x_+^{-1})}}\,\sqrt{-\delta(x_+^{-1})-i\epsilon} \Big\} \label{eq:BTZ-bdry-Gp-singular-locus} \\
    &= \bigg\{ x' \ \mathrm{s.t.}\ e^{-t'} = e^{-t}\Big[\cosh(\chi-\chi') - \mathrm{sgn}(s) \sqrt{(se^t)^2 + \sinh^2(\chi-\chi')} \Big] \bigg\} \,,
\end{align}
in Minkowski and Rindler coordinates respectively.  For $s<0$, the singular locus is exactly the geometric wavefront \eqref{eq:BTZ-KRRxxps-WF}
\begin{align}\label{mahd}
    \mathscr{S}_+(x;s) = C_{WF}(x;s) \,,\qquad s<0 \,.
\end{align}
It has a natural interpretation: when $x'$ is located on the wavefront of $\mathcal{O}^{(R)}(x;s)$, the correlator $\langle \mathcal{O}^{(R)}(x;s) \mathcal{O}^{(R)}(x')\rangle$ develops a coincident singularity.

\begin{figure}[t]
    \centering
    \includegraphics[width=0.55\linewidth]{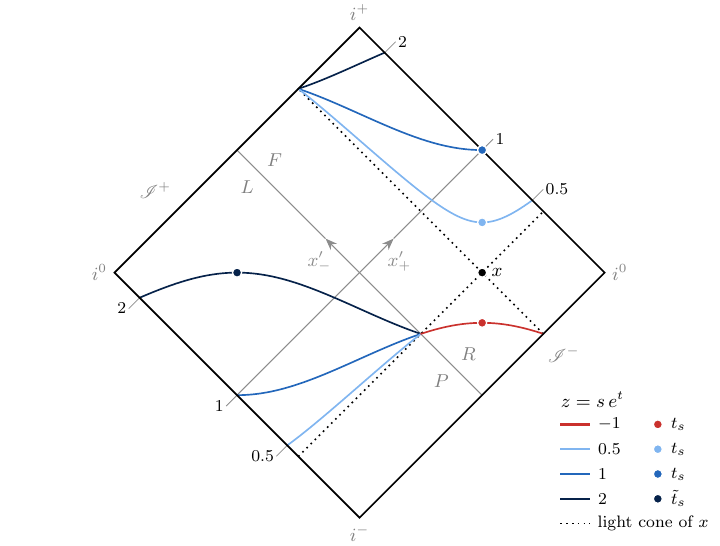}
    \caption{The singular loci $\mathscr{S}(x;s)$ of the half-sided modular correlators $\langle \mathcal{O}^{(R)}(x;s) \mathcal{O}^{(\alpha)}(x')\rangle$ for $\alpha\in\{R,L,F,P\}$, $x=(t,\chi) = (0,0)$, and various values of $s$-evolution. The `tip' of each locus has right-boundary time $t_s$ for $s<e^{-t}$, and left-boundary time $\tilde{t}_s$ for $s>e^{-t}$.}
    \label{fig:singular-loci}
\end{figure}

For $0<s<e^{-t}$, $K^{RR}(x,x';s)$ is ill-defined. We will now use the singular locus as a ``proxy'' for the ``front'' of $\mathcal{O}^{(R)}(x,s)$, and similarly for $s > e^{-t}$. 
For this purpose, we can probe $\mathcal{O}^{(R)}(x;s)$ using a correlator with the second operator $\mathcal{O}^{(\alpha)}(x')$ also in the left, future, or past boundary Minkowski regions. We call these $G^{(R\alpha)}(x,x';s)$ with $\alpha \in \{R,L,F,P\}$. In Minkowski coordinates $x_{\pm}$, a single formula which includes all these regions is given by
\begin{align}
    G^{(R\alpha)}(x,x';s) &= G_{R\alpha}(x,x') \frac{\Gamma(\Delta+\frac{1}{2})^2}{\sqrt{\pi}\,\Gamma(2\Delta+\frac{1}{2})} \,{}_2F_1\Big(2\Delta,2\Delta;2\Delta+\tfrac12;\tfrac{1-\zeta(x,x';s)}{2}\Big)\,,\\
    \zeta(x,x';s) &= \frac{s-i\epsilon}{(\delta x_- - i\epsilon)^{\frac{1}{2}} (-\delta(x_+^{-1}) - i\epsilon)^{\frac{1}{2}}} \,.
\end{align}
In Rindler coordinates for the various regions,
\begin{align}
    G_{RL}(t,\chi;t',\chi';s) &= G_+(t,\chi;t'+i\pi,\chi';s) \,, \\
    G_{RF}(t,\chi;t',\chi';s) &= e^{\frac{i\pi\Delta}{2}}\, G_+(t,\chi;t'+\tfrac{i\pi}{2},\chi'-\tfrac{i\pi}{2};s) \,, \\
    G_{RP}(t,\chi;t',\chi';s) &= e^{-\frac{i\pi\Delta}{2}}\, G_+(t,\chi;t'+\tfrac{i\pi}{2},\chi'+\tfrac{i\pi}{2};s)  \,.
\end{align}
The singular locus $\mathscr{S}_{R\alpha}(x;s)$ is given by the same formula \eqref{eq:BTZ-bdry-Gp-singular-locus}, with now $x'$ in region $\alpha$. We denote $\mathscr{S}(x;s) \equiv \cup_{\alpha\in\{R,F,L,P\}} \mathscr{S}_{R\alpha}(x;s)$, and plot this in Fig.~\ref{fig:singular-loci}. We note some important features:

\ben 
\item While for $s<0$ $\mathscr{S}(x;s)$ (given by~\eqref{mahd}) lies fully in the past light cone of $x$ and thus fully inside the $R$ region, for any  $0<s<e^{-t}$, $\mathscr{S}(x;s)$ picks up support in the $F$ and $P$ regions, in addition to $R$. This provides an intuitive explanation why $K^{RR}$ is not well-defined, as ``local features'' of $\mathcal{O}^{(R)}(x;s)$ extend to the $F$ region.

 The `tip' of the locus in the $R$ region (i.e. the point on $\mathscr{S} (x;s)$ in the $R$ region with minimum $t'$) is given by $(t_s,\chi)$, where $t_s$ is the wavefront of $\mathcal{O}^{(R)}_q(t;s)$.

\item For $s>e^{-t}$, $\mathscr{S}(x;s)$ is supported in the regions $L$, $F$, and $P$, but {\it not} in $R$. That is, there is no longer any localized feature of $\mathcal{O}^{(R)}(x;s)$ in the right boundary region.

The tip of $\mathscr{S}_{RL}(x;s)$ in the $L$ region (i.e.,  the point on $\mathscr{S}(x;s)$ in the $L$ region with minimum $t'$) is located at $(\tilde{t}_s,\chi)$, with $\tilde{t}_s$ defined as in~\eqref{tts} and Fig.~\ref{fig:supo1}(b).

\begin{figure}[h!]
    \centering
    \includegraphics[width=0.6\linewidth]{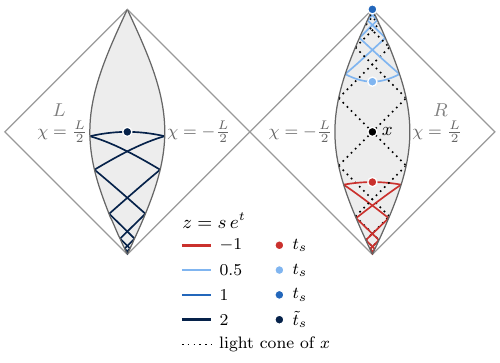}
    \caption{The same plot as Fig. \ref{fig:singular-loci}, for compact spatial coordinate $\chi \equiv \chi + L$. There are now no $F$ and $P$ regions. The $R$ and $L$ regions are each an infinite cylinder, depicted by plotting the fundamental domain $-L/2 \leq \chi \leq L/2$ (shaded) in the uncompactified Penrose diagram. Correlators are given by a method of images sum in the uncompactified geometry, $\langle \mathcal{O}^{(R)}(x;s) \mathcal{O}^{(\alpha)}(x')\rangle_{\mathrm{compact}} = \sum_{n\in\mathbb{Z}}\langle \mathcal{O}^{(R)}(x;s) \mathcal{O}^{(\alpha)}(t',\chi'+nL)\rangle_{\mathrm{n.c.}}$. The singular loci can be obtained from that of the non-compact case by mapping them to the fundamental domain---effectively ``folding'' the non-compact loci into the domain.}
    \label{fig:singular-loci-compact}
\end{figure}

\item In the compact case, the above descriptions still apply except that there are no $F$ and $P$ regions. See Fig.~\ref{fig:singular-loci-compact}.

\een

\begin{figure}[h!]
    \centering
    \includegraphics[width=0.8\linewidth]{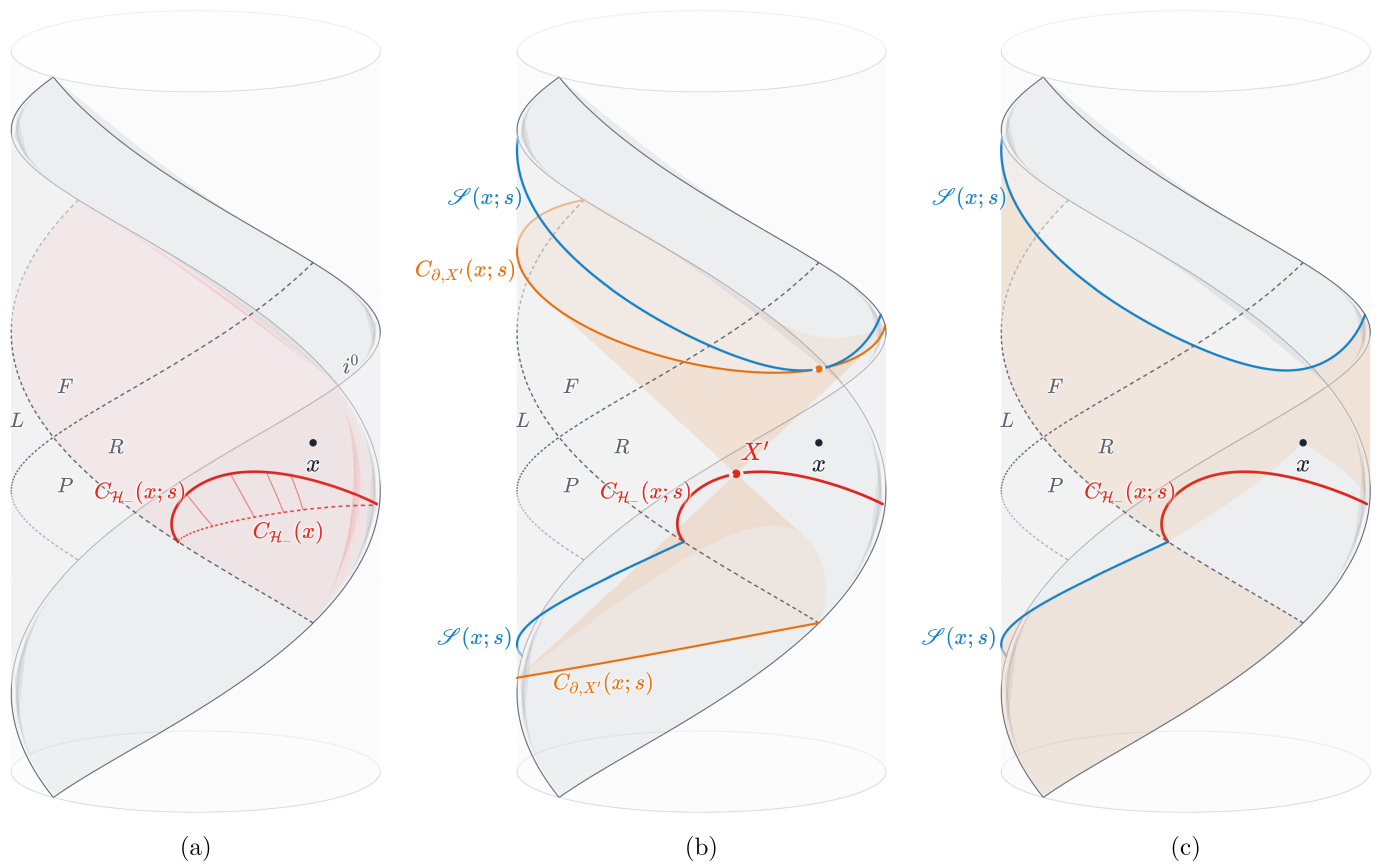}
    \caption{Bulk origin of the singular locus $\mathscr{S}(x;s)$ for BTZ with noncompact $\chi$. We show the Poincar\'e patch embedded in global AdS$_3$. (a) We plot $x=(t,\chi)=(0,0)$ (black dot) on the right boundary, and the intersection $\mathcal{C}_{\mathcal{H}^-}(x)$ (dashed red) of its past light cone with the past horizon $\mathcal{H}^-$ (shaded). Shifting $\mathcal{C}_{\mathcal{H}^-}(x)$ by $s=0.5$ along $\mathcal{H}^-$ yields $\mathcal{C}_{\mathcal{H}^-}(x;s)$ (solid red). (b) For some $X'\in\mathcal{C}_{\mathcal{H}^-}(x;s)$ we plot $\mathcal{C}_{\partial,X'}(x;s)$ (solid orange), the intersection of the light cone of $X'$ with the asymptotic boundary. It is tangent to $\mathscr{S}(x;s)$ (solid blue). (c) As we vary $X'$ over $\mathcal{C}_{\mathcal{H}^-}(x;s)$, the curves $\mathcal{C}_{\partial,X'}(x;s)$ sweep out a 2D region (shaded orange). The envelope of these curves is precisely $\mathscr{S}(x;s)$.
   }
    \label{fig:caustic-bulk}
\end{figure}

\begin{figure}[h!]
    \centering
    \includegraphics[width=0.8\linewidth]{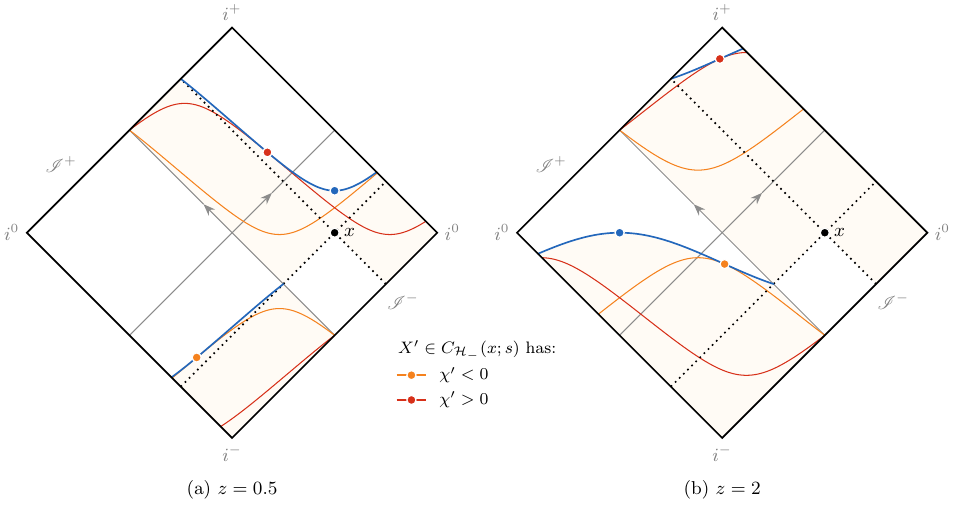}
    \caption{All boundary endpoints of light rays from $\mathcal{C}_{\mathcal{H}^-}(x;s)$ (shaded), for $x=(0,0)$ and (a) $z=0.5<1$, (b) $z=2>1$. The light cone of any $X' \in \mathcal{C}_{\mathcal{H}^-}(x;s)$ intersects the boundary along a curve (orange line), which is tangent to the singular locus $\mathscr{S}(x;s)$ (blue line). Two such $X'$ are shown, with spatial coordinates $\chi' < 0$ and $\chi' > 0$. In both plots, the orange line for $\chi' < 0$ is tangent to $\mathscr{S}(x;s)$ in the past region, while that for $\chi' > 0$ is tangent to $\mathscr{S}(x;s)$ in the future region. For $|\chi'| < |\log z|$ (not shown), the tangent point lies instead in the right region for $z<1$, and in the left region for $z>1$. As we vary $X'$, these curves sweep out the shaded region, and their envelope is $\mathscr{S}(x;s)$. That is, $\mathscr{S}(x;s)$ is the wavefront on the boundary of the light rays from $\mathcal{C}_{\mathcal{H}^-}(x;s)$.}
    \label{fig:caustics}
\end{figure}

The singular loci discussed above admit a bulk interpretation. As discussed in Sec.~\ref{sec:bulk}, we can express $\mathcal{O}^{(R)}(x)$ in terms of bulk fields on the past horizon $\mathcal{H}_-$ (i.e., $V=0$). By causality, these bulk fields are supported on the part of $\mathcal{H}_-$ to the past of the curve $C_{\mathcal{H}_-}(x)$ where the past light cone of $x$ meets $\mathcal{H}_-$. Note that we now consider the light cone in position space, including the spatial direction, so that $C_{\mathcal{H}_-}(x)$ has a nontrivial profile. Under the action of $\sG_-$ with parameter $s$, each point of $C_{\mathcal{H}_-}(x)$ is shifted by $s$ in the $U$-direction, forming a new curve $C_{\mathcal{H}_-}(x;s)$. Now take a point $X' \in C_{\mathcal{H}_-}(x;s)$ and consider the curve $C_{\partial,X'}(x;s)$ where the light cone of $X'$ intersects the boundary. We then find that the singular locus $\mathscr{S}(x;s)$ is precisely the envelope of the family of curves $C_{\partial,X'}(x;s)$ as $X'$ sweeps over $C_{\mathcal{H}_-}(x;s)$. In particular, each curve $C_{\partial,X'}(x;s)$ is tangent to $\mathscr{S}(x;s)$. In other words, $\mathscr{S}(x;s)$ is the wavefront formed by light rays shot out from $C_{\mathcal{H}_-}(x;s)$.
See Figs.~\ref{fig:caustic-bulk} and~\ref{fig:caustics}. 
This is valid for any 
$s\in\mathbb{R}$.

The story for BTZ with a compact boundary can again be obtained by folding the corresponding light rays into the fundamental domain, both in the bulk and on the boundary. After the folding, a branch of $\mathscr{S}(x;s)$ can lie inside the region reached by light rays from other parts of $\mathcal{C}_{\mathcal{H}^-}(x;s)$. The singular loci are thus only ``local wavefronts'': each branch of $\mathscr{S}(x;s)$ can be viewed as the wavefront of the light rays from a certain open set of $\mathcal{C}_{\mathcal{H}^-}(x;s)$. It is tempting to conjecture that the relation holds for higher dimensional black holes as well, i.e., $\mathscr{S}(x;s)$ is the (local) wavefront on the boundary of the light rays from $\mathcal{C}_{\mathcal{H}^-}(x;s)$.

\color{black}

\section{Conclusions and discussions}\label{sec:conc} 

In this paper we have further developed the theory of half-sided modular translations for the TFD state, and used it to probe the black hole singularity. 
We showed that HSMT correlators are determined by the spectral amplitude $\fg_k$, and are related to thermal Wightman functions by the translation form factor $\sF(k';z)$. For holographic systems, $\fg_k$ is given by the inverse of the Jost function of the bulk radial equation, and the black hole singularity appears in two complementary ways: through the singularities of $\sF (k';z)$ on its Riemann sheets, and in frequency space, through the behavior of $\fg_k$ at large complex $\om$. Both encode the location of the black hole singularity and the amplitudes of null rays ``scattering'' off it. 

Here are some immediate questions for future investigation:

\medskip
\noindent {\bf More general black holes.} It is of clear interest to extend our discussion to black holes whose interior has multiple Kasner epochs or exhibits BKL behavior. How does the ray tracing in coordinate space, which determines the locations of the singularities of $\sF (k';z)$, work when null rays pass through different epochs before reaching the singularity? How are the Kasner exponents and the transitions between epochs encoded in the spectral amplitude  $\fg_k$ and in $\sF (k';z)$? For asymptotic quasinormal modes, this information appears in subleading corrections~\cite{HarZhi26a}, which suggests that for $\sF (k';z)$ one should examine the subleading behavior near each singularity. It has also been found that the asymptotic quasinormal modes can be controlled by a complex singularity which ``veils'' the physical one~\cite{HarZhi26b}. It would be interesting to see whether HSMT correlators, on suitable sheets or with more operator insertions, can see behind the veil.

For charged and rotating black holes, null rays from the boundary encounter an inner horizon, and the singularity can be timelike. The bouncing singularities have been discussed in this context in~\cite{CepLiu25,AliAlm26,ChaZig26}, and it would be interesting to understand what the higher sheets of $\sF (k';z)$ capture. One can also consider fields with spin, in particular metric perturbations. The locations of the singularities, being fixed by null rays, should be the same, but the corresponding ``scattering amplitudes'' should depend on the spin, thus providing distinct spectroscopic data.

\medskip
\noindent {\bf Stringy and quantum corrections.} Higher derivative corrections become important near the singularity, and should modify both the locations and the strengths of the singularities of $\sF (k';z)$. Do these singularities survive at finite string length, or are they smoothed out? At finite $G_N$ the question is sharper: not only the singularity, but HSMT themselves are expected to be absent. Understanding how HSMT are modified by $1/N$ corrections, and whether the fate of the symmetry and that of the singularity are related, may shed light on whether there is a deeper connection between the two.

\medskip
\noindent {\bf Boundary understanding of the spectral amplitude.} Our understanding of the spectral amplitude, which in turn determines the translation form factor, comes mostly from the gravity analysis. Is it possible to understand its structure directly from the field theory? In particular, can its properties be inferred from OPE data, as in the case of the bouncing singularities~\cite{CepLiu24,AfkCar25}?  It would also be interesting to study $\fg_k$ in the SYK model, large-$N$ matrix quantum mechanics, and large-$N$ vector models, and contrast its behavior with that of holographic systems.

\medskip
\noindent {\bf Evolution of bulk local operators.} One can also consider the evolution of bulk local operators under HSMT and study their correlation functions. This can be used to probe the black hole singularity directly, by evolving a bulk operator there. In~\cite{LeuLiu21b}, it was found for the BTZ black hole that the evolution of a bulk operator is nonlocal in general, but becomes local in the large mass limit, where a hint of the black hole singularity was found in the vanishing of the scaling prefactor of the evolved operator. It would be interesting to understand the story for general masses and in general spacetime dimensions, in particular whether there is an analogue of the front and tail structure of boundary operators, and to explore connections with the singularities of $\sF (k';z)$ found here.

\medskip
\noindent {\bf Other observables.} We have considered only two-point functions. Higher-point HSMT correlators involve bulk interactions, and could probe local physics near the singularity.

\medskip
\noindent {\bf Half-sided modular supertranslations.} We have restricted our study to HSMTs that act on horizon fields as null translations uniform in the spatial directions. As discussed in~\cite{LeuLiu21b}, in the TFD state, there exists a broader set of half-sided modular inclusions, which lead to translations whose magnitude varies along the spatial directions. We may refer to them as half-sided modular supertranslations, as they act on the horizon in the same way as horizon supertranslations. The corresponding correlators should serve as finer probes of the black hole interior, including the singularity.

\vspace{0.2in}   \centerline{{\bf Acknowledgements}} \vspace{0.2in}
We would like to thank Elba Alonso-Monsalve, Ping Gao, Daniel Harlow, Misha Ivanov, David Kolchmeyer, Finn Larsen, Samuel Leutheusser, Juan Maldacena, Bahman Najian, Shoy Ouseph, Jon Sorce, Manu Srivastava, Nico Valdes-Meller, Jiuci Xu, Daiming Zhang, and Ying Zhao for discussions. We have also obtained  technical help from Claude, which also generated many figures.
This work is supported by the Office of High Energy Physics of U.S. Department of Energy under grant Contract Number  DE-SC0012567 and DE-SC0020360 (MIT contract \# 578218), and was made possible through the support of grant \#63670 from the John Templeton Foundation.

\appendix

\section{Evolution under $\sG_+$} \label{app:Uplus}

From \cite{LeuLiu21b}, the action of half-sided modular evolution $U(s) = e^{-i\sG_{+}s}$ is given by:
\begin{align}
    U^{\dagger} (s) {1 \ov \sqrt{|\om|}} a_{k}^{(\alpha)} U (s) = \sum_{\beta,k'} \tilde \Lambda_{kk'}^{\alpha\beta} (s)\, {1 \ov \sqrt{|\om'|}}  a_{k'}^{(\beta)} \,,
\end{align}
where  the matrix elements take the form:
\begin{alignat}{2}
   \tilde \Lambda^{RR}_{kk'} (s)&=
    \begin{cases}
        \makebox[30mm]{$\tilde C^+_{kk'}(s)$\hfill} &  s > 0 \\ \frac{\sinh\pi\omega}{\sinh\pi\omega'} \tilde C^+_{kk'}(-s) &  s < 0
    \end{cases}, \qquad
    &&\tilde \Lambda^{RL}_{kk'} (s)=
    \begin{cases}
        0 &  s > 0 \\ 
        \makebox[38mm]{$\frac{\sinh\pi(\omega+\omega')}{\sinh\pi\omega'} \tilde C^+_{k,-k'}(-s)$\hfill} & s < 0 \nonumber
    \end{cases} \\
   \tilde \Lambda^{LL}_{kk'} (s)&=
    \begin{cases}
        \makebox[30mm]{$\frac{\sinh\pi\omega}{\sinh\pi\omega'} \tilde C^+_{-k,-k'}(s)$\hfill} &  s > 0 \\ \tilde C^+_{-k,-k'}(-s) &  s < 0
    \end{cases}, \qquad
    &&\tilde \Lambda^{LR}_{kk'}  (s)=
    \begin{cases}
        \makebox[38mm]{$\frac{\sinh\pi(\omega+\omega')}{\sinh\pi\omega'} \tilde C^+_{-k,k'}(s)$\hfill} & s > 0 \\ 0 & s < 0
    \end{cases}  \ .\label{eq:Lambdapm}
\end{alignat}
The above expressions can be obtained from those for $\sG_-$ with the replacement $s \to -s$ and $\tilde C \to \tilde C^+$. 
$\tilde C^+$ is obtained from $\tilde C$ for $\sG_-$ by taking $k,k'$ to $-k, -k'$, i.e. 
\be
 \tilde C_{kk'}^+(s) =  {\tilde \fg_{-k} \ov \tilde \fg_{-k'}} I_{-\om ,-\om'} (s) \de_{qq'}  \ .
\ee
We then have 
\bln\label{krr+}
K^{RR} (k, k';s) & = { \fg_{-k}   \ov  \fg_{-k'}}  \de_{q q'}   \bca   I_{-\om ,-\om'} (s) &  s > 0 \cr
   {\sinh \pi \om \ov \sinh \pi \om' } I_{-\om, -\om'} (-s) &  s < 0 
 \eca, \\ 
 \label{krl+}
 K^{RL} (k, k';s) & = { \fg_{-k}   \ov \fg_{k'}}  \de_{q,-q'}   \bca  0 &  s > 0 \cr
   {\sinh \pi (\om + \om') \ov \sinh \pi \om' } I_{-\om,  \om'} (-s) &  s < 0 
 \eca \ .
\end{align}

\section{Asymptotic behavior of the Jost function} \label{app:Jost}

In this appendix, we give an explicit derivation of Proposition~\ref{prop:jost}. 

Consider~\eqref{schE}, which we copy here for convenience, 
\bega\label{schEE}
  \left(-  \p_\rz^2  - \om^2 + V_q (\rz) \right) \psi =0 , \\
  V_q (\rz) = V_{\text{AdS$_2$}}(\rz) + \sU(\rz), \quad V_{\text{AdS$_2$}} (\rz) \equiv \frac{\nu^2-\frac14}{\rz^2}  \ .
  \label{Vsplit1}
\end{gather} 
Our goal is to calculate  the Wronskian 
\be\label{ffkDe}
\ff_k =W[h^R_k,g_k],
\ee
for large $|\om|$ in various ranges of $ \arg \om$, which we will do near the boundary, $|\rz| \approx 1/|r| \ll 1$. 
We will use the black brane (with $d \geq 3$) for illustration; the discussion can be readily extended to a compact boundary. We start with some preparations for the analysis.

\subsection{Setup}

In the limit $|\om| \to \infty$, we can solve~\eqref{schEE} using the standard WKB procedure. Writing 
$\psi=e^{iS}$ in~\eqref{schEE} and expanding in $1/\om$ gives $\p_\rz S=\pm\big(\om-\frac{V_q}{2\om}\big)+O(\om^{-2})$.  
The two independent solutions can be written as (up to relative corrections of $O(\om^{-2})$), 
\be\label{Epm}
E_\pm=e^{\pm i\Phi},\quad \Phi(\rz)=\om\rz+\frac{\nu^2-\frac14}{2\om\rz}-\frac1{2\om}\int_0^\rz d\rz'\,\sU(\rz') \ , \quad W[E_+,E_-]=-2i\om \ ,
\ee
where we have used the split~\eqref{Vsplit1} and fixed the integration constant at the boundary. 
At the horizon, $\Phi\to\om\rz-\frac{L}{2\om}$, with $L$ given in~\eqref{defBB}, and thus
\be\label{hhor}
h^R_k=\sB\,E_+,\quad \sB=e^{\frac{iL}{2\om}}\big[1+O(\om^{-2})\big]  \ .
\ee

The WKB approximation breaks down near a turning point ($V_q \approx \om^2$), where the equation must be solved separately and the resulting solutions matched to the different branches of the WKB approximation. For large $|\om|$ with $\nu$ and $q$ fixed, this can happen only very close to the singular points of $V_q$, which are the black hole singularity ($r=0$) and the boundary~($r=\infty$).

Near the boundary (with $|\rz| \approx 1/|r| \ll1$), we can replace $V_q$ by $V_{\text{AdS$_2$}}$, and $g_k$ can be found to be 
\be
g_k=2^\nu\Gamma(1+\nu)\,\om^{-\nu}\sqrt \rz\,J_\nu(\om \rz)\,\big[1+O(\rz/\om)\big] \ .
\ee
For $|\om \rz|\gg1$, matching with~\eqref{Epm} then gives, up to relative corrections of $O(\om^{-2})$,
\be\label{gbd}
g_k={c_f \ov 2}(-i\om)^{-\nu-\ha}\,\big[E_-+\sR_b\,E_+\big],\quad \sR_b=e^{-i\pi(\nu+\ha)} ,
\ee
i.e., the boundary reflects $E_-$ into $E_+$ with amplitude $\sR_b$. If near the boundary 
\be
h^R_k=b_+E_++b_-E_-, 
\ee
equations~\eqref{Epm} and~\eqref{gbd} give
\be\label{Wgen}
\ff_k=W[h^R_k,g_k]=c_f\,(-i\om)^{\ha-\nu}\,\big[b_+-\sR_b\,b_-\big] \ .
\ee
Our goal is then to find $b_\pm$.

For this purpose, we need the following elements: 

\ben

\item The Jost function~\eqref{ffkDe} is defined by the solutions on the positive real $\rz$-axis. In practice, it is often convenient to evaluate it along some other path in the complex $\rz$-plane from the horizon to the boundary. For this to yield the same answer, the path should be deformable to the positive real axis without crossing a singularity of $V_q(\rz)$. This is guaranteed if the path lies within the analytic region of $V_q(\rz)$ that contains the positive real $\rz$-axis.

\begin{figure}[t]
\centering
\includegraphics[width=.95\textwidth]{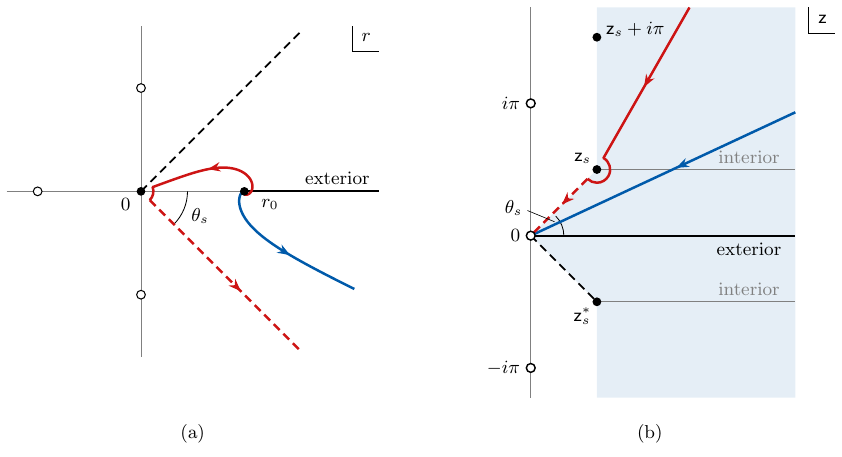}
\caption{The analytic region of $V_q$, drawn for the black brane with $d=4$. (a) The $r$-plane. The open circles are the other zeros of the blackening factor. (b) The $\rz$-plane. The black dots are the images of $r=0$ and the open circles those of $r=\infty$. 
The exterior $r>r_0$ is mapped to the positive real $\rz$-axis. The interior $0<r<r_0$ (going around the horizon $r_0$ from below) is mapped to the half-line $\Im\rz=\frac\pi2$ ending at $\rz_s=|\rz_s|e^{i\th_s}$, the image of $r=0$. Going around $r_0$ from above instead gives $\rz_s^*=\rz_s-i\pi$. Each further turn around $r_0$ shifts $\rz$ by $\pm i\pi$.
$V_q$ is analytic in the shaded region, which consists of the wedge $|\arg\rz|<\th_s$ and the half-plane $\Re\rz>\Re\rz_s$. The dashed segments from $0$ to $\rz_s$ and $\rz_s^*$ are the images of the rays $\arg r=\mp\th_s$ in (a). Blue line: a ray $\rz=|\rz| \,e^{i\alpha}$ with $|\alpha|<\th_s$, used for range I. Red path: the path used for range II. It goes from the horizon to near $\rz_s$ along a half-line, clockwise around $\rz_s$, and to the boundary along the segment from $\rz_s$ to $0$ (dashed).}
\label{fig:region}
\end{figure}

As a function of $r$, $V_q$ is analytic except at $r=0$ and $r=\infty$. As a function of $\rz$, it can thus be singular only at the images of these points. Those reached from the exterior by going around the horizon $r=r_0$ are (see the caption of Fig.~\ref{fig:region})
\be\label{sings}
\rz=\rz_s+i\pi n\quad(r=0),\qquad \rz=i\pi n\quad(r=\infty),\qquad n\in\mathbb{Z} \ .
\ee
We then find that in the complex $\rz$-plane, the analytic region of $V_q (\rz)$ that contains the positive real $\rz$-axis can be taken to be the union of the wedge $|\arg\rz|<\th_s$ and the half-plane $\Re\rz>\Re\rz_s$, see Fig.~\ref{fig:region}(b).

\item  Progressive-path criterion (see, e.g.,~\cite{Olv97}):
\be\label{rule}
\parbox{.8\textwidth}{\it A WKB solution $E_+$ or $E_-$ can be carried along a path in the direction in which its magnitude relative to the other WKB solution is nondecreasing.}
\ee
This means the coefficient of the corresponding solution does not change along the path. 
Since $|E_+/E_-|\simeq e^{-2\Im(\om\rz)}$, $h^R_k$ can be carried from the horizon to another location (say, the boundary or the black hole singularity) along paths on which $\Im(\om\rz)$ does not increase.

\item Near the singularity $r=0$ we have
\be\label{nearS}
 V_q (\rz) =-\frac{1}{4(\rz-\rz_s)^2}+O\big(|\rz-\rz_s|^{-p}\big),
\ee
with $p=\frac{d}{d-1}$ for $q\neq0$ and $p=\frac{d-2}{d-1}$ for $q=0$. With 
\be
y\equiv\om(\rz-\rz_s),
\ee
near $r=0$, equation~\eqref{schEE} can be approximated as 
\be\label{eqsing}
\partial_y^2\psi+\Big(1+\frac1{4y^2}\Big)\psi=0 \ ,
\ee
whose solutions are $\sqrt{y} \,H^{(1)}_0(y)$ and $\sqrt{y} \,H^{(2)}_0(y)$, behaving at large $|y|$ respectively as $e^{iy}$ and $e^{-iy}$.

\een 
With the above preparations, we are ready to continue~\eqref{hhor} from the horizon to the boundary and extract $b_\pm$.

\subsection{Range I}\label{app:rgI}

For $\vp \equiv \arg \om$ in the range~\eqref{rgI}, we can carry~\eqref{hhor} to the boundary by taking $|\rz|$ from $+\infty$ to $0$ along 
the ray $\rz=|\rz| e^{i\alpha}$ with a fixed $\al$ satisfying (see the blue line in Fig.~\ref{fig:region}(b))
\be \label{rg11}
|\alpha|< \th_s,\quad 0\leq\vp +\alpha\leq\pi \ .
\ee
Such an $\al$ always exists for $\vp$ in range I~\eqref{rgI}. The first condition in~\eqref{rg11} ensures that the ray lies in the region where $V_q$ is analytic\footnote{We do not consider $|\al| = \th_s$ as such a path goes through the singularity.}, while the second means that $\Im(\om\rz)=|\rz| |\om|\sin(\vp+\alpha)$ does not increase from the horizon to the boundary, so~\eqref{hhor} can be carried all the way to $1/|\om|\ll|\rz|\ll1$. Thus $b_+=\sB$ and $b_-=0$, up to relative corrections of $O(\om^{-2})$, and~\eqref{Wgen} gives~\eqref{ffas}. Since $L$ is real, the last relation of~\eqref{defBB} follows immediately at the order indicated. We can see that it in fact holds to all orders in the $1/\om$ expansion by noting that equation~\eqref{schEE}, and thus $\ff_k$, is real for $\om$ on the positive imaginary axis.

\subsection{Range II}\label{app:rgII}

For $\vp\equiv\arg\om\leq-\th_s$, the procedure of Appendix~\ref{app:rgI} no longer works: the condition $\vp+\al\geq0$ now requires $\al\geq\th_s$. The ray $\rz=|\rz|\,e^{i\al}$ with such an $\al$ either passes through the singularity, where the WKB approximation breaks down (for $\al=\th_s$), or goes outside the analytic region of $V_q(\rz)$ (for $\al>\th_s$). See Fig.~\ref{fig:region}(b). We will instead consider a path which goes around the singularity, as in Fig.~\ref{fig:path}. We first do this for $\vp=-\th_s$, and then extend the result to the whole of range II~\eqref{rgII}.

We use a path from the horizon to the boundary that consists of three parts:
\begin{enumerate}
\item The half-line
\be\label{alII}
\ell_\al:\quad \rz=\rz_s+s\,e^{i\al},\quad s>0,\qquad \th_s\leq\al<\tfrac\pi2 \ ,
\ee
from the horizon ($s\to\infty$) to near the singularity ($s=s_0$, with $1/|\om|\ll s_0\ll1$). It is the solid red line in Fig.~\ref{fig:region}(b). In the $r$-plane it spirals out of $r_0$ toward $r=0$, as shown in Fig.~\ref{fig:region}(a).

\item The arc $\rz=\rz_s+s_0\,e^{i\th}$, going clockwise around $\rz_s$ from $\ell_\al$, where $\th=\al$, to the segment from $\rz_s$ to $0$ (the dashed red line in Fig.~\ref{fig:region}(b)), where $\th=\th_s-\pi$.

\item The segment from $\rz_s$ to $0$ itself, on which $\arg\rz=\th_s$, from near the singularity ($|\rz|=|\rz_s|-s_0$) to near the boundary ($1/|\om|\ll|\rz|\ll1$).
\end{enumerate}
The whole path lies in the analytic region of $V_q$.\footnote{The segment is on the edge of the shaded region in Fig.~\ref{fig:region}(b), but $V_q$ is still analytic there, except at the two end points.} The path of Fig.~\ref{fig:path} is the special case $\al=\th_s$. We now carry~\eqref{hhor} along this path, starting from the horizon, i.e., from the $s\to\infty$ end of $\ell_\al$.

\medskip
\noindent {\bf (i) From the horizon to the singularity.} 
Since $\om\rz_s$ is real for $\vp=-\th_s$, on $\ell_\al$ we have $\Im(\om\rz)=s|\om|\sin(\alpha-\th_s)$, which does not increase from the horizon ($s \to \infty$) to $s=s_0$, and thus~\eqref{hhor} can be carried until $\rz$ is close to $\rz_s$. For $1/|\om|\ll|\rz-\rz_s|\ll1$ it becomes, to leading order,
\be\label{hins}
h^R_k \approx \sB\,e^{i\om\rz_s}\,e^{iy},\qquad y \equiv\om(\rz-\rz_s),\qquad \arg y=\alpha-\th_s \ .
\ee

\medskip
\noindent {\bf (ii) Analytic continuation along the arc.} For $|\rz-\rz_s|\ll1$, from the discussion around~\eqref{eqsing}, the solution that connects to~\eqref{hins} is given by 
\be\label{hH}
h^R_k\approx  \sB\,e^{i\om\rz_s}\,u(y),\qquad u(y)=e^{\frac{i\pi}4}\sqrt{\tfrac{\pi y}{2}}\,H^{(1)}_0(y) \ .
\ee
We now continue the above solution around $\rz_s$ along the arc, where $\arg y$ rotates clockwise from $\al - \th_s$ to $-\pi$.  
We then write
\be
y=e^{-i\pi}w,\qquad w=\om(\rz_s-\rz)>0 \ .
\ee
Using $H^{(1)}_0(e^{-i\pi}w)=2H^{(1)}_0(w)+H^{(2)}_0(w)$ and the standard asymptotic forms of $H^{(1,2)}_0(w)$, we find for $w\gg1$
\be
u (y) =e^{-\frac{i\pi}4}\sqrt{\tfrac{\pi w}2}\,\Big[2H^{(1)}_0(w)+H^{(2)}_0(w)\Big]\approx e^{-iw}-2i\,e^{iw}=e^{iy}+\sR_s\,e^{-iy},\qquad \sR_s=-2i \ .
\ee
Going around the singularity thus generates a second wave. Since $e^{\pm iy} \approx e^{\mp i\om\rz_s}E_\pm$, we have on the segment near $\rz_s$
\be\label{hseg}
h^R_k=\sB\,\Big[E_++\sR_s\,e^{2i\om\rz_s}\big(1+o(1)\big)\,E_-\Big] \ .
\ee
The second wave is generated when we cross the Stokes line $\arg y=-\frac\pi2$, on which $E_+$ is maximally dominant over $E_-$. The coefficient of the dominant solution $E_+$ does not change there, and is still $\sB$. The $o(1)$ correction comes from the subleading terms of~\eqref{nearS}, and is of order $|\om|^{-\kappa}$ with $\kappa=2-p$. 

\medskip
\noindent {\bf (iii) From the singularity to the boundary.} On the segment from $\rz_s$ to $0$, $\om\rz$ is real, and both $E_+$ and $E_-$ keep their sizes. Both terms in~\eqref{hseg} can thus be carried to the boundary, i.e.,
\be\label{apmf}
b_+=\sB,\qquad b_-=\sB\,\sR_s\,e^{2i\om\rz_s}\big(1+o(1)\big) \ ,
\ee
and~\eqref{Wgen} gives~\eqref{main}--\eqref{main1} for $\vp=-\th_s$.

\medskip
\noindent {\bf (iv) Extension to range II.} We have found that at $\vp=-\th_s$, $\ff_k$ consists of two terms, proportional to the exponentials $1$ and $e^{2i\om\rz_s}$, respectively, whose coefficients receive only corrections in (possibly fractional) powers of $1/\om$. Since
\be
\big|e^{2i\om\rz_s}\big|=e^{-2|\om||\rz_s|\sin(\vp+\th_s)} \ ,
\ee
the two exponentials have the same size at $\vp=-\th_s$, which is why we could determine both terms there. For $\vp \neq-\th_s$, one of them is exponentially smaller than the other, and cannot be found by directly carrying $h^R_k$ along the segment. We can, however, follow it as we vary $\vp$ away from $-\th_s$. By the standard rule for the Stokes phenomenon (see, e.g.,~\cite{Din73}), the coefficient of the subdominant exponential can change only when we cross a Stokes line, on which the other exponential is maximally dominant, i.e., where $2i\om\rz_s$ is real. The Stokes lines closest to $\vp=-\th_s$ are at
\be\label{stok}
\vp=-\th_s\pm\tfrac\pi2 \ .
\ee
Since $0<\th_s<\frac\pi2$, range II lies strictly between them. We thus conclude that~\eqref{main} holds uniformly in the whole of range II, including the subdominant term.

The upper end of range II is the Stokes line at $\vp=\frac\pi2-\th_s$, beyond which the $X$ term is absent. At the lower end of range II, $\vp=-\frac\pi2$, equation~\eqref{main} ceases to be valid. This can be seen from~\eqref{refS}, which implies that $\ff_k$ is real on the imaginary axis. For $\om=-i\sigma$ with $\sigma>0$, equation~\eqref{main} is dominated by the $X$ term, which is proportional to $e^{2\sigma\rz_s}=e^{2\sigma\Re\rz_s}\,e^{i\pi\sigma}$. Its phase varies with $\sigma$, and thus it cannot be real. On the other side of the negative imaginary axis, $\ff_k$ is given instead by~\eqref{main3}, the image of~\eqref{main} under~\eqref{refS}. The breakdown is due to the presence of other exponentially small terms, such as $e^{-2\pi\om}$, from the other singular points in~\eqref{sings}. In range II, each of them is exponentially small compared with one of the two terms in~\eqref{main}, and can be included in the corrections to that term. This is no longer the case at $\vp=-\frac\pi2$.

Finally, equations~\eqref{main2}--\eqref{main3} for range III follow from those for range II by using~\eqref{refS}.

\section{Propagation of singularities} \label{app:prop}

Here we outline the general rules for the propagation of singularities of solutions to~\eqref{eq:wave}, see, e.g.,~\cite{CouHil62,Hor85}

\subsection{General statements}\label{app:gen}

For a differential equation of the form~\eqref{eq:wave}, which we copy here for convenience,
\begin{equation}\label{eq:wave1}
\partial_U\partial_V\psi=\tilde V_q (\zeta)\,\psi,\quad  \ze = UV,
\end{equation}
in a region where $\tilde V_q$ is analytic, singularities of a solution can only lie on, and propagate along, the characteristic lines
\be
U=\text{constant}\quad\text{or}\quad V=\text{constant} \ .
\ee
A characteristic need not be singular; which ones carry singularities depends on the solution.

Take a null line $U = U_0$ in the region where $\tilde V_q$ is analytic, away from the boundary and the singularity. That $\psi$ has a front of exponent $\lam$ on $U_0$, with $\lam$ not an integer, means that near any point of the null line we can write
\be\label{fron1}
\psi = (U-U_0)^{-\lam} a(U,V) + r(U,V),
\ee
where:

\ben

\item $a (U,V)$ is analytic in a complex neighborhood of the point, and $a(U_0,V)$ is not identically zero.

\item $r (U,V)$ is less singular: it may be further decomposed as $(U-U_0)^{-\lam_1} a_1(U,V) + r_1(U,V)$, with $\Re\lam_1 < \Re\lam$ and $\lam_1-\lam\notin\ZZ$, where $a_1$ is analytic and $r_1$ is less singular still. Continuing, one arrives after finitely many steps at some $r_k(U,V)$ that is analytic in a complex neighborhood of the point. Singular components whose exponents differ by non-integers are called independent.\footnote{Expanding $a(U,V)$ in powers of $U-U_0$ produces terms $(U-U_0)^{-\lam+n}$, $n\in\ZZ_+$. They belong to the front and are not independent components.} 

From now on, for simplicity, we take $r(U,V)$ to be analytic; the general case works in the same way, one independent component at a time.

\item This split is unique. If there were another one, with $a'(U,V)$ and $r'(U,V)$, the difference would give $(U-U_0)^{-\lam}(a-a') = r'-r$. Take $U$ once counterclockwise around $U_0$ at fixed $V$: the left-hand side acquires the factor $e^{-2\pi i\lam}\neq1$, while the right-hand side, being analytic, returns to itself. So both sides have to vanish: $a=a'$ and $r=r'$.

\item \label{item:re}
Each part is a solution on its own. Write $L = \p_U \p_V- \tilde V_q$. Then
\bega\label{seuj}
L[(U-U_0)^{-\lam} a] = (U-U_0)^{-\lam-1} \left[-\lam\, \p_V a + (U-U_0)\left( \p_U \p_V a- \tilde V_q a\right)\right], \\
L[r] = \text{an analytic function} \ .
\end{gather}
The two add up to zero. By the same monodromy argument, a non-integer power times an analytic function cannot cancel an analytic function, so both vanish separately. At $U = U_0$, setting~\eqref{seuj} to zero gives, 
\be\label{trsA}
\p_V a( U_0, V) = 0,
\ee
which means that $a (U_0, V)$ is constant along the front $U = U_0$. Continuing along the line in the region where $\tilde V_q$ is analytic, the split persists with the same $\lam$. So a front keeps its exponent and its leading coefficient along the whole line, until it reaches the boundary or the singularity.

\item Hold $V$ fixed and take $U$ once counterclockwise around $U_0$. Call this operation $M_{U_0}$. $M_{U_0}\psi$ is again a solution, and it does not depend on the point of the line at which the loop is taken. It multiplies the front part by $e^{-2 \pi i \lam}$ and leaves the regular part alone:
\be
M_{U_0} \psi = e^{-2 \pi i \lam} (U-U_0)^{-\lam} a + r \ .
\ee
So a pure front ($r = 0$) is exactly an eigenfunction of $M_{U_0}$ with eigenvalue $e^{-2 \pi i \lam}$.


\item When two fronts cross in the region where $\tilde V_q$ is analytic, we simply add them,
\be\label{croSs}
\psi=(U-U_0)^{-\lam_1}a+(V-V_0)^{-\lam_2}c+\text{less singular} \ ,
\ee
with $a$ and $c$ analytic near the crossing point and $\lam_1$, $\lam_2$ not integers. 


\item While nothing new is produced at crossings~\eqref{croSs} in the region where $\tilde V_q$ is analytic, a singularity carried by a line $U=U_0$ can produce a singularity on a line $V=$ const where the two lines meet on a singular curve of $\tilde V_q$, i.e., at a point on the boundary or at the black hole singularity. How the singular behavior is ``transferred'' follows from the local analysis near the intersection, which we discuss in detail below.

\een

\subsection{Local solutions at a singular curve}\label{sec:local}

We now discuss how the singular behavior gets ``transferred'' when two characteristic lines meet at a singular locus of $\tilde V_q$. 

Let $P_0=(U_0,V_0)$ be a point of a singular curve, $U_0V_0=\zeta_0$, where the lines $U=U_0$ and $V=V_0$ meet. Here the singular curve can be either the boundary or the black hole singularity, with $\ze_0$ being $\ze_b$ or $\ze_s$ respectively. 
We are interested in the region 
\be
\eta_U = (U-U_0)/U_0 , \quad \eta_V  = (V-V_0)/V_0 , \quad |\eta_U|, |\eta_V| \ll 1, 
\ee
and work to linear order in them (i.e., neglecting contributions of order $O(\eta_U^2, \eta_V^2, \eta_U \eta_V)$). Expanding $\ze = UV$ in $\eta_U, \eta_V$, we find 
\be 
\ze =\ze_0 (1 + \eta_U + \eta_V) + O(\eta^2)  \ .
\ee


The potentials~\eqref{hen1} and~\eqref{hen2} near the boundary and the black hole singularity can be written in a unified way as 
\be 
\tilde V_q (\ze) = 
{\ga^2 - {1 \ov 4}  \ov \ze_0 (\eta_U + \eta_V)^2} , \quad \ze_0 = \ze_b, \ze_s, \quad \ga^2 = \nu^2 , \sig  \ .
\ee
Near $P_0$, we can then write~\eqref{eq:wave1} as 
\begin{equation}\label{EPD}
\p_{\eta_U} \p_{\eta_V} \psi=\frac{\ga^2-\frac14}{(\eta_U + \eta_V)^2}\,\psi  \ .
\end{equation}
The line $U=U_0$ is $\eta_U=0$, the line $V=V_0$ is $\eta_V=0$, and the singular curve is $\eta_U + \eta_V =0$.

Equation \eqref{EPD} is invariant under a scaling $(\eta_U, \eta_V)\to \al  (\eta_U, \eta_V)$. We can thus separate $\psi$ into a sum of functions of definite degrees under the scaling, and a function of a given degree should solve~\eqref{EPD} by itself. We can write an ansatz for a solution of degree $s$ as 
\begin{equation}\label{scaso}
\psi_{s}=(\eta_U + \eta_V) ^{s}\,\Sig (w),\quad w={\eta_U \ov \eta_U + \eta_V}\ .
\end{equation}
Here $w=0$ on $U=U_0$, $w=1$ on $V=V_0$, and $w=\infty$ on the singular curve. Plugging~\eqref{scaso} into~\eqref{EPD}, we find that $\Sig (w)$ satisfies the equation 
\be
\label{ehyp}
w(1-w)\,\Sig''+(1-s)(1-2w)\,\Sig'-\Big[\big(\tfrac12-s\big)^2-\ga^2\Big]\Sig=0  \ .
\end{equation}
This is a hypergeometric equation with $(a,b;c)=(\frac12-s+\ga,\;\frac12-s-\ga;\;1-s)$. We will assume $s \not \in \ZZ$.
At various special values of $w$, $\psi_s$ behaves as: 
\begin{itemize}
\item Near $w=0$ ($U=U_0$),
\be\label{u0sol}
\psi_s \sim a_1 (\eta_U + \eta_V)^s + a_2 \eta_U^s \ .
\ee
\item Near  $w=1$ ($V =V_0$),
\be\label{vosol}
\psi_s \sim a_1 (\eta_U + \eta_V)^s + a_2 \eta_V^s \ .
\ee
\item Near $w=\infty$ (near $P_0$ on the singular curve),
\be\label{sinso}
\psi_s \sim a_1 \eta_U^{s -\ha +\ga} (\eta_U + \eta_V)^{\ha -\ga} + a_2 \eta_U^{s -\ha - \ga} (\eta_U + \eta_V)^{\ha + \ga} \ .
\ee
\end{itemize}
These scaling behaviors around different values of $w$ (with different constants $a_1, a_2$) are related by the connection formulas of the hypergeometric function.

Now consider a front of the form~\eqref{fron1} on $U=U_0$ with $r (U, V)$ regular. We would like to understand what kind of singular terms it can induce on $V=V_0$ when they meet at a point $P_0 = (U_0, V_0)$ on a singular curve of $\tilde V_q$. The front (singular) term has degree $-\lam$ and higher (by~\eqref{trsA}, $a(U_0,V)=a(U_0,V_0)\neq 0$, and expanding the prefactor $a$ about $P_0$ only increases the degree). This means the singular term on the $V = V_0$ line induced by the front term in~\eqref{fron1} can be no more singular than degree $-\lam$. In contrast, the regular term $r(U,V)$ in~\eqref{fron1} can in principle contain components with degrees equal to or smaller than $-\lam$ and thus can in principle induce equally or more singular terms on the $V=V_0$ line. This discussion implies that being able to control the regular term $r(U,V)$ is crucial for understanding the ``transfer'' of singular behavior from the $U=U_0$ line to the $V =V_0$ line. 

We now consider more explicitly some scenarios which are used in the discussion of Sec.~\ref{sec:BHS}.

\subsubsection{Pure front at a singular curve}\label{sec:singpoint}

Consider a pure front~\eqref{fron1} with $r=0$. Since it has degree $-\lam$, we consider the solution to~\eqref{ehyp} with $ s=-\lam$ that contains only the second term in~\eqref{u0sol}, which can be written as 
\be \label{norC0}
\psi_{-\lam}^{\text{(pure)}} =  \eta_U^{-\lam} \, {_2} F_1 \le(\ga + \ha, \ha -\ga ;1-\lam; {\eta_U \ov \eta_U + \eta_V} \ri)   \ .
\ee
Using the connection relation of the hypergeometric function, the above expression leads to the following front at $V=V_0$ 
\be\label{norC1}
 \psi_{-\lam}^{\text{(pure)}} =  \eta_V^{-\lam} {\cos \pi \ga \ov \sin \pi \lam} 
 + \text{less singular} , \quad \eta_V \to 0 \ .
 \ee
From~\eqref{norC0}--\eqref{norC1}, we thus have for a pure $U$-front at $P_0 = (U_0, V_0)$, 
\be\label{refS1}
\le({U- U_0 \ov U_0}\ri)^{-\lam} \to  {\cos \pi \ga \ov \sin \pi \lam}  \le({V - V_0 \ov V_0} \ri)^{-\lam} \ .
\ee
Similarly, starting from a pure $V$-front, we have
\be\label{refS2}
\le({V - V_0 \ov V_0} \ri)^{-\lam}  \to  {\cos \pi \ga \ov \sin \pi \lam} \le({U- U_0 \ov U_0}\ri)^{-\lam}   \ .
\ee
In both~\eqref{refS1} and~\eqref{refS2} it should be understood that $\eta_V$ lies in the same complex half plane as $\eta_U$ (which follows from using the connection formula).

\subsubsection{At a boundary point}\label{sec:bdypoint}

At a boundary point away from the source, the boundary-to-bulk propagator should be normalizable, which determines a unique solution of degree $s$ (note that $\ga =\nu$ at the boundary) to be 
\be \label{ekn}
\psi_s = \eta_U^{s -\ha - \nu} (\eta_U + \eta_V)^{\ha + \nu} {_2}F_1 \le(\frac12-s+\nu, \nu+\ha; 1+2\nu; {\eta_U + \eta_V \ov \eta_U} \ri) \ .
\ee
Equation~\eqref{ekn} leads to the following singular behavior at $\eta_U \to 0$ and $\eta_V \to 0$, respectively, 
\bln\label{iu01}
\psi_s & \simeq \eta_U^{s -\ha - \nu} (\eta_U + \eta_V)^{\ha + \nu}  \frac{\Gamma(1+2\nu)\Gamma(-s)}{\Gamma\!\left(\frac{1}{2}-s+\nu\right)\Gamma\!\left(\frac{1}{2}+\nu\right)} \left(-\frac{\eta_V}{\eta_U}\right)^{-\frac{1}{2}-\nu} \quad (\eta_U \to 0)  \\
& \simeq \eta_U^{s -\ha - \nu} (\eta_U + \eta_V)^{\ha + \nu}  \frac{\Gamma(1+2\nu)\Gamma(-s)}{\Gamma\!\left(\frac{1}{2}-s+\nu\right)\Gamma\!\left(\frac{1}{2}+\nu\right)} \left(-\frac{\eta_V}{\eta_U}\right)^{s} \quad (\eta_V \to 0) \ .
\label{iu02}
\end{align}
Equations~\eqref{iu01}--\eqref{iu02} tell how the front on one line ``transfers'' to the other at the boundary. Note that since~\eqref{iu01}--\eqref{iu02} depend on $\eta_V$ only through $\eta_V/\eta_U$ and $\eta_U+\eta_V$, the $\Im U < 0$ prescription determines the phases.


\section{Details of the ray-tracing calculation} \label{app:details}

\subsection{The \texorpdfstring{$X$}{X}-image}\label{app:X}

Here we work out the behavior of $\sK_q^{(-)} (U, V)$ (below we will suppress the superscript $(-)$) along its singular rays that are relevant for the point $X$ on $V=0$ of Fig.~\ref{fig:XY}(a). The ray $U=-1$ starting from the right boundary point $S_0 = (-1,1)$ bounces from the past singularity at $\Sig_P = (-1, -\ze_s)$ and from the boundary point $S_{1} = (\ze_s^{-1} , - \ze_s)$ to reach $X = (\ze_s^{-1}, 0)$.

The line $U=-1$ runs back in time from $S_0 = (-1,1)$, crosses $V=0$, enters the past interior, and hits the past singularity at
\be
\Sigma_P=(-1,\,V_1),\qquad V_1=-\zeta_s \  .
\ee
At $\Sigma_P$, we have  
\be
\eta_U=- (U+1), \quad \eta_V=(V-V_1)/V_1, 
\ee
with $\eta_U + \eta_V <0$ in the past interior. The region of $J^-(S_0)$ next to $\Sigma_P$ ($U<-1$, $\zeta<\zeta_s$) is $\eta_U > 0$ and $w<0$. The quadrant between the two lines ($U>-1$, $V>V_1$) is $\eta_U < 0$ and $0<w<1$.

Since $\sK_q (U, V)=0$ for $U>-1$, near $U=-1$ it contains a pure front: the regular part would be continuous across the $U=-1$ line and thus is absent. Matching~\eqref{siK0} to~\eqref{norC0} fixes $\lam = \nu +\ha$ and we find near $\Sig_P$
\be
\sK_q (U, V) =A_0 \eta_U^{-(\nu+\ha)} \, {_2} F_1 \le(\ga + \ha, \ha -\ga ;\ha -\nu; {\eta_U \ov \eta_U + \eta_V} \ri)  ,
\ee
with $\ga = 0$ for $d \geq 3$ and $\ga = iq$ for BTZ. We now analytically continue the above expression to $\eta_U < 0$ from the direction $\Im \eta_U = - \Im U > 0$, i.e.\ $\eta_U \to \eta_U + i \epsilon$. Using~\eqref{norC1} we find the front near $V=V_1$ is given by (up to less singular terms)\footnote{As discussed below~\eqref{refS2}, we need to choose $\eta_V$ to lie in the same half plane as $\eta_U$.}
\begin{align}
    \mathcal{K}_q(U,V) &\simeq A_0 \frac{\cos\pi\gamma}{\cos\pi\nu} (\eta_V+i\epsilon)^{-\frac{1}{2}-\nu} = A_{1} (V+\zeta_s)^{-\frac{1}{2}-\nu} \,, \\
    A_{1} &= A_0  e^{-i\pi(\frac{1}{2}+\nu)} \sA_s, \quad \sA_s =  \frac{\cos\pi\gamma}{\cos\pi\nu} \zeta_s^{\frac{1}{2}+\nu}
\end{align}
on the side $V > V_1 = -\ze_s, U > -1$. Here $\sA_s$ is interpreted as the reflection amplitude from the black hole singularity.

Along $V=(V_1)_+$, from $U = -1$ to the boundary point $S_1$ which has $U =  U_1 = \ze_s^{-1}$ (with $\Im U = 0_-$), the coefficient $A_1$ does not change (again from~\eqref{trsA}). 
At $S_1=(U_1,V_1)$, we have 
\be 
\eta_U = {U-U_1 \ov U_1}  < 0, \quad \Im \eta_U < 0, \quad \eta_V = {V-V_1 \ov V_1} < 0  \ .
\ee
From the normalizability of $\sK_q$  at $S_1$, we have from~\eqref{iu01}--\eqref{iu02},
\be
\sK_q (U, V) \simeq A_{2} (U_1-U)^{-(\nu+\ha)}, \quad A_{2} = A_1 \sA_b, \quad \sA_b = \zeta_s^{-1-2\nu}  \ .
\ee

Along $U=(U_1)_{-}$ with $\Im U = 0_-$, from $V\approx V_1$ to $X$ at $V=0$, $A_{2}$ does not change. We thus find that near $ U = U_1$,
\bega
 \sK_q (U, V=0) = A_{+} (U_1 - U)^{-(\nu+\ha)} , \quad U \to (U_1)_-, \\
A_+ =  A_0 e^{-i\pi(\frac{1}{2}+\nu)} \frac{\cos\pi\gamma}{\cos\pi\nu} \zeta_s^{-\frac{1}{2}-\nu} \ .
\end{gather} 

If we continue $U=U_1$ further, it meets the future singularity at $\Sigma'_F=(U_1,V_2)$ with $V_2=\ze_s^2$. A reflected front there would run along $V=V_2$, backward in time, to the right boundary at $(U_2,V_2)$, with $U_2 = - \ze_s^{-2}$, and so on. 
However, on the branch we are considering, $V= V_2$ carries no front for the following reason. The line $V= V_2$ meets $U = U_0 =-1$ at $Q=(-1,V_2)$, where the only singularity is the one on $U =U_0$ and thus the ray $V=V_2$ cannot be singular there, nor, by~\eqref{trsA}, anywhere along it. Thus at $\Sigma'_F=(U_1,V_2)$, $U=U_1$ must carry a regular part such that $V=V_2$ is regular. The singularities from bouncing from $\Sigma'_F$ can appear on other sheets.

\subsection{The \texorpdfstring{$Y$}{Y}-image}

We now consider the behavior of $\sK_q (U, V)$  along its singular rays that are relevant for the image point $Y$ on $V=0$ of Fig.~\ref{fig:XY}(b). The ray $V=1$ starting from the right boundary at $S_0 = (-1, 1)$ bounces from the future singularity at $\Sig_F = (\ze_s, 1)$ 
to reach $Y = (\ze_s, 0)$. 

We first need to analytically continue~\eqref{siK0} to obtain the singular behavior close to the line $V = V_0 =1$. Upon the analytic continuation to $V=1$, the pure wave front at $U= U_0 = -1$ can in principle generate a regular term on $V=1$. From the discussion below~\eqref{sinso}, the presence of such a term would put the ``transfer'' of the singular behavior at $\Sig_F$ out of analytic control (unless the equation can be solved exactly). Both the analytic continuation and the presence or absence of such a regular term can be found from a local analysis at $S_0$. In particular, if the regular part is absent there, then it remains zero along $V=1$ as it is a solution by itself (recall item~\ref{item:re} of Appendix~\ref{app:gen}), and the front is pure. If it is present, we cannot track the evolution of the regular part without solving the equation explicitly and we lose control. 

There is a large class of black holes for which the front at $V=1$ is pure, by the following argument. 
Consider the equation~\eqref{wave2}, which we copy here for convenience  
\begin{equation}\label{wave2A}
\p_\rz^2 \psi- \p_t^2 \psi =V_q (\rz)\,\psi,
\end{equation}
where the potential $V_q (\rz)$ can be split as $V_q (\rz) = {\nu^2 -{1 \ov 4} \ov \rz^2} + \sU (\rz)$. 
For the black hole geometries we consider, $\sU (\rz)$ is regular at $\rz =0$ and can be expanded in an integer power series of $\rz$. 
Now let us further suppose $\sU(\rz)$ is {\it even} in $\rz$ (which includes AdS$_{d+1}$ Schwarzschild black holes for even $d$, and BTZ).

The advanced boundary-to-bulk propagator solution to~\eqref{wave2A} can then be written, inside the past light cone of $S_0$, in the form  
\be \label{hsap}
\sK_q = \rz^{\nu +\ha}  \le((t^2 -\rz^2)^{-\nu -\ha} A (t, \rz^2) + B (t, \rz^2) \ri), 
\ee
where $A$ and $B$ are analytic functions of $t$ and $\rz^2$ in a neighborhood of $S_0$~\cite{Fri75}. Near the past light cone $t +\rz \approx 0$, the wave front is pure and thus $B =0$ in an open set, which implies $B$ must be identically zero. Thus the regular term also vanishes near the future light cone $t -\rz \approx 0$. 

When $\sU (\rz)$ contains odd powers of $\rz$ (such as in AdS$_4$), it can be explicitly checked that neither $A$ nor $B$ is analytic at $S_0$: they can contain logarithmic terms. Generically, regular terms can be generated at the future light cone. 

From~\eqref{hsap} (with $B=0$) and~\eqref{siK0} with analytic continuation in $\Im U < 0$, we thus find near $V=1$
\be
\sK_q (U, V) \simeq \tilde A_0 (1-V)^{-\nu -\ha}  , \quad \tilde A_0 = A_0 e^{-i \pi (\nu +\ha)}, \quad V \to 1_-  \ .
\ee 
At $\Sig_F = (U_{-1}, V_0)$ with $U_{-1} = \ze_s$, we have 
\be 
\eta_U < 0, \quad \Im \eta_U < 0, \quad \eta_V < 0
\ee
and from~\eqref{refS2}, we thus find the front along $U= U_{-1}$ is given by 
\bega
\sK_q (U, V) \simeq \tilde A_1 (U_{-1}-U)^{-\nu -\ha}  , \quad  U \to (U_{-1})_-  , \\
\tilde A_1 = \tilde A_0 \tilde \sA_s, \quad \tilde \sA_s = {\cos \pi \ga \ov \sin \pi \lam} \ze_s^{\nu +\ha} = \sA_s
\ .
\end{gather} 
 $U= U_{-1}$ intersects $V=0$ at $Y = (\ze_s, 0)$, and we thus find that  
 \bega
 \sK_q (U, V=0) \simeq A_- (U_{-1} -U)^{-(\nu +\ha)} ,  \quad U \to (U_{-1})_-  , \\
A_- = A_0 e^{-i \pi (\nu +\ha)}  {\cos \pi \ga \ov \sin \pi \lam} \ze_s^{\nu +\ha}  \ .
\end{gather}


\bibliographystyle{jhep}
\bibliography{all}


\end{document}